\documentclass[11pt,a4paper]{article}
\usepackage[T1]{fontenc}
\usepackage{lmodern}
\usepackage{amsmath,amssymb,amsthm,mathtools}
\usepackage{geometry}
\usepackage[hidelinks]{hyperref}
\usepackage{microtype}
\usepackage{enumitem}
\usepackage{booktabs,array,adjustbox,tabularx}
\setlist{nosep}

\newtheorem{theorem}{Theorem}[section]
\newtheorem{lemma}[theorem]{Lemma}
\newtheorem{corollary}[theorem]{Corollary}
\newtheorem{proposition}[theorem]{Proposition}
\theoremstyle{remark}

\theoremstyle{plain}
\theoremstyle{definition}
\newtheorem{definition}[theorem]{Definition}

\newcommand{\BQP}{\mathbf{BQP}}
\newcommand{\FBQP}{\mathbf{FBQP}}
\newcommand{\BPP}{\mathbf{BPP}}

\newcommand{\NP}{\mathbf{NP}}
\newcommand{\MA}{\mathbf{MA}}
\newcommand{\QCMA}{\mathbf{QCMA}}
\newcommand{\QMA}{\mathbf{QMA}}
\newcommand{\PH}{\mathbf{PH}}

\newcommand{\PP}{\mathbf{PP}}
\newcommand{\PostBQP}{\mathbf{PostBQP}}
\newcommand{\SBQP}{\mathbf{SBQP}}

\newcommand{\REG}{\mathbf{REG}}
\newcommand{\ACz}{\mathbf{AC}^0}
\newcommand{\TCz}{\mathbf{TC}^0}
\newcommand{\TCo}{\mathbf{TC}^1}
\newcommand{\NCo}{\mathbf{NC}^1}
\newcommand{\NCt}{\mathbf{NC}^2}
\newcommand{\FIN}{\mathbf{FIN}}
\newcommand{\coFIN}{\mathbf{coFIN}}
\newcommand{\QSR}{\mathsf{QSR}}
\newcommand{\FQSR}{\mathsf{FQSR}}
\newcommand{\PSR}{\mathsf{PSR}}
\newcommand{\Q}{\operatorname{QRec}}
\newcommand{\Br}{\operatorname{Br}}
\newcommand{\Sk}{\operatorname{Sk}}

\newcommand{\Fx}{\operatorname{Fix}}
\newcommand{\Rm}{\operatorname{Remove}}
\newcommand{\Rp}{\operatorname{Rep}}

\newcommand{\id}{\mathrm{I}}
\newcommand{\ket}[1]{|#1\rangle}
\newcommand{\bra}[1]{\langle#1|}
\newcommand{\tr}{\operatorname{tr}}

\title{Quantum Step Recursion: Sharp Rank Characterization and Arithmetic Prediction Lower Bounds}
\author{Kirill Osipov\thanks{The Hague, The Netherlands. Correspondence: \texttt{d503@acmer.me}.}}
\date{November 2026}

\hypersetup{hidelinks,
  pdftitle={Quantum Step Recursion: Sharp Rank Characterization and Arithmetic Prediction Lower Bounds},
  pdfauthor={Kirill Osipov}
}

\begin{document}
\maketitle

\begin{abstract}
We determine the minimum universal construction rank of width-one Quantum Step Recursion (QSR): with polynomial padding, rank two captures deterministic, randomized and quantum polynomial time, including clean coherent oracles and prefix-free functional output, whereas rank-one decision languages are regular. The threshold extends to NP, MA, QCMA, QMA, PP and SBQP. Ideal descent-clock inclusion is characterized by polynomial domination, with dense chains and infinite antichains. For average-unital automata we determine exact memory dimensions, rational finite-horizon growth and bounded-error residual-density barriers. For prime-modulus languages, rank-one unitary transfer dimension is polylogarithmic in the prime, whereas nonnegative stochastic transfer dimension is at least the prime. A fixed order threshold and weak one-bit order prediction are factoring-equivalent under randomized polynomial-time reductions. Arithmetic difference fibers yield affine and quadratic spectral bounds on balanced semiprimes. Conditional low-order entropy yields mixed-cut communication, physical-work and streaming bounds. Counted rank-two passes satisfy a pass--transfer-dimension trade-off, including modulus-dependent counts. Growing-degree odd division and polynomial-loss tensor compression isolate quadratic totient agreement on a dyadic-gcd subensemble as the remaining obstruction to negligible cubic correlation. We prove uniform subcritical deficit moments and a sharp multi-prime deficit tail with explicit Euler-product constant. The arithmetic bounds concern specified representation models, not unrestricted polynomial-time predictors.
\end{abstract}

\section{Introduction}
Step Recursion (SR) is a descent-function recursion scheme with a global pointwise bound~\cite{OsipovSR2026}. We study its operator extension on binary registers, its construction rank, and arithmetic prediction lower bounds for restricted models.

The structural results establish regularity at rank one and optimal universal rank two under polynomial padding, with clean coherent lifts and functional output. The finite-memory results determine exact dimension in the average-unital interface and give rational linear growth in the finite horizon, while ideal clock inclusion is governed by polynomial domination. The arithmetic results start from factoring-equivalent prediction targets and order-deficit laws. On balanced semiprimes the joint quadratic correlation bounds have leading exponents $-n/14$ (hidden base) and $-n/18$ (visible base), up to $O(n/\log n)$. Mixed-cut entropy gives communication and streaming barriers, and tensor compression reduces negligible cubic correlation to a precise quadratic totient agreement problem on a positive-density subensemble. The arithmetic estimates are for the representation families specified in their statements.

\subsection{Relation to previous work}
\paragraph{Quantum recursion and construction rank.} Schematic quantum recursion~\cite{Yamakami2020}, first-order quantum programming~\cite{HPS2023,HPS2025} and fast recursion~\cite{Yamakami2024} characterize quantum time classes. Rank counts nested shrinking-register constructors, not dynamic depth or width. The preceding paper~\cite{OsipovQSR2026} gives padded BQP/FBQP capture at rank ten, time/space calibration, width divisibility and operator spectra, addressing the padded aspect of Yamakami's one-qubit question~\cite[Sec.~6.1]{Yamakami2020}. Here native constructions give optimal rank two, clean lifts and verification/projection thresholds. The pass trade-off uses the transfer invariant. Inherited tools are proved here.

\paragraph{Verification, memory and clocks.} We use the established identity $\PostBQP=\PP$ and the SBQP acceptance convention~\cite{Aaronson2005,Kuperberg2015SBQP}. Quantum automata and regularity~\cite{BrodskyPippenger2002,LiQiu2012}, bistochastic and probabilistic reversible automata~\cite{GolovkinsKravtsev2002,GolovkinsEtAl2011}, and quantum state-count separations~\cite{AmbainisFreivalds1998} precede our work. We determine exact dimension, rational growth and residual-density obstructions for average unitality, a distinct interface, and native transfer dimensions under polynomial padding. The clock result uses the established parity query bound~\cite{BBCMW2001} to characterize domination by generalized-inverse descent and realize inclusion orders.

\paragraph{Arithmetic prediction.} Order finding and factoring reductions~\cite{Shor1997,Miller1976,Ekera2021}, and Fourier list decoding~\cite{GoldreichLevin1989}, are established. Unlike interpolation~\cite{AdelmannWinterhof2006}, our estimates concern binary agreement and order-weighted Fourier correlation. Difference fibers, conditional entropy and deficit moments give restricted-model bounds. Slice-rank comparison~\cite{Lampert2025} and odd division isolate the dyadic arithmetic frontier. The connection to the structural results is quantitative: transfer dimension constrains separated-input rank-one terms and counted rank-two passes, not arbitrary rank-two terms.

\section{Step Recursion and quantum descent}\label{sec:prelim}
Write $\mathbb{N} = \{0,1,\ldots\}$ and $\mathbb N_{>0}=\mathbb N\setminus\{0\}$. Unless specified otherwise, $\log$ denotes $\log_2$ and $\ln$ denotes the natural logarithm. Write $I_m$ for the identity on an $m$-dimensional space, $U(m)$ for the unitary group, $\|\cdot\|_2$ for Euclidean norm (or induced operator norm for matrices), and $\oplus$ for direct sum of operators or bitwise XOR of equal-length words, according to context. For functions of a length parameter, constants in $O,\Omega,\Theta,o$ are independent of the parameter unless a subscript specifies a dependence. Negligibility means $n^{-\omega(1)}$ (decay faster than every inverse polynomial). We write $[k] := \{1,\ldots,k\}$, $H_j = 0^j 1$ for $j \ge 0$, $w^R := w_k\cdots w_1$ for the reversal of a bitstring $w = w_1\cdots w_k \in \{0,1\}^k$, $|w|_b$ for the number of occurrences of $b\in\{0,1\}$ in $w$, and $\mathbf{1}_S$ for the $\{0,1\}$-indicator of a set or predicate $S$. For any language $L \subseteq \{0,1\}^*$, write $L_n := L \cap \{0,1\}^n$. Word subscripts start at one unless explicitly zero-based. Register wires are numbered $0,\ldots,N-1$ from left to right. For $0\le z<2^b$, $\bar z$ denotes its unsigned $b$-bit binary encoding (most significant bit first), with width $b$ specified by the surrounding experiment. A complex constant is polynomial-time approximable if a dyadic approximation of error $2^{-k}$ is computable in time polynomial in $k$. We write $X$ ($\mathrm{NOT}$), $Y$, $Z$ for the single-qubit Pauli operators ($Z_i$ acting on wire $i$), $H = \frac{1}{\sqrt{2}}\bigl(\begin{smallmatrix}1&1\\1&-1\end{smallmatrix}\bigr)$ for the Hadamard gate, $T = \operatorname{diag}(1, e^{i\pi/4})$, and $\mathrm{CNOT}_{a\to b}$ for XOR of wire $a$ into wire $b$. SWAP exchanges two wires. Toffoli XORs the product of two control bits into its target. The symbols $\dagger$ and $\mathsf T$ denote adjoint and transpose. Throughout, $\Delta(S)$ denotes the probability simplex on a finite set $S$, $e_s$ denotes the standard basis vector at element $s$, and $\tr$ (or $\operatorname{Tr}$) denotes matrix trace. Circuit classes are nonuniform unless stated otherwise. $\mathrm{AC}^i$ and $\mathrm{TC}^i$ use polynomial size and depth $O((1+\log n)^i)$ with unbounded fan-in Boolean AND/OR or threshold gates, respectively, and NOT. $\mathrm{NC}^i$ uses bounded fan-in Boolean gates. A $\mathrm{MOD}_p$ gate tests divisibility of the input sum by $p$. We use standard complexity-class notation: $\FIN$ and $\coFIN$ (finite and cofinite languages), $\REG$ (regular languages), $\mathbf{P}$, $\BPP$, $\BQP$, $\NP$, $\mathbf{coNP}$, $\MA$, $\QCMA$, $\QMA$, $\PH$, $\PP$, $\PostBQP$, $\mathbf{PostBPP}$, $\SBQP$, $\mathbf{DTIME}$, $\mathbf{BQSPACE}$, $\mathbf{P/poly}$, functional classes $\mathbf{FBPP}, \FBQP$, and circuit classes $\ACz, \ACz[p]$ (adding $\mathrm{MOD}_p$ gates), $\TCz, \TCo, \NCo, \NCt$. The notation $\mathrm{Width}\text{-}O(1)\text{-}\mathrm{ROBP}$ denotes constant-width layered read-once branching programs. For $x \in \{0,1\}^n$ and a nonnegative integer-valued polynomial $p$, the original padded input is
\[
\phi^p(x) = H_n H_{p(n)} H_{11p(n)+6} x, \qquad N = |\phi^p(x)| = 2n + 12p(n) + 9.
\]

For probability laws $P,Q$ on a finite or countable set, $\|P-Q\|_{\rm TV}=\frac12\sum_z|P(z)-Q(z)|$. R\'enyi entropy in bits is $H_\alpha(P)=(1-\alpha)^{-1}\log_2\sum_zP(z)^\alpha$ for $0<\alpha<\infty$, $\alpha\ne1$. The limiting cases are $H_0=\log_2|\operatorname{supp}P|$, $H_1=-\sum_zP(z)\log_2P(z)$, $H_\infty=-\log_2\sup_zP(z)$, with $0\log 0=0$. Write $K_\delta(P)=\min\{|S|:P(S)\ge1-\delta\}$ for smooth support size.

\subsection{Step Recursion and the operator extension}
The width-one operator syntax, fixed-window constructions and the original padding follow~\cite{OsipovQSR2026}. We restate the needed definitions and extend the syntax to the stochastic and deterministic interfaces.
\begin{definition}[Step Recursion and its three-parameter hierarchy]\label{def:native-sr}
A descent function is a nondecreasing map $\rho:\mathbb N\to\mathbb N$ with $\rho(0)=0$ and $\rho(y)<y$ for $y>0$. Write $u^{[t]}$ for the $t$-fold iterate of a unary function, including the identity at $t=0$. The descent depth is $D_\rho(y)=\min\{t\in\mathbb N:\rho^{[t]}(y)=0\}$. For a strictly increasing step $\varphi$ with $\varphi(z)\ge z+1$, its generalized-inverse descent is $\rho_\varphi(0)=0$ and $\rho_\varphi(y)=\min\{z\in\mathbb N:\varphi(z)\ge y\}$ for $y>0$.
For a strictly increasing generator $G$ with $G(0)\ge1$ and stride $s\ge1$, use the preceding article's notation $\Phi_{G,s}=G^{[s]}$, $\rho_{G,s}=\rho_{\Phi_{G,s}}$, $D_{G,s}=D_{\rho_{G,s}}$. Write $\rho_G=\rho_{G,1}$ and $D_G=D_{G,1}$. The adjunction $\rho_{G,1}(y)\le z\iff y\le G(z)$ for $y,z\in\mathbb N$ implies $\rho_{G,s}=\rho_{G,1}^{[s]}$ and $D_{G,s}=\lceil D_G/s\rceil$ by iteration. Unbounded SR omits the global pointwise bound. Workspace bounds storage instead.
For earlier functions $g:\mathbb N^k\to\mathbb N$, $h:\mathbb N^{k+2}\to\mathbb N$, $b:\mathbb N^{k+1}\to\mathbb N$ ($k\ge1$), bounded step recursion $\mathrm{SR}_\rho$ forms
\[
 f(\bar x,0)=g(\bar x),\qquad
 f(\bar x,y)=h(\bar x,\rho(y),f(\bar x,\rho(y)))\quad(y>0),
\]
provided $f(\bar x,y)\le b(\bar x,y)$ for all arguments. Here $h$ is the update, $b$ the earlier global pointwise bound. For a family $C$ and operations $\mathcal O$, $\operatorname{Cl}_{\mathcal O}(C)$ is the union of finite stages, starting at $C$ and adjoining all one-operation applications to preceding-stage functions at each stage. Earlier means available at a preceding stage. Put $A_\rho(C)=\operatorname{Cl}_{\circ,\mathrm{SR}_\rho}(C)$.
In the original hierarchy, let $Z(x)=0$, $S(x)=x+1$, $P_i^k(x_1,\ldots,x_k)=x_i$ ($1\le i\le k$), $e_1(x,y)=x+y$, $e_2(x)=x^2+2$, and $e_{r+3}(x)=e_{r+2}^{[x]}(2)$ for $r\ge0$. For $m\in\mathbb N$, the initial basis is
\[
 B_m=\{Z,S\}\cup\{P_i^k:k\ge1,1\le i\le k\}\cup\{e_k:1\le k\le m\}.
\]
For growth row $n\in\mathbb N$ and stride $l\ge1$, put $g_0(x)=x+1$, $g_1(x)=2x+1$, $g_n=e_n$ for $n\ge2$, $\varphi_{n,l}=g_n^{[l]}$, $\rho_{n,l}=\rho_{\varphi_{n,l}}$, $D_{n,l}=D_{\rho_{n,l}}$ and $H^m_{n,l}=A_{\rho_{n,l}}(B_m)$.
\end{definition}
The operator algebras below use their own initial gate bases and length descent $N\mapsto N-1$ until threshold $1$. Construction rank counts nested recursion constructors, not initial-basis index, growth row, stride, descent depth, register width or circuit depth. No grade-preserving embedding or identification with $H^m_{n,l}$ is assumed, and binary access is not supplied for free to SR functions. The hierarchy indices are local to the preceding definition. The term width-one refers to removal of one register wire at each recursive branch, not to a bound of one on active register width. A register of length $N$ has state space $(\mathbb C^2)^{\otimes N}$ in the unitary model and basis-state set $\{0,1\}^N$ in the deterministic and stochastic models.

\begin{definition}[Width-one unitary, stochastic, deterministic, and projection algebras]
Let $\mathcal{A}_{\{1\}}$ be the width-one unitary Step Recursion algebra, with initial gate basis consisting of identity $\id$, first-qubit $\mathrm{NOT}$ ($X$), one-qubit $\mathrm{PHASE}_\theta=\operatorname{diag}(1,e^{i\theta})$ and rotations $\bigl(\begin{smallmatrix}\cos\theta&-\sin\theta\\\sin\theta&\cos\theta\end{smallmatrix}\bigr)$ with polynomial-time approximable entries, and first-two-qubit $\mathrm{SWAP}$ (acting as identity below their arity), closed under composition $U \circ V$, binary branching $\Br[U,V]$ (identity at length $1$, $U_{n-1}\oplus V_{n-1}$ for $n \ge 2$), and width-one threshold-one recursion $F=\Q_1[g,h,p\mid B_0,B_1]$, where $g,h,p$ are earlier operator terms, $B_0,B_1\in\{F,\id\}$ are branch choices, and $V_n$ denotes the length-$n$ member of any operator family $V$:
\[
 F_1=g_1,\qquad F_n=h_n((B_0)_{n-1}\oplus(B_1)_{n-1})p_n\quad(n\ge2).
\]
The direct sum acts on the two first-bit sectors and multiplication denotes composition (rightmost factor first). The empty register, when needed, has the one-dimensional identity operator. Construction \emph{rank} is $0$ on initial gates, $\max$ under composition and branching, and $1 + \max(\operatorname{rank}(g), \operatorname{rank}(h), \operatorname{rank}(p))$ at $\Q_1$. Write $\mathcal{A}_{\{1\}}^{[d]}$ for terms of construction rank at most $d$. The same convention applies to the other algebras. Omitting a rank superscript denotes the union over all finite construction ranks. Minimum realization rank is the least construction rank of a term realizing the specified operator or task under its stated interface.
\begin{itemize}
\item \textbf{Deterministic Reversible Step Recursion $\mathsf{DSR}_{\{1\}}^{[d]}$:} Same syntax and rank, generated strictly by reversible local permutations ($\mathrm{NOT}$, $\mathrm{SWAP}$, $\mathrm{CNOT}$, $\mathrm{Toffoli}$, fixed-prefix permutations) acting as permutation matrices on $\{0,1\}^n$.
\item \textbf{Probabilistic Step Recursion $\PSR_{\{1\}}^{[d]}$:} Extends $\mathsf{DSR}_{\{1\}}^{[d]}$ with the single one-bit doubly-stochastic fair-coin gate $\mathrm{COIN} = \frac{1}{2}\begin{pmatrix}1&1\\1&1\end{pmatrix}$, acting on probability vectors in $\Delta(\{0,1\}^n) \subset \mathbb{R}_{\ge 0}^{2^n}$. Every term denotes a doubly-stochastic nonnegative matrix at every length $n$.
\item \textbf{Projection Step Recursion $\mathcal{P}_{\{1\}}^{[d]}$:} Extends $\mathcal{A}_{\{1\}}^{[d]}$ with the single rank-$0$ first-qubit projector $\Pi_1 = \ket{1}\bra{1}$.
\end{itemize}
For $N\ge1$ and $z\in\{0,1\}^N$, the leading-bit acceptance of $U\in\mathcal A_{\{1\}}$ (resp.\ $S\in\PSR_{\{1\}}$) is $p_U(z) := \|(\Pi_1 \otimes I_{2^{N-1}}) U_N \ket{z}\|_2^2$ (resp.\ $p_S(z) := \sum_{y \in \{0,1\}^N : y_0 = 1} (S_N e_z)_y$). Deterministic acceptance uses the latter formula with a permutation matrix, hence is $0$ or $1$. For a fixed rank $d$, $\QSR_{\mathrm{pad}}^{[d]}$ (resp.\ $\PSR_{\mathrm{pad}}^{[d]}$, $\mathsf{DSR}_{\mathrm{pad}}^{[d]}$) is the class of languages $L \subseteq \{0,1\}^*$ recognized with bounded error $\epsilon \le 1/3$ (zero error for $\mathsf{DSR}$) by some $U \in \mathcal{A}_{\{1\}}^{[d]}$ (resp.\ $\PSR_{\{1\}}^{[d]}$, $\mathsf{DSR}_{\{1\}}^{[d]}$) and polynomial $p$ under direct leading-bit readout on $\phi^p(x)$. Restricting $p$ to $p(n) = O(n+1)$ (or an indicated asymptotic bound $O(n^k)$) defines the corresponding subscripted classes $\QSR_{\mathrm{lin}}^{[d]}, \PSR_{\mathrm{lin}}^{[d]}, \mathsf{DSR}_{\mathrm{lin}}^{[d]}$ (resp.\ $\mathsf{DSR}_{O(n^k)}^{[d]}$). Likewise, $\FQSR_{\mathrm{pad,len}}^{[d]}$ (resp.\ $\mathsf{FPSR}_{\mathrm{pad,len}}^{[d]}$) denotes the class of functions $f:\{0,1\}^*\to\{0,1\}^*$ with polynomial-time computable output length $m(n)$ whose leading $m(n)$ output wires equal $f(x)$ with error at most $1/3$ under $\phi^p(x)$ for some term of rank at most $d$ in $\mathcal{A}_{\{1\}}^{[d]}$ (resp.\ $\PSR_{\{1\}}^{[d]}$). The analogous deterministic class is $\mathsf{FDSR}_{\mathrm{pad,len}}^{[d]}$, with exact output. Without the subscript $\mathrm{len}$, the three functional classes use the prefix-free code $\widetilde y=0y_1\cdots0y_{|y|}11$: a successful measured output begins with $\widetilde{f(x)}$. All function classes consist of total, polynomially output-bounded string functions. The conventional classes $\mathbf{FP},\mathbf{FBPP},\FBQP$ use the corresponding polynomial-time deterministic, randomized and quantum output conventions. Appending $\mathrm{len}$ restricts each to polynomial-time computable length depending only on input length.
\end{definition}

The unitary fixed-window synthesis is inherited from~\cite{OsipovQSR2026}. The stochastic controlled-coin version is included here.
\begin{lemma}[Exact fixed-window gates, including short-register conventions]\label{lem:fixed-window}
Every fixed $w$-wire unitary with polynomial-time computable matrix entries is a rank-zero term acting as the identity for register lengths below $w$. Every fixed-window permutation, and every controlled fair coin on a target wire with a computational-basis control predicate on the other wires, has the analogous rank-zero realization in $\mathsf{DSR}$ or $\PSR$.
\end{lemma}
\begin{proof}
A one-wire gate acting on the last of $w$ wires and controlled on a specified string of the first $w-1$ wires is obtained by $w-1$ nested binary branches, with identity on the unused branches. It is exactly the identity below length $w$. Adjacent swaps are obtained by fixing a prefix and applying the first-two-wire swap. Conjugation by any fixed wire permutation moves the target to the last wire. At shorter lengths the conjugating term and its inverse cancel. In this way any two-level gate on an edge of the $w$-dimensional binary cube is available. Transpositions along cube paths conjugate such a gate to any pair of basis states. A finite two-level elimination of the fixed $2^w$-dimensional unitary proves the claim. For each two-level matrix $V\in U(2)$, diagonal phases on its two basis states reduce its first column to $(a,b)^{\mathsf T}$ with $a,b\ge0$ and $a^2+b^2=1$. Orthogonality makes the second column a unit phase times $(-b,a)^{\mathsf T}$. Hence $V$ is a product of diagonal phases and an allowed real rotation (zero entries need no phase extraction). A phase on either basis state is obtained from $\mathrm{PHASE}$ by conjugating with $X$ if necessary. This also implements a common phase without discarding it. For this fixed matrix the zero and nonzero pivots can be fixed in the decomposition. Arithmetic, square roots and division by fixed nonzero computable constants preserve polynomial-time approximability of the entries (cf.~\cite[Prop.~3.3]{NishimuraOzawa2009}). This is existence for each fixed matrix, not a uniform exact synthesis algorithm from arbitrary programs for computable entries. The same construction gives all permutations by transpositions. In $\PSR$, a permutation routes the desired pair of basis states to a pair differing only on the last wire, a controlled coin averages the two, and the inverse permutation restores the labeling. Disjoint pair averages implement any specified controlled coin. If the desired unitary has algebraic entries, the same elimination uses only algebraic local matrices, including the normalized two-level factors, and their controlled variants.
\end{proof}

Fixed-width local unitaries (or reversible permutations) on the first $w$ bits have rank $0$ by Lemma~\ref{lem:fixed-window}, $\Fx_w[V]$ (nesting $\Br[V,V]$ $w$ times) preserves rank, and the basic width-one primitives have ranks:
\begin{align*}
\Rm_1 &= \Q_1[\id, \id, \mathrm{SWAP} \mid \Rm_1, \Rm_1] \quad (\text{rank } 1), \\
D &= \Q_1[\id, \mathrm{SWAP}, \id \mid D, \id] \quad (\text{rank } 1), \\
P &= \Q_1[\id, \Rm_1, \id \mid P, \id] \quad (\text{rank } 2),
\end{align*}
together with the term
\[
\Sk[V] = \Q_1[\id, \Br[\id, V], \id \mid \Sk[V], \id],
\]
of rank $\operatorname{rank}(V)+1$,
satisfying $\Rm_1(bW) = Wb$, $\Rp_1 = \Rm_1^{-1}$, $\Rm_k := \Rm_1^k$ and $\Rp_k := \Rp_1^k = \Rm_k^{-1}$ ($k \ge 1$), $D(H_j 0 W) = H_{j+1} W$, $\Sk[V](H_j W) = H_j V(W)$, and $P(H_j W) = W 1 0^j$. Also $\mathrm{Rev} = \Q_1[\id, \Rm_1, \id \mid \mathrm{Rev}, \mathrm{Rev}]$ reverses the register at rank $2$. Inverses used here are native terms: for a unitary or permutation term, reverse composition, invert both branching operands, and replace $F=\Q_1[g,h,p\mid B_0,B_1]$ by $F^{-1}=\Q_1[g^{-1},p^{-1},h^{-1}\mid C_0,C_1]$, where $C_b=F^{-1}$ if $B_b=F$ and $C_b=\id$ otherwise. This follows by induction on register length, preserves construction rank, and is used only for invertible unitary or permutation terms (not for a fair coin or a projection).

The Josephus permutation was used as a native length selector in~\cite{OsipovQSR2026}. We use the ordered prefix property below for joint output extraction.
\begin{lemma}[Josephus selection at a power-of-two stride]\label{lem:josephus}
Let $J=\Q_1[\id,\id,\Rm_1\mid J,J]$. For every integer $a\ge1$ and every register length $N$, the first $\lfloor N/2^a\rfloor$ wires after $J^a$ are precisely the original zero-based wires $2^a-1,2\cdot 2^a-1,\ldots,\lfloor N/2^a\rfloor 2^a-1$, in that order. The displayed term has construction rank at most two for each fixed $a$.
\end{lemma}
\begin{proof}
On a list of length at least two the down-gate rotates the first item to the end, removes the next item from further recursion, and recurses on the remaining list. Until all original odd-indexed items have been removed, their order is exactly $1,3,\ldots,2\lfloor N/2\rfloor-1$. Thus $J$ has the claimed prefix property at every length, including odd lengths. Inductively, the first $\lfloor N/2^{a+1}\rfloor$ odd-indexed entries of this prefix are the required entries of the original list. The identity $\lfloor\lfloor N/2^a\rfloor/2\rfloor=\lfloor N/2^{a+1}\rfloor$ completes the induction. All maps are wire permutations and therefore preserve arbitrary entanglement.
\end{proof}

\section{Rank-one transfer and regularity}\label{sec:rank1}
\subsection{Transfer representation and minimal quotient}
The unitary finite-transfer representation is inherited from~\cite{OsipovQSR2026}. The proof below treats all three gate models and provides explicit dimension estimates.
\begin{lemma}[Self-contained rank-one matrix-product transfer representation]\label{lem:rank1-mpo}
For every fixed rank-one term $F$ in the unitary, stochastic or projection algebra, there are fixed finite matrices $M_{ab}$, $a,b\in\{0,1\}$, and vectors $\ell,v$ such that for every length $N\ge1$,
\[
\langle y|F_N|z\rangle=\ell M_{y_1z_1}\cdots M_{y_Nz_N}v.
\]
All weights can be chosen nonnegative for $\PSR$. A rank-one recursion with maximum local width $w$ requires dimension $2^{O(w)}$. Products multiply dimensions and finite branching adds dimensions. In particular the dimension is $2^{O(sw)}$ when $s$ bounds the number of local pieces and rank-one recursions in a fixed composition/branching description (counting rank-zero pieces as well).
\end{lemma}
\begin{proof}
Regard the matrices as transitions of a finite weighted automaton reading the paired alphabet $(y_i,z_i)$. A fixed-width term buffers both words' initial $w$ bits and assigns the corresponding matrix entry on completing the buffer, then checks equality of all remaining pairs. For shorter lengths the final weights of the buffer states are the actual short-length matrix entries. Composition is the sitewise contraction over the intermediate bit, with matrices $\sum_b M^U_{ab}\otimes M^V_{bc}$, and the corresponding tensor boundary vectors. For branching, buffer the first pair. When a second pair arrives, enter the appropriate constituent automaton if the first pair is $(b,b)$, and otherwise assign zero. The final weights for a one-pair word give the stipulated identity at length one. These operations preserve nonnegativity.

For a rank-one recursion $F=\Q_1[g,h,p\mid F_0,F_1]$, take $w\ge2$ bounding the support of $p,h,g$ at all lengths. At remaining lengths $\ge w$ the down/up gates are fixed $w$-wire matrices $p,h$ (including identity extensions on unused wires). Buffer the first $w-1$ pairs. In the resulting active state store $u=z_1\cdots z_{w-1}$ and $r=y_1\cdots y_{w-1}$, the entering down-carry and required return-carry. On reading the next pair $(y_i,z_i)$, contract the local tensor over $b\in\{0,1\}$ and $u',r'\in\{0,1\}^{w-1}$: the contribution to the new active state $(u',r')$ is
\[
\sum_{b:F_b=F}\langle r,y_i|h|b,r'\rangle\langle b,u'|p|u,z_i\rangle.
\]
If $F_b=\id$, the contribution instead enters a stopped state with weight
\[
\sum_{b:F_b=\id}\sum_{u'}\langle r,y_i|h|b,u'\rangle\langle b,u'|p|u,z_i\rangle.
\]
Thereafter the stopped state enforces $y_j=z_j$ for every unread pair. This contraction includes all $w-1$ suffix wires affected by the terminating up-gate. In an active state at the end, the final weight is $\langle r|F_{w-1}|u\rangle$, the exact fixed finite remaining recursion, not an assumed identity. If fewer than $w-1$ pairs were ever read, the buffer final weight is the actual $\langle y|F_N|z\rangle$. The formula follows recursively by inserting resolutions of identity between $p$, the child and $h$: each bulk step processes the next unread input/output pair and leaves exactly the two $(w-1)$-wire indices for the next depth. No further unprocessed wire participates in a stopped descendant. This establishes the representation for every length, with at most $O(4^w)$ buffer and active states. For $\PSR$ every contraction sums products of nonnegative matrix entries, as required. The structural constructions above complete the induction.
\end{proof}

\begin{lemma}[Minimal reachable-observable quotient and uniform boundedness]\label{lem:min-quotient}
Let $\mathcal{W} = (\{\ell_a\}_{a\in\{0,1\}}, \{N_0, N_1\}, v)$ be any finite-dimensional real weighted automaton (row vectors $\ell_a$, column $v$, word product $N_w=N_{w_1}\cdots N_{w_{|w|}}$, with $N_{\emptyset}=I$) ($N_0, N_1 \in \mathbb{R}^{D_0 \times D_0}$) satisfying $\ell_{z_1} N_{z_2\cdots z_N} v \in [0, 1]$ for all $z \in \{0,1\}^+$. Let $R := \operatorname{span}\{N_w v : w \in \{0,1\}^*\} \subseteq \mathbb{R}^{D_0}$, $O := \operatorname{span}\{\ell_a N_u : a \in \{0,1\},\; u \in \{0,1\}^*\} \subseteq (\mathbb{R}^{D_0})^*$, and $V_{\min} := R / (R \cap O^\perp)$ ($O^\perp$ is the annihilator of $O$, with $\dim V_{\min}=d\le D_0$). Then the induced maps $\bar N_b[r]=[N_br]$, $\bar v=[v]$ and $\bar\ell_a([r])=\ell_a r$ preserve all outputs. For some $C\ge1$, the quotient norms satisfy $\|\bar N_w\|_2,\|\bar N_w\bar v\|_2,\|\bar\ell_a\bar N_u\|_2\le C$ uniformly over words $u,w$ and $a\in\{0,1\}$.
\end{lemma}
\begin{proof}
Clearly $R$ is $N_b$-invariant and $O^\perp$ is $N_b$-invariant (since $f \in O \implies f N_b \in O$), so $R \cap O^\perp$ is $N_b$-invariant and $N_b$ descends cleanly to $V_{\min}$ without altering any pairing $f(r)$ ($f \in O, r \in R$). If $d=0$, all quotient maps and vectors vanish. Otherwise choose $d$ vectors $r_i = [N_{w_i} v] \in V_{\min}$ ($1 \le i \le d$) forming a basis of $V_{\min}$, and $d$ induced functionals $f_j=\bar\ell_{a_j}\bar N_{u_j}$ forming a basis of $V_{\min}^*$. Such a basis exists since the restrictions of $O$ separate quotient points. Then the $d \times d$ pairing matrix $P_{ji} := f_j(r_i) = \ell_{a_j} N_{u_j w_i} v$ is invertible. For every word $x \in \{0,1\}^*$, the matrix $A(x)$ of $\bar N_x$ in the basis $\{r_i\}$ satisfies $(P A(x))_{ji} = f_j(\bar N_x r_i) = \ell_{a_j} N_{u_j x w_i} v \in [0, 1]$, so every entry of $P A(x)$ lies in $[0, 1]$, giving $\|P A(x)\|_2 \le \|P A(x)\|_F \le d$ and therefore $\|A(x)\|_2 \le d \|P^{-1}\|_2$ uniformly over all $x \in \{0,1\}^*$. Norm equivalence gives the operator bound. Multiplying by the fixed norms of $\bar v,\bar\ell_0,\bar\ell_1$ gives the vector and dual bounds.
\end{proof}

\subsection{Rank-one barriers and padded regularity}

Bounded-error regularity for ordinary one-way quantum automata has established precedents, including Brodsky--Pippenger~\cite{BrodskyPippenger2002} and the general trace-preserving model of Li et al.~\cite{LiQiu2012}. The additional issue here is the specified polynomial-length input header in the SR transfer representation. Ordinary automata regularity alone does not justify removing a length-dependent header.

\begin{theorem}[Unpadded trace-balance law and one-ancilla jump]\label{thm:unpadded-balance}
\begin{enumerate}
\item Let a unitary term $U\in\mathcal A_{\{1\}}^{[d]}$ or a stochastic term $S\in\PSR_{\{1\}}^{[d]}$ of arbitrary rank $d\ge0$ recognize $L$ with error $\epsilon<1/2$ by unpadded leading-bit readout on nonempty inputs. For $n\ge1$ put $A_n=\{y\in\{0,1\}^n:y_0=1\}$, let $\mathbf1$ be the all-ones column of length $2^n$, and $\mathbf1_{A_n}$ its accepting-set indicator column. Then
\begin{align*}
\sum_x p_U(x)&=\tr(U_n^\dagger(\Pi_1\otimes I_{2^{n-1}})U_n)=2^{n-1},\\
\sum_x p_S(x)&=\mathbf1_{A_n}^{\mathsf T} S_n\mathbf1=2^{n-1}.
\end{align*}
Both sums range over $\{0,1\}^n$, forcing
\[
\frac{1/2 - \epsilon}{1 - \epsilon}\, 2^n \;\le\; |L_n| \;\le\; \frac{1/2}{1 - \epsilon}\, 2^n \qquad (\forall n \ge 1).
\]
In particular, no unpadded unitary or doubly-stochastic term of any rank recognizes $\mathrm{AND}$, $\mathrm{OR}$, or any sparse, finite, or cofinite language.
\item Unpadded rank one computes exact $\mathrm{PARITY}$ via $F_{\mathrm{par}} = \Q_1[\id, \mathrm{CNOT}_{1\to 0}, \id \mid F_{\mathrm{par}}, F_{\mathrm{par}}]$.
\item With a single zero ancilla $\ket{0,x}$, the rank-one reversible term
\[
 F_{\mathrm{AND}}=\Q_1[X,\mathrm{SWAP},\mathrm{SWAP}\mid\id,F_{\mathrm{AND}}]
\]
computes exact $\mathrm{AND}$ into bit $0$. Complementing the data bits before the computation and the output bit afterwards gives $\mathrm{OR}$ at the same rank (De Morgan's law).
\end{enumerate}
\end{theorem}
\begin{proof}
(1) The first identity follows from the Born rule and cyclicity of trace, since $U_nU_n^\dagger=I$. The second uses $p_S(x)=\mathbf1_{A_n}^{\mathsf T}S_ne_x$ and $S_n\mathbf1=\mathbf1$. It is not a squared-amplitude identity. In either case, summing the acceptance bounds on $L_n$ and its complement gives $|L_n|(1-\epsilon)\le 2^{n-1}\le |L_n|+(2^n-|L_n|)\epsilon$. For (2), recursion computes parity on the suffix before adding the suffix parity to the first bit. For (3), at input $0bW$, the first swap yields $b0W$. The branch $b=0$ leaves the tail unchanged and the branch $b=1$ applies $F_{\rm AND}$ to $0W$. The last swap gives leading bit $b\land\mathrm{AND}(W)$, with the length-one base $X(0)=1$. To complement just the data, use $\Br[C,C]$ with $C=\Q_1[X,X,\id\mid C,C]$, then apply $X$ to the leading output after $F_{\rm AND}$. All three terms have rank at most one.
\end{proof}

\begin{theorem}[Constant-width ROBP collapse of padded rank-one QSR and $\ACz$ incomparability]\label{thm:rank1-robp}
Let $U$ be any rank-one measurement-free QSR term (width-one recursion, arbitrary fixed local gate arities and constants, transfer dimension $D$ from Lemma~\ref{lem:rank1-mpo}) recognizing $L \subseteq \{0,1\}^*$ with error $\epsilon < 1/2$ under any fixed-per-length header $h_n$ (even noncomputable). Then:
\begin{enumerate}
\item For every $n \ge 1$ and every cut $0 \le k \le n$, the number of $L_n$-inequivalent length-$k$ prefixes is bounded by the $n$-independent constant
\[
M(D, \epsilon) \;=\; \left\lfloor \left(1 + \frac{2}{1 - 2\epsilon}\right)^{D^2} \right\rfloor.
\]
\item With polynomial-time approximable gates and polynomial padding, in nonuniform circuit notation,
\[
\QSR_{\mathrm{pad}}^{[1]} \;\subseteq\; \mathrm{Width}\text{-}O(1)\text{-}\mathrm{ROBP} \cap \TCo \;\subseteq\; \NCo \cap \NCt.
\]
\item $\mathrm{EQ}$ (equal-half equality $\{uu\}$), $\mathrm{MAJORITY}$ ($\{x:|x|_1\ge|x|/2\}$), $\mathrm{PALINDROME}$ ($\{x:x=x^R\}$), $\mathrm{IP}$ (inner product mod~$2$, $\{uv:|u|=|v|,\ u\cdot v=1\}$), and $\mathrm{DISJ}$ (disjointness $\{uv:|u|=|v|,\ \forall i,\ u_i v_i=0\}$) all lie strictly outside $\QSR_{\mathrm{pad}}^{[1]}$. Both $\PSR_{\mathrm{pad}}^{[1]}$ and $\QSR_{\mathrm{pad}}^{[1]}$ are unconditionally incomparable with $\ACz$.
\end{enumerate}
\end{theorem}
\begin{proof}
Lemma~\ref{lem:rank1-mpo} gives the acceptance transfer $N_a=\sum_bM_{ba}\otimes\overline{M_{ba}}$ on the real Hermitian space of dimension $D^2$, with $A_a=M_{1a}\otimes\overline{M_{1a}}$ for the first output bit. Absorb the header into a row $\ell_n$ (using $A_a$ for its first symbol) and use the tensor boundary vector, denoted $v$ again. Then $p_n(uw)=\ell_nN_uN_wv$. For an empty header and a nonempty prefix, the first-symbol factor instead belongs to that prefix row. At cut zero there is just one prefix. At fixed suffix length $m=n-k$, restrict prefix rows to $\operatorname{span}\{N_wv:|w|=m\}$ and use dual norm $\|\alpha\|=\max_{|w|=m}|\alpha N_wv|$. All prefix rows have norm at most one and inequivalent prefixes are separated by $1-2\epsilon$. Disjoint open balls of radius $(1-2\epsilon)/2$ around representatives lie in the ball of radius $1+(1-2\epsilon)/2$, so volume comparison in dimension at most $D^2$ gives the displayed bound. Merging equivalent prefixes gives the layered ROBP. Its constant-width transition functions compose in logarithmic depth with nonuniform advice.

For the stated $\TCo$ bound, choose $C>1$ bounding the norms of all fixed matrices and boundary vectors, including their sufficiently precise approximations. Use $O(N)$ fractional bits with a sufficiently large constant depending on $C,D,\epsilon$ and $O(N)$ integer bits. In a balanced product tree, entry errors from rounding the leaves and each internal product are $2^{-B}$ times a fixed dimension factor locally. Telescoping over the $O(N)$ nodes gives total error $O(N)C^{O(N)}2^{-B}$. This is smaller than the isolated cutpoint gap for $B$ a sufficiently large multiple of $N$. Each constant-dimension product of $O(N)$-bit numbers uses constant-depth $\TCz$ arithmetic~\cite{HAB2002}. Fixed gate approximations at this precision can be provided as polynomial-size circuit constants. The padded input bits are fixed or copied from $x$. The resulting depth is $O(\log n)$, and $\TCo\subseteq\NCt$ by simulating threshold gates in logarithmic depth.

At the middle cut of length $2m$, equality and palindrome have $2^m$ inequivalent prefixes, distinguished by a copy or reversal of one prefix. For inner product, a unit vector distinguishes any two prefixes differing in that coordinate. For disjointness it distinguishes them by the zero versus one bit. Majority has $m+1$ classes distinguished by a suffix of suitable Hamming weight. Parity is in padded rank one (the parity term of Theorem~\ref{thm:unpadded-balance} on the entire padded word, followed by $X$ to cancel the three header ones), but not in $\ACz$~\cite{FurstSaxeSipser1984}. Equality is in $\ACz$ and not in padded rank one.
\end{proof}

\begin{theorem}[Regularity of polynomially padded weighted automata and the rank-one upper bound]\label{thm:qsr1-reg}
Let $\mathcal{W} = (\{\ell_a\}_{a\in\{0,1\}}, \{N_0, N_1\}, v)$ be any finite-dimensional real weighted automaton (matrices $N_0, N_1 \in \mathbb{R}^{D_0 \times D_0}$) whose output $\ell_{z_1} N_{z_2\cdots z_N} v$ lies in $[0, 1]$ for all $z \in \{0,1\}^+$. Fix any nonnegative integer-valued polynomial $p(n)$ of arbitrary degree $k \ge 0$ and define the polynomially padded acceptance function $p_{\mathcal{W}}(\phi^p(x)) := \ell_0 N_0^{n-1} N_1 N_0^{p(n)} N_1 N_0^{11p(n)+6} N_1 N_x v$ ($n = |x| \ge 1$). If $\mathcal{W}$ recognizes $L \subseteq \{0,1\}^*$ with isolated cutpoint ($p_{\mathcal{W}}(\phi^p(x)) \in [0,\epsilon]\cup[1-\epsilon,1]$ for some $\epsilon < 1/2$), then $L \in \REG$. In particular, by Lemma~\ref{lem:rank1-mpo}, for every bounded-error rank-one unitary term $U \in \mathcal{A}_{\{1\}}^{[1]}$ (even with arbitrary irrational phases and singular non-commuting transfer matrices):
\[
\QSR_{\mathrm{pad}}^{[1]} \;\subseteq\; \REG .
\]
\end{theorem}
\begin{proof}
Use the minimal quotient of Lemma~\ref{lem:min-quotient}, suppressing bars on its induced maps and vectors. If its dimension is zero, the language is empty on nonempty words. Otherwise write $K=\overline{\{N_w:w\in\{0,1\}^*\}}$ for its compact matrix semigroup and equip the quotient with $\|z\|_* =\sup_{A\in K}\|Az\|_2$, an equivalent norm for which both generators are contractions. Bounded powers give a real invariant splitting $N_0=U\oplus E$ with $U$ semisimple on the unit circle, $\rho(E)<1$, and projection $\Pi$ onto the reversible summand. If this summand is zero, the initial factor $N_0^{n-1}$ tends to zero and the remaining factors are bounded, so the language is finite. Otherwise proceed with $U$. Let $T=\overline{\{U^t:t\in\mathbb Z\}}$, a compact abelian Lie group with connected component $T^\circ$ and cyclic component group of order $m_0$. In the header row $\ell_n=\ell_0N_0^{n-1}N_1N_0^{p(n)}N_1N_0^{11p(n)+6}N_1$, replace growing powers $N_0^r$ by $U^r\Pi$ and keep constant powers exactly. The resulting $\widetilde\ell_n$ differs by $o(1)$ in dual norm, uniformly when paired with $N_xv$, since the latter are bounded.

We use the following compactness argument: if, for large $n$, a continuous header row $f_j(U^n)$ with $j=n\bmod m$ separates acceptance and rejection by a fixed positive gap (possibly outside $[0,1]$), then the recognized language is regular. Indeed, for prefixes $u,u'$ of large lengths, sufficiently close triples $(|u|\bmod m,U^{|u|},N_u)$ give arbitrarily close values $f_j(U^{|u|+|w|})N_uN_wv$ for every common suffix $w$ by uniform continuity, compactness and boundedness. Thus these prefixes are Myhill--Nerode equivalent. A finite cover and the finitely many short prefixes give finite index. When $p$ is constant or linear (its linear coefficient is integral), $\widetilde\ell_n$ has exactly this form with modulus one, proving these cases.

Suppose $\deg p=k\ge2$. As $k!p\in\mathbb Z[n]$, take $L_0=m_0k!$ so that $p(n+L_0)\equiv p(n)\pmod{m_0}$. For $n\equiv j\pmod{L_0}$ the approximating header is
\[
\widetilde\ell_n=F_j(U^n,U^{p(n)-p(j)}),
\]
where $F_j:T\times T^\circ\to V_{\min}^*$ is continuous (the three replaced powers are $U^{n-1}$, $U^{p(j)}t$, and $U^{11p(j)+6}t^{11}$, each followed by $\Pi$).

To control all reachable vectors of a given length, put $S_n=\{N_xv:|x|=n\}$ in the compact hyperspace of nonempty compact subsets of a closed $\|\cdot\|_*$-ball containing $v$. With its Hausdorff metric, $\Phi(S)=N_0S\cup N_1S$ is nonexpansive and $S_n=\Phi^n(S_0)$. The omega-limit set $\Omega$ of this orbit is compact and $\Phi$ maps it onto itself. A surjective nonexpansive map of a compact metric space is an isometry: if a pair $X,Y$ at distance $D$ loses $\delta>0$, take simultaneous backward orbits. Two backward pairs at times $-a,-b$ ($a<b$) are within $\delta/3$ coordinatewise by compactness. Applying $\Phi^b$ gives $D\le d(\Phi^{b-a}X,\Phi^{b-a}Y)+2\delta/3\le D-\delta/3$, a contradiction. Therefore $\Phi|_\Omega$ is an isometry. There is $S_*\in\Omega$ with $d_H(S_n,\Phi^n S_*)\to0$: choose $S_{n_i}\to Y\in\Omega$ and a subsequence with $\Phi^{-n_i}Y\to S_*$. Nonexpansiveness gives, for all $n\ge n_i$, an error at most $d_H(S_{n_i},Y)+d_H(\Phi^{-n_i}Y,S_*)$.

The closure $G$ of the powers of $\Phi|_\Omega$ in the uniform metric is a compact abelian group (equicontinuity and Arzel\`a--Ascoli). Set $g=(U,\Phi|_\Omega)$ and $K_0=\overline{\{g^{L_0t}:t\ge0\}}\subseteq T\times G$. For each residue $j$ the sequence
\[
(g^{L_0t},U^{p(L_0t+j)-p(j)})
\]
is dense in $K_0\times T^\circ$ with dense tails. Indeed, for characters $\chi$ of $K_0$ and $\psi$ of $T^\circ$, its character value is $\exp(2\pi i(\alpha t+\gamma r(t)))$, where $r(t)=(p(L_0t+j)-p(j))/m_0$ is an integer-valued polynomial of degree $k$, $\chi(g^{L_0})=e^{2\pi i\alpha}$ and $\psi(U^{m_0})=e^{2\pi i\gamma}$. If $\psi\ne1$, $\gamma$ is irrational because $U^{m_0}$ generates a dense subgroup of the connected group $T^\circ$. Otherwise a nontrivial $\chi$ has $e^{2\pi i\alpha}\ne1$. Weyl's criterion and polynomial equidistribution~\cite{Weyl1916} give the claim.

Put $\Delta=1-2\epsilon$. Take $n_0$ so large that both the header approximation (on the bounded ball) and the Hausdorff orbit approximation (multiplied by the common dual-norm bound of the $F_j$) are less than $\Delta/32$ for all $n\ge n_0$. Fix $n_1\ge n_0$ of residue $j$ and $z=N_xv\in S_{n_1}$. For any $t'\in T^\circ$, density supplies arbitrarily large $n$ of residue $j$ for which $(U^n,\Phi^n S_*,U^{p(n)-p(j)})$ is arbitrarily close to $(U^{n_1},\Phi^{n_1} S_*,t')$. Thus some $z'\in S_n$ is close to $z$, within the sum of the two orbit errors plus an arbitrarily small error. Continuity of $F_j$ and the header error show that $F_j(U^{n_1},t')z$ is within $\Delta/4$ of a true acceptance value at length $n$. Its image as $t'$ varies therefore lies in two disjoint closed intervals $[-\Delta/4,\epsilon+\Delta/4]$ and $[1-\epsilon-\Delta/4,1+\Delta/4]$. Connectedness puts the entire image in one interval. At the actual phase $U^{p(n_1)-p(j)}$ the interval agrees with the decision at $x$, by the header error. Freeze $t'=1$. The rows $f_j(U^n)=F_j(U^n,1)$ separate with gap at least $\Delta/2$ for all large $n$. The compactness argument with modulus $L_0$ completes the proof.
\end{proof}

\begin{theorem}[Perron--Frobenius regularity collapse of padded rank-one $\PSR$]\label{thm:psr-reg}
For every nonnegative integer-valued polynomial $q(n)$ and every bounded-error rank-one Probabilistic Step Recursion term $S \in \PSR_{\{1\}}^{[1]}$ of nonnegative transfer dimension $D$, the language recognized by $S$ on $\phi^q(x)$ is regular:
\[
\PSR_{\mathrm{pad}}^{[1]} \;\subseteq\; \REG.
\]
Moreover, on the unary slice $x = 0^n$, the acceptance sequence $p_S(\phi^q(0^n))$ converges exponentially to an eventually periodic sequence whose period $L'$ has every prime factor at most $D$, independently of the degree of $q$.
\end{theorem}
\begin{proof}
Lemma~\ref{lem:rank1-mpo} gives nonnegative transfer matrices $T_a=M_{0a}+M_{1a}$ and $A_a=M_{1a}$, with acceptance $\ell A_{z_1}T_{z_2\cdots z_N}v\in[0,1]$. Regularity follows from Theorem~\ref{thm:qsr1-reg}. For the unary refinement, trim states to those reachable from some $\ell A_a$ and co-reachable to $v$. This preserves all contributing paths. If none remain, acceptance is identically zero. Otherwise, for each surviving pair $i,j$ choose words $u,w$ and $a$ with $c_i=(\ell A_a T_u)_i>0$, $d_j=(T_wv)_j>0$. Then $c_i(T_x)_{ij}d_j\le1$ for all $x$, so every product of trimmed matrices is uniformly bounded.

Write $M=T_0$. Its powers are bounded, hence peripheral eigenvalues are semisimple. Each irreducible diagonal block of spectral radius one has peripheral roots of unity of order dividing its period $h_r\le D$ (Perron--Frobenius). Thus $M^t=P_{t\bmod L}+O(\rho^t)$ for some $\rho<1$, with $L=\operatorname{lcm}_r h_r$ (empty lcm $1$). For any integer-valued polynomial $q$ of degree $k$, $k!q\in\mathbb Z[n]$ by the finite-difference expansion in binomial polynomials. Consequently $q(n)$ modulo $L$ has period
\[
L'=\prod_{p^e\parallel L}p^{e+v_p(k!)}:
\]
shifting by $L'$ preserves $k!q(n)$ modulo $p^{e+v_p(k!)}$, and division by $k!$ gives the required congruence modulo $p^e$. In $\ell A_0 M^{n-1}T_1M^{q(n)}T_1M^{11q(n)+6}T_1M^n v$, replace each growing power by its periodic limit and retain constant powers exactly. Every growing exponent is $\Omega(n)$ and all products are bounded, so the error is exponentially small. The resulting unary sequence is $L'$-periodic and all prime divisors of $L'$ divide $L$, hence are at most $D$.
\end{proof}

\begin{theorem}[Superpolynomial rank-one quantum--stochastic transfer-dimension separation]\label{thm:rank1-qsr-vs-psr}
For each odd prime $p$, let $L_p=\{x:p\mid |x|\}$. A width-one unitary term of construction rank at most one recognizes $L_p$ on $\phi^0$ with one-sided error at most $1/3$, local gate arity $O(1+\log\log p)$, and acceptance-transfer dimension $(1+\log p)^{O(1)}$. Here acceptance-transfer dimension means the dimension of a representation $\ell_{z_1}N_{z_2\cdots z_N}v$ for leading-bit acceptance, as in Lemma~\ref{lem:min-quotient}. Conversely any representation of the raw leading-bit acceptance of a rank-one stochastic recognizer, with nonnegative matrices and boundary vectors, recognizing $L_p$ on arbitrary polynomial padding $\phi^q$ with error less than $1/2$, has dimension at least $p$. The language also has an exact rank-one reversible recognizer on $\phi^0$. Thus the minimum nonnegative stochastic transfer dimension grows faster than every fixed power of the unitary upper bound as $p\to\infty$ (the stochastic lower bound is exponential in the bit length of $p$).
\end{theorem}
\begin{proof}
Adapt the prime-modulus quantum automaton construction of Ambainis--Freivalds~\cite{AmbainisFreivalds1998}. Put $b=\lceil\log_2(12\ln(4p)+1)\rceil$, $r=2^b$. Independent uniform $k_j\in\{0,\ldots,p-1\}$ for $0\le j<r$ give, for every nonzero $m\bmod p$, mean-zero phases $Z_j=e^{2\pi i k_jm/p}$. Hoeffding on their real and imaginary parts bounds $\Pr(|r^{-1}\sum Z_j|^2\ge1/3)$ by $4e^{-r/12}$. The union bound over $p-1$ residues gives a fixed tuple with squared means less than $1/3$.
For $n=|x|\ge b+1$, the first $b+1$ wires of $\phi^0(x)$ are zero. Leave wire zero as output and prepare the following $b$ wires in $r^{-1/2}\sum_j e^{-2\pi i k_j(8-b)/p}\ket j$. On the suffix after wire zero apply $F=\Q_1[I,h_0,p_0\mid F,F]$, with $p_0$ the fixed $(b+1)$-wire permutation $\ket{j,a}\mapsto\ket{a,j}$ and $h_0\ket{a,j}=e^{2\pi i k_j/p}\ket{j,a}$, both identity below arity $b+1$. Induction on suffix length shows that the traveling index returns unchanged, with one phase factor per trailing symbol. No data bit controls the recursion. The number of factors is $2n+8-b$. Apply $H^{\otimes b}$ and flip the output bit exactly on zero index. The acceptance probability is $|r^{-1}\sum_j e^{4\pi i k_j n/p}|^2$, which equals one at multiples of $p$ and is below $1/3$ otherwise. For each of the finitely many lengths $N=2n+9$ with $n\le b$, cancel the uncorrected term and set the desired constant leading bit on padded inputs by a fixed length-selective permutation/unitary: an $N$-wire gate $V$ followed by its $(N+1)$-wire extension $V^{-1}\otimes I_2$ acts only at length $N$. All these corrections combine into one fixed-prefix family of width $O(b+1)$, realized by the same finite length-table construction. Its transfer representation buffers at most $O(b+1)$ pairs of bits (Lemma~\ref{lem:rank1-mpo}), not one independent tensor factor per exceptional length. The preparation, recursion, one branch wrapper, readout and correction form a constant number of such transfer factors, each of dimension $2^{O(b+1)}$. Squaring and summing output indices to obtain acceptance costs at most the square of the matrix-product dimension. This proves the claimed polynomial-logarithmic acceptance dimension. Replacing the phases by reversible cyclic increments on $p$ codes of a $\lceil\log_2 p\rceil$-bit register, initialized to $-(8-\lceil\log_2 p\rceil)\bmod p$, and reading residue zero gives the exact reversible version with the same short-length correction.
For the lower bound use the proof of Theorem~\ref{thm:psr-reg}, which applies to any nonnegative acceptance representation bounded on all unpadded words. After trimming, the unary acceptance sequence under any polynomial $q$ approaches a periodic sequence whose prime divisors of the period are at most its dimension $D$. If $D<p$, that period is coprime to $p$. The Chinese remainder theorem supplies arbitrarily large lengths congruent to one another modulo the period but equal to $0$ and $1$ modulo $p$, contradicting the isolated acceptance gap. Thus $D\ge p$. The contribution is the transfer-dimension bound inside rank one, rather than a new finite-automaton fingerprinting method.
\end{proof}

\section{Sharp rank-two universality}\label{sec:main-structure}\label{sec:rank2}\label{sec:barriers}\label{sec:constructive-refinements}\label{sec:latest}\label{sec:strengthen}\label{app:self-contained}
The rank notion and padding are those of Section~\ref{sec:prelim}. The rank-one results above give the obstruction to smaller universal rank. We first prove the uniform expansion and the native compiler lemmas. The compiler concerns bounded-error decision and the specified functional output, with clean lifts proved separately. No unrestricted garbage-free compiler claim is made.

\subsection{Uniform circuit expansion}
We extend the clean-control expansion of~\cite{OsipovQSR2026} to stochastic and projection terms, with explicit costs.
\begin{lemma}[Coherent clean-ancilla uniform circuit expansion at rank $d$]\label{lem:uniform-expand}
Fix any term $F$ of rank $d\ge0$ in $\mathcal A_{\{1\}}^{[d]},\PSR_{\{1\}}^{[d]},\mathsf{DSR}_{\{1\}}^{[d]}$ or $\mathcal P_{\{1\}}^{[d]}$, with constant local gate arity. On $N\ge1$ intrinsic wires and $A=O(1+dN)$ external zero-initialized auxiliary wires there is a logspace-uniform symbolic schedule of at most $C_FN^d$ controlled constant-arity gates from the term's finite gate set and reversible controls. For unitary and projection terms it realizes $\ket\psi\ket{0^A}\mapsto(F_N\ket\psi)\ket{0^A}$, with the unnormalized linear-map interpretation for projection terms. For stochastic and deterministic terms it realizes $v\otimes e_{0^A}\mapsto (F_Nv)\otimes e_{0^A}$ on probability vectors $v$ (including point masses), using no random choices beyond the prescribed controlled coins. Thus the auxiliary wires are restored on every surviving quantum component or every stochastic path. In the unitary expansion, for polynomial-time approximable gate constants, translation to a fixed discrete universal basis up to total error $\epsilon$ costs polynomial-time numerical approximation and Solovay--Kitaev synthesis~\cite{DawsonNielsen2006}, with $\operatorname{polylog}(N/\epsilon)$ overhead per gate. This is separate from the symbolic schedule.
\end{lemma}
\begin{proof}
We construct the reversible control stack inductively on the abstract syntax tree (AST) of $F$. The ket notation below describes unitary and projection terms. In the stochastic and deterministic cases each bit string instead labels a point mass. The same controlled permutations compute and erase the flags pathwise, while an active coin is the stated stochastic kernel, never a coherent amplitude map. Linearity extends the pathwise calculation to probability vectors. For numerical synthesis, let $V$ denote a \emph{whole} symbolic unitary gate, including any activation control. On one extra qubit use $\operatorname{diag}(V,V^\dagger)\in SU(2\dim V)$, with the extra qubit initially zero. Solovay--Kitaev on a fixed inverse-closed special-unitary universal alphabet approximates this matrix in operator norm (not modulo a phase). For $L$ symbolic gates use accuracy $\epsilon/L$ per lift. The telescoping product bound gives error at most $\epsilon$ on the encoded subspace, even with leakage into the auxiliary qubit and with an external reference. The ideal lifts restore that qubit, which is reused. Thus this approximation preserves controlled relative phases and costs only one extra wire. For the symbolic schedule set a root flag to one with $X$ and erase it by $X$ at the end. All calls preserve their supplied activation flag. The constant cost is included below:
\begin{itemize}
\item \emph{Rank-$0$ base gate $V$ (width $w$):} Acts on the first $w$ wires, or is identity if $N<w$ (controlled on the supplied activation qubit $a$, with the controlled projection generator $\Pi_1$ in $\mathcal{P}_{\{1\}}^{[d]}$ implemented as $\ket{0}\bra{0}_a \otimes I + \ket{1}\bra{1}_a \otimes \Pi_1$), costing $1 = O(1)$ elementary $(w+1)$-qubit symbolic controlled gates and $0$ new ancillas.
\item \emph{Composition $U \circ V$:} Run the clean expansion of $V$ (restoring its ancillas to $\ket{0}$), then reuse the exact same ancilla pool for $U$, totaling $\le (C_U + C_V) N^d$ gates on $\max(A_U, A_V) = O(1+dN)$ ancillas.
\item \emph{Branching $\Br[U, V]$:} At $N=1$ use identity. For $N\ge2$, under activation flag $a$, allocate $2$ clean ancillas $(a_0, a_1)$ initialized to $0$. Apply Toffolis $a_0 \oplus= a \land (z_0 = 0)$ and $a_1 \oplus= a \land (z_0 = 1)$ using the top wire $z_0$ (untouched by $U_{N-1}, V_{N-1}$!), run $U_{N-1}$ controlled on $a_0$ then $V_{N-1}$ controlled on $a_1$, and uncompute $(a_0, a_1)$ identically back to $\ket{00}$ using the exact same Toffolis on $(a, z_0)$. Cost: $4 + (C_U + C_V)(N-1)^d \le (C_U + C_V + 4) N^d$ gates and $O(1+dN)$ ancillas.
\item \emph{Width-$1$ recursion $F = \Q_1[g, h, p \mid F_0, F_1]$ (rank $d \ge 1$):} Allocate $N$ prefix-active flag ancillas $a_0, \ldots, a_{N-1}$ initialized to $\ket{0^N}$ and copy the outer activation qubit $a_{\mathrm{ext}}$ into $a_0$ via $a_0 \oplus= a_{\mathrm{ext}}$. Maintain the exact inductive invariant that before down-pass depth $j \in \{0, \ldots, N-2\}$ reaches wire $j$, ancilla $a_j = 1$ iff the computation is active at length $N - j$ (and $a_j = 0$ on all halted branches). At depth $j$, apply $p_{N-j}$ controlled solely on $a_j$ ($O((N-j)^{d-1})$ gates). Then inspect the resulting top wire $b_j$ (which is NOT modified by any descendant recursive call below wire $j$) and update $a_{j+1}$ with at most $1$ Toffoli gate ($a_{j+1} \oplus= a_j$ if $F_0 = F_1 = F$, or $a_{j+1} \oplus= a_j \land (b_j = 0)$ when $F_0 = F, F_1 = \id$, symmetrically for $F_1 = F$, or nothing when $F_0 = F_1 = \id$). At the bottom ($j = N-1$), apply $g_1$ controlled on $a_{N-1}$. On the return pass ($j = N-2, \ldots, 0$), because the recursive call never touched wire $b_j$ and $a_j$ is strictly preserved, $a_{j+1}$ still equals the exact Toffoli predicate of $(a_j, b_j)$, so repeating the identical Toffoli uncomputes $a_{j+1}$ cleanly back to $\ket{0}$ before executing $h_{N-j}$ controlled solely on $a_j$. Finally apply $a_0\oplus=a_{\mathrm{ext}}$ again, clearing the outer activation copy. For $N=1$ this follows immediately after the controlled base gate. Total gates: $C_g+2+\sum_{j=0}^{N-2}(2 + (C_p + C_h)(N-j)^{d-1}) \le C_F N^d$, using $N + O((d-1)N) = O(dN)$ clean ancillas (restored identically to zero on all surviving components or stochastic paths). For uniform generation, flatten the same-constructor descent into its two loops. A frame stores the syntax node, intrinsic length, wire offset, activation-wire index and loop counter/pass. Child calls to $g,h,p$ and to ordinary branching/composition descend the fixed syntax tree. Hence a constant number of $O(\log N)$-bit frames suffices. Assign disjoint auxiliary blocks of size $O(N)$ per nested recursion and constant-size branch blocks per syntax level, reusing them after each clean return. Notice in $\PSR$, Toffolis and reversible controls are deterministic permutations (adding $0$ entropy and $0$ $\mathrm{COIN}$ gates). \qedhere
\end{itemize}
\end{proof}

\subsection{Rank-two input spreading and self-synchronizing markers}
Use three width-one permutations, each with displayed construction rank at most two:
\begin{align*}
\mathrm{Interleave} &:= \Q_1\bigl[\id,\; \Br[\Rp_1, \id],\; \id \;\big|\; \mathrm{Interleave}, \id\bigr], \\
\mathrm{Double} &:= \Q_1\bigl[\id,\; \Br[D, \id],\; \id \;\big|\; \mathrm{Double}, \id\bigr], \\
\mathrm{HalfSplit} &:= \Q_1\bigl[\id,\; \mathrm{CondSlide} \circ \mathrm{FlipLastOnZero},\; \id \;\big|\; \mathrm{HalfSplit}, \id\bigr],
\end{align*}
where $\mathrm{FlipLastOnZero} = \Br[\Rm_1 \circ X \circ \Rp_1, \id]$ (rank $1$) flips the last bit when bit $0$ is $0$, and $\mathrm{CondSlide} = \Rm_1 \circ \Br[\id, D^{-1}] \circ \Rp_1$ (rank $1$) applies $D^{-1}$ conditioned on the last bit being $1$.

\begin{lemma}[Nine-factor rank-two input spreader and cell-$0$ alignment]\label{lem:spread8}
The composition
\[
\mathrm{Spread8}' := P^{-1} \circ \mathrm{Interleave} \circ \mathrm{Double} \circ P^{-1} \circ \mathrm{Interleave} \circ \mathrm{HalfSplit} \circ \mathrm{Rev} \circ \mathrm{Interleave} \circ P
\]
has construction rank $2$ as a displayed term. For every $x\in\{0,1\}^n$ and integers $p\ge2n+2c+24$, $c\ge4$, $\mathrm{Spread8}'(\phi^p(x)) = H_{4p+2n+8}\, B$, where $|B| = 8p$ (independent of $n$), the $p$ bits of $u^R = 0^n 1 x^R 1 0^{p-2n-2}$ occupy the \textbf{zero-based} indices $3 + 8j$ ($0 \le j \le p-1$) of $B$, and all other $7p$ bits of $B$ are zero. Furthermore, composing with $\mathrm{Align}_c := \Sk[\Rp_{16c}] \circ \mathrm{Spread8}'$ (still of construction rank at most $2$) yields $\mathrm{Align}_c(\phi^p(x)) = H_{4p+2n+8}\, B'$ where $B'[0 \ldots 16c-1] = 0^{16c}$ and the framed input $0^n 1 x^R 1$ occupies the zero-based raw indices $16c + 3 + 8j$ ($0 \le j \le 2n+1$), adjacent to cell~$0$ independently of $p$.
\end{lemma}
\begin{proof}
Induction on the unary header length gives
\begin{align*}
\mathrm{Interleave}(H_j W y_1\cdots y_j)&=0 y_1 \cdots 0 y_j 1 W,\\
\mathrm{Double}(H_j 0^k W)&=H_{2j} 0^{k-j} W\quad(k\ge j),\\
\mathrm{HalfSplit}(H_Z W 0)&=H_{\lfloor Z/2\rfloor}0^{\lceil Z/2\rceil} W(Z\bmod 2),\\
P^{-1}(W 1 0^j)&=H_j W.
\end{align*}
For the HalfSplit identity, the delimiter call is inactive on a tail ending in zero. At each enclosing zero the FlipLastOnZero operation toggles the last bit. On odd steps CondSlide then applies $D^{-1}$ to move the delimiter one position left, and on even steps it is inactive. More explicitly, from $H_k0^kW0$ the next enclosing zero becomes $H_k0^{k+1}W1$, and from $H_k0^{k+1}W1$ the next enclosing zero becomes $H_{k+1}0^{k+1}W0$. The $P$ and $D$ return gates act also at the delimiter call when its length exceeds one. The guarded Interleave and Double return gates do not. Tracing $\phi^p(x)=H_n H_p H_{11p+6}x$:
\begin{enumerate}
\item $P$ gives $H_p H_{11p+6} x 1 0^n$. Next, $\mathrm{Interleave}$ pulls the last $p$ bits $u = 0^{p-2n-2} 1 x 1 0^n$, yielding $0 u_1 \cdots 0 u_p 1 0^{Z_1}$ with $Z_1 = 10p + 2n + 8$ (always even). Applying $\mathrm{Rev}$ yields $H_{Z_1}\, (u_p 0 \cdots u_1 0)$ (tail bit always $0$, even for $n = 0$).
\item $\mathrm{HalfSplit}$ halves $Z_1$ cleanly to $H_K 0^K (u_p 0 \cdots u_1 0)$ with $K = 5p + n + 4$. $\mathrm{Interleave}$ pulls the last $K$ bits ($0^{K-2p} u_p 0 \cdots u_1 0$), leaving $2p$ trailing zeros: $0^{6p+2n+8} (0 u_p 0 0)\cdots(0 u_1 0 0) 1 0^{2p}$. Applying $P^{-1}$ (rank $2$) brings $H_{2p}$ back to the front without reversing the body:
\[
H_{2p} 0^{6p+2n+8} (0 u_p 0 0)\cdots(0 u_1 0 0).
\]
\item $\mathrm{Double}$ turns $H_{2p}$ into $H_{4p}$, leaving $0^{4p+2n+8}$. $\mathrm{Interleave}$ pulls the last $4p$ bits and interleaves a zero before each: $(000 u_p 0000)\cdots(000 u_1 0000) 1 0^{4p+2n+8}$. Applying $P^{-1}$ yields $H_{4p+2n+8}\, B$, where $|B| = 8p$, bit $u^R_j = u_{p-j}$ ($0 \le j \le p-1$) sits at zero-based index $3 + 8j$ of $B$, and all other $7p$ bits of $B$ are zero.
\end{enumerate}
Because $p \ge 2n + 2c + 24$, the final $16c$ bits of $B$ correspond to the trailing $2c$ zeros of $u^R = 0^n 1 x^R 1 0^{p-2n-2}$ and are identically $0^{16c}$. Applying $\Sk[\Rp_{16c}]$ (rank $1 + \operatorname{rank}(\Rp_{16c}) = 2$) cyclically rotates $B$ right by $16c$ bits, placing $0^{16c}$ in $B'[0 \ldots 16c-1]$ and shifting $u^R_j$ to zero-based index $16c + 3 + 8j$. Every factor has rank at most $2$, so $\operatorname{rank}(\mathrm{Align}_c)\le 2$.
\end{proof}

\begin{lemma}[Self-synchronizing markers and full-period pair-wide guard invariance]\label{lem:markers}
Fix an integer $c\ge4$, $W_{\mathrm{cell}} = 8c$, $W_{\mathrm{pair}} = 16c$, and $\mathrm{start\_idx} := W_{\mathrm{pair}} = 16c$. Require the polynomial padding parameter $p(n) = 2c\cdot p_0(n)$ for a nonnegative integer-valued polynomial $p_0(n)$ satisfying $p(n)\ge 2n+4c+24$ and $p_0(n)\ge3$ (so $8p = 16c\cdot p_0$ is an exact integer multiple of $W_{\mathrm{pair}}$). Group $c$ consecutive $8$-bit frames of $B'$ starting at zero-based index $\mathrm{start\_idx}$ into one cell of the quantum cellular automaton (QCA) layout (offsets $3 + 8r$ holding raw bits of $u^R$ and offsets $7 + 8r$ holding zero work qubits, $0 \le r < c$), and pair adjacent even/odd cells into a period-$W_{\mathrm{pair}}$ template $\mathrm{TPL}$ of $4c$ four-bit frames. Fix bits $(0,1)$ of every $4$-bit frame to $(1,0)$, and choose $b_2=0^{4c-1}1$ for bit $2$. Bit $3$ is a wildcard, denoted $*$, not a control coordinate. A window matches a cyclic shift $s$ if its coordinate $i$ agrees with $\mathrm{TPL}[(i+s)\bmod W_{\mathrm{pair}}]$ whenever that template coordinate is not $*$. Then:
\begin{enumerate}
\item \emph{(Full-period pairwise shift conflict):} Every pair of distinct cyclic shifts $s_1 \neq s_2 \in \{0, \ldots, W_{\mathrm{pair}}-1\}$ of $\mathrm{TPL}$ conflicts on at least one immutable marker position, regardless of arbitrary data/work bits.
\item \emph{(Zero-overlap alignment):} After $\mathrm{Align}_c(\phi^p(x))$, every marker position from offset $\mathrm{start\_idx}$ through $8p-1$ of $B'$ (zero-based offsets $\equiv 0, 1, 2 \pmod 4$) is identically $0$, while every raw bit $u^R_j$ sits at offset $\equiv 3 \pmod 8$.
\item \emph{(Exact boundary-safe rank-one propagation):} Seeding the first cell pair at zero-based offset $\mathrm{start\_idx}$ after $H_T$ ($T = 4p+2n+8$) via $\Sk[\Fx_{\mathrm{start\_idx}}[V_{\mathrm{seed}}]]$ (rank $1$) and applying the rank-one staircase $\mathrm{PaintFwd} = \Q_1[\id, \id, V_{\mathrm{paint}} \mid \mathrm{PaintFwd}, \mathrm{PaintFwd}]$ (where the rank-$0$ involution $V_{\mathrm{paint}}$ of width $2 W_{\mathrm{pair}} + 1 = 32c + 1$ flips bit $W_{\mathrm{pair}}$ iff bits $0 \ldots W_{\mathrm{pair}}-1$ match shift $s$ with $\mathrm{TPL}[s] = 1$) leaves $H_T 0^{\mathrm{start\_idx}}$ untouched across all left-boundary windows, paints exactly $m := p_0 - 2$ complete $[\mathrm{EVEN}\mid\mathrm{ODD}]$ pairs ($M_{\mathrm{cells}} = 2m = 2p_0 - 4 = p/c - 4$ complete cells, zero partial half-pairs), and leaves an unpainted all-zero right margin of exact length $W_{\mathrm{pair}} = 16c$ bits.
\item \emph{(Pair-wide guard uniqueness for all QCA windows):} Writing $i_{\mathrm{seed}} := (T + 1) + \mathrm{start\_idx}$ for the zero-based starting offset of the first cell pair in $H_T B'$ and $\mathrm{TPL}^{(8c)}$ for the cyclic shift of $\mathrm{TPL}$ by $W_{\mathrm{cell}} = 8c$ positions, across the entire register (both margins included) the full-period unshifted template $\mathrm{TPL}$ matches a $W_{\mathrm{pair}}$-bit window $[i \ldots i + W_{\mathrm{pair}}-1]$ \emph{if and only if} $i = i_{\mathrm{seed}} + W_{\mathrm{pair}} r$ for an aligned $[\mathrm{EVEN}\mid\mathrm{ODD}]$ pair ($0 \le r < m$), the half-shifted template $\mathrm{TPL}^{(8c)}$ matches a $W_{\mathrm{pair}}$-bit window \emph{if and only if} $i = i_{\mathrm{seed}} + W_{\mathrm{cell}} + W_{\mathrm{pair}} r$ for an aligned interior $[\mathrm{ODD}\mid\mathrm{EVEN}]$ pair ($0 \le r < m-1$), and the $4$-bit flanking guards immediately left/right of any matched $[\mathrm{EVEN}\mid\mathrm{ODD}]$ pair satisfy $[i-4 \ldots i-1] = 0^4 \iff r = 0$ and $[i+W_{\mathrm{pair}} \ldots i+W_{\mathrm{pair}}+3] = 0^4 \iff r = m-1$. (In contrast, a shorter $8c$-bit window does \emph{not} suffice: e.g.\ $c=4, b_2 = 0^{15}1$ admits consecutive $100$ frames whose $8c$-bit subwindows repeat off-grid. Guarding all QCA layers on full $W_{\mathrm{pair}} = 16c$ pair windows eliminates off-grid triggers while keeping every gate rank~$0$.)
\end{enumerate}
\end{lemma}
\begin{proof}
Write $P_*=W_{\mathrm{pair}}$ in this proof. In a complete template the marker coordinates $0,1$ in every frame are $1,0$, and coordinate $2$ is zero except in the last frame. For relative shifts congruent to $1$ or $3$ modulo $4$, two fixed marker coordinates of types $0,1$ conflict. For a shift congruent to $2$ modulo $4$, some zero of the bit-$2$ word conflicts with a type-$0$ marker. A nonzero multiple of four displaces the unique bit-$2$ one and also conflicts. This proves (1). The spreader proves (2). The strengthened bound on $p$ ensures the final $2c$ raw slots after alignment are zero, so the right margin contains no input bits.

For the boundary checks, consider a window overlapping a fully seeded or already painted periodic strip by all but $r\le3$ bits. Relative shifts not divisible by four still conflict: the overlap contains many complete frames, including at least one bit-$2$ zero for relative shift two. A nonzero relative shift divisible by four displaces the unique bit-$2$ one to a different frame. Since the missing portion contains at most three bits of a single frame, at least one of these two distinct bit-$2$ positions lies in the overlap, giving a conflict. Thus the only compatible shift on the overlap is the true periodic phase. A window extending to the left by $r=2$ or $3$ bits fails because the last frame's bit-$2$ one would lie in the zero margin. For $r=1$ it can match the last (data-slot) phase, but that phase is not a marker-one phase and the painting gate does nothing. A window extending left by at least four bits contains four consecutive zeros outside the strip: for $4\le r<8$ they lie within the zero margin, and for $r\ge8$ the exterior has at most one unary-header delimiter, so such a run also exists. Every template has a required one in every run of four positions. A window wholly before the seed contains such a run as well. Thus no painting operation changes anything before the seed.

Starting at the seed, each successive window matches the true phase uniquely by (1), and the painting gate flips the next bit precisely when it is an immutable one marker. That target bit has not been touched before and is initially zero by (2). Data bits and zero markers are not changed. The gate of width $2P_*+1$ stops at the last start for which this width fits. Its last possible updated bit is at zero-based index $N-P_*-1$. Since the strip length is an integer multiple of $P_*$, the resulting painted interval comprises exactly $m=p_0-2$ complete pairs, with an unpainted $P_*$-bit zero right margin.

For (4), fully internal windows match the unshifted or half-shifted template exactly at the indicated aligned positions by (1). At a left-boundary overlap of one bit, the only possible phase is $P_*-1$, neither of the two guards. The other left overlaps are excluded as above. At the right boundary, an overlap with at least four exterior bits contains a forbidden four-zero run. For one to three exterior bits the unique compatible phase on the internal overlap would require the type-$0$ one of the next frame in the zero margin, so no match is possible. In the exterior, no window matches either guard. The flanking four-bit tests distinguish the end pairs because the immediately adjacent frame in any internal pair contains an immutable one whereas the exterior margins are zero. All compatibility tests concern immutable bits and hence also hold on superpositions of data assignments.
\end{proof}

\subsection{Scheduled local computation and reversible parking}

We use a one-head machine with a finite controller, a fixed number of tape tracks, and a finite cargo register carried with the head. An elementary transition consists of a finite local gate on the controller, cargo and scanned cell, followed by a movement of at most one cell. The movement is determined by the new controller state. The ordinary computation may ignore the physical right wall. The local machine is implemented directly by four marked staircases rather than assumed to be an SR primitive.

\begin{lemma}[Full-space locally injective reversible history transition template]\label{lem:history-template}
Let $\delta : Q_{\mathrm{act}} \times \Sigma\times\mathcal{B} \to Q \times \Sigma \times \{-1, 0, +1\} \times \mathcal{D}$ be any deterministic one-tape controller transition function with active states $Q_{\mathrm{act}} = Q \setminus \{q_{\mathrm{halt}}\}$, symbol tape alphabet $\Sigma$ ($0 \in \Sigma$), and finite data-operation set $\mathcal{D}$ of constant-arity unitaries (or reversible permutations and basis-controlled fair coins in $\PSR$) acting on the head's cargo register, the scanned cell's data wires, and designated raw payload slots without altering symbol tracks. Here $a\in\mathcal B$ is a finite read symbol taken from immutable raw framing or basis-input coordinates (or a constant when no raw coordinates are inspected). For each old pair $(q,s)$ the inspected coordinates are fixed. The selected operation preserves those coordinates and does not inspect unknown quantum data. More precisely the local data action is block diagonal in the inspected basis symbol $a$. It may act freely on the remaining payload coordinates. Include the immutable read symbol as an argument of $\delta$ and define $\mathcal I_\delta=\{(q',d'): \delta(q,s,a)=(q',s',d',\mathrm{op})\text{ for some }q,s,a,s',\mathrm{op}\}$. Assume the simulated head never moves left of its origin, and that its final transition enters $q_{\mathrm{halt}}$ stationary at the origin. Encode the empty record as a separate symbol $\bot$ (written $0$ below), distinct from every element of $\mathcal R$. Equip each cell with symbol tracks $(\mathrm{cl\_sym} \in \Sigma, \mathrm{pos\_mark} \in \{0,1\}, \mathrm{hist\_end} \in \{0,1\}, \mathrm{hist\_slot} \in \{0\} \cup \mathcal{R})$ where $\mathcal{R} := Q_{\mathrm{act}} \times \{-1,0,+1\} \times \Sigma$, and equip the head with control label $(\mathrm{phase}, \mathrm{reg\_q}, \mathrm{reg\_dir}, \mathrm{buf}) \in \{\mathsf{Norm}, \mathsf{ScanR}, \mathsf{Ext}, \mathsf{ScanL}\} \times Q \times \{-1,0,+1\} \times (\{0\}\cup\mathcal{R})$. Assign fixed movement directions solely from the output head label: $d(\mathsf{Norm}, q, \mathrm{dir}, \cdot) = \mathrm{dir}$, $d(\mathsf{ScanR}, \cdot) = +1$, $d(\mathsf{Ext}, \cdot) = +1$, and $d(\mathsf{ScanL}, \cdot) = -1$. Then the six-row partial local transition table below has pairwise disjoint input domains and pairwise disjoint output images on the full finite label space, is injective within each row, and therefore extends to a full-space local unitary (or permutation / controlled-coin map in $\PSR$):
\begin{center}\small
\setlength{\tabcolsep}{4pt}
\begin{tabularx}{\linewidth}{@{}l l X l@{}}
\toprule
Rule & Input $(\mathrm{ph},p,e)$ & Guard and local action & Output $(\mathrm{ph}',p',e')$\\
\midrule
1 & $(\mathsf{Norm},0,0)$ & $q\in Q_{\mathrm{act}},\ \mathrm{buf}=0$. Record $(q,d,s)$, mark position, update via $\delta(q,s,a)$ and apply $\mathrm{op}$. & $(\mathsf{ScanR},1,0)$\\
2 & $(\mathsf{ScanR},0,0)$ & $\mathrm{buf}\ne0$. Preserve cell and cargo. & $(\mathsf{ScanR},0,0)$\\
3 & $(\mathsf{ScanR},0,1)$ & $\mathrm{buf}\ne0,\ \mathrm{slot}=0$. Swap record into slot and clear end flag. & $(\mathsf{Ext},0,0)$\\
4 & $(\mathsf{Ext},0,0)$ & $\mathrm{buf}=0$. Set end flag. & $(\mathsf{ScanL},0,1)$\\
5 & $(\mathsf{ScanL},0,0)$ & $\mathrm{buf}=0$. Preserve cell and cargo. & $(\mathsf{ScanL},0,0)$\\
6 & $(\mathsf{ScanL},1,0)$ & $\mathrm{buf}=0,\ (q,d)\in\mathcal I_\delta$. Clear position mark and retain next state and direction. & $(\mathsf{Norm},0,0)$\\
\bottomrule
\end{tabularx}
\end{center}
Here $\mathrm{ph}, p, e, q, d, s, \mathrm{slot}$ abbreviate $\mathrm{phase}, \mathrm{pos\_mark}, \mathrm{hist\_end}, \mathrm{reg\_q}, \mathrm{reg\_dir}, \mathrm{cl\_sym}, \mathrm{hist\_slot}$ respectively, and movement is the direction of the output label: $+1,+1,+1,-1,-1,d'$, respectively. All unmentioned fields are retained.
Starting at origin cell $0$ in $(\mathsf{Norm}, q_0, 0, 0)$ (for start state $q_0 \in Q_{\mathrm{act}}$) with $\mathrm{hist\_end}=1$ at cell $1$ and all other history/mark tracks $0$, each simulated step $j \ge 0$ (starting from head cell $\mathrm{pos}_j \le j$) executes one cycle of Rules~1--6 in $2(j+1-\mathrm{pos}_j)+3=O(j+1)$ local head transitions, advances $\mathrm{hist\_end}$ from cell $j+1$ to $j+2$, never moves left of cell $0$, and preserves exact data coherence on each subspace with the same controller path. If inspected basis coordinates vary in superposition, the corresponding history labels are retained. No clean data-channel claim across different paths is made.
\end{lemma}
\begin{proof}
The input triples are distinct, as are the output triples, directly from the table. Within each row, the map on the remaining control labels is explicitly invertible: in Row~1, $\mathrm{buf} = (q, \mathrm{dir}, s)$ uniquely recovers the pre-image $(q, \mathrm{dir}, s)$ while $\mathrm{hist\_slot}$ is untouched and the data operation $\mathrm{op} \in \mathcal{D}$ is a fixed unitary (or permutation/controlled-coin block in $\PSR$) determined by $(q,s,a)$. The preserved inspected coordinates are recovered using the old $(q,s)$ in the record, so each data block has a unique inverse in the unitary case. In Row~3, $\mathrm{hist\_slot} = r$ uniquely recovers $\mathrm{buf} = r$ with $\mathrm{hist\_slot}_{\mathrm{in}} = 0$. Rows~2, 4, 5, and~6 preserve all remaining stochastic registers identically. Complete the partial injection blockwise: fix the incoming label and its inspected bits in each domain block, and the outgoing label and those same bits in its image. The record distinguishes incoming labels in Row~1, and the selected gate acts only on free coordinates. The prescribed coordinate subspaces are disjoint and have equal paired dimensions, so the unused computational-basis labels can be matched bijectively. This gives a basis permutation followed by a direct sum of data gates (identity on completed blocks), including controlled coins on disjoint output blocks in $\PSR$. All extensions are finite and preserve algebraicity when the gates are algebraic. In particular, the halt label is an image of Rule~6 and must not also be fixed by the history permutation.

For correctness along the initialized orbit, induct on simulated step $j \ge 0$ with the invariant that before step $j$, the head is at simulated position $p_j \le j$ in $(\mathsf{Norm}, q_j, \mathrm{dir}_j, 0)$, $\mathrm{pos\_mark} = 0$ everywhere, $\mathrm{hist\_end} = 1$ solely at cell $j+1$, and $\mathrm{hist\_slot} = 0$ at all cells $\ge j+1$, and the next-state/direction pair stored by Rule~1 belongs to $\mathcal I_\delta$. Since $p_j \le j < j+1$, cell $p_j$ has $(\mathrm{pos}, \mathrm{end}) = (0, 0)$, so Row~1 marks cell $p_j$, stores $(q_j, \mathrm{dir}_j, s_j)$ in $\mathrm{buf}$, updates the cell/data, and steps $+1$ in $\mathsf{ScanR}$. Row~2 scans unmarked cells $p_j+1, \ldots, j$ rightward. At cell $j+1$ ($\mathrm{end}=1, \mathrm{slot}=0$), Row~3 deposits $\mathrm{buf}$ into $\mathrm{slot}$, clears $\mathrm{end}$, and steps $+1$ to fresh cell $j+2$ in $\mathsf{Ext}$. Row~4 sets $\mathrm{end}=1$ at cell $j+2$ and steps $-1$ in $\mathsf{ScanL}$. Row~5 scans $j+1, \ldots, p_j+1$ leftward. Finally, at marked cell $p_j$ ($\mathrm{pos}=1, \mathrm{end}=0$), Row~6 clears $\mathrm{pos}$ and steps by $\mathrm{dir}'$ into $(\mathsf{Norm}, q', \mathrm{dir}', 0)$ at cell $p_{j+1} = p_j + \mathrm{dir}' \le j+1$, restoring the invariant. Before the final displacement the head stays between cells $p_j$ and $j+2$. Its last move to $p_{j+1}\ge0$ is within the strip by hypothesis.
\end{proof}

\begin{lemma}[Exact scheduled local circuit execution]\label{lem:scheduled-machine}
Let $(C_n)$ be a polynomial-time uniform circuit family on a fixed finite gate alphabet of constant arity (unitary gates, or permutations and fair coins). Given $0^n1x^R1$ on raw slots and a zero-initialized work tape, a single finite-track, one-head machine can execute $C_n$ exactly in polynomial time and space. Its deterministic controller is independent of the values of the circuit data, and all elementary updates are fixed-width local unitaries, or permutations and controlled fair coins in the stochastic case. The head can return to the left endpoint with a distinguished halt state, with any prescribed polynomially many output wires transferred to one designated work slot per successive cell. An arbitrary quantum input of prescribed length can be transferred by $\mathrm{SWAP}$s instead of copied. The same assertion holds for deterministic reversible circuits and for a deterministic controller operating on a self-delimiting input of prescribed format.
\end{lemma}
\begin{proof}
Use a deterministic one-tape controller with separate data and constant-size head cargo. Read the unary length up to its delimiter, generate the circuit description, and store instructions, addresses and target markers on symbol tracks. The length determines all raw input coordinates and the final delimiter without inspecting the payload. Transfer those coordinates to the data layout by SWAPs, or copy a basis input into zero work by CNOTs. Within-cell offsets are addressed by finite substates. The controller reads only framing and symbol tracks, never mutable data.
For a gate of arity at most the fixed $k$, visit its ordered list of distinct wire addresses, swap each into its own zero cargo slot, apply the gate at a stationary action state, and revisit the addresses to swap back. Multiple wires in a cell use separate fixed-offset swaps. The vacated wires are zero until unloading, so the cargo returns to zero and entanglement with other wires or a reference is preserved. Storing the full polynomial-size instruction list and using repeated scans and unary address marks makes every controller operation polynomial-time. For readout, the ordered source wires and output slots define a partial injection on their finite union. Close each directed path into a cycle, fix isolated vertices and implement the permutation by cargo transpositions. This works for overlapping source and target sets and depends only on the circuit description, not on unused padding. Return to the origin and enter $q_{\rm halt}$ (compare~\cite{BV1997,NishimuraOzawa2002,NishimuraOzawa2009}).

Applying Lemma~\ref{lem:history-template} converts this deterministic controller into a full-space locally reversible one-head machine (a strip-resident Bennett history simulation~\cite{Bennett1973} that retains the untouched data cargo throughout all history scans): for $T_0(n) = \operatorname{poly}(n)$ simulated controller steps, total physical steps are $\sum_{j=0}^{T_0(n)-1} O(j+1) = O(T_0(n)^2) = \operatorname{poly}(n)$, visited cells number at most $T_0(n)+2=O(T_0(n))$, the length-dependent schedule remains independent of circuit data even under entanglement or randomization, and halting leaves the head at cell $0$ in $(\mathsf{Norm}, q_{\mathrm{halt}}, \cdot, 0)$ for parking handoff rather than an absorbing state.
\end{proof}

\begin{lemma}[Phase-labelled output parking]\label{lem:sync-parking}
Let a scheduled machine from Lemma~\ref{lem:scheduled-machine} complete its computation, return to cell zero, and enter a fresh state $q_{\rm halt}$ in time $t(n)$, independent of the amount of unused strip to its right. Choose the cell capacity $c$ to be a power of two, large enough to hold its finite tracks and states, including the parking states below. There exists a reversible local extension preserving all data and output tracks for at least $12c(M_{\rm cells}-1)$ further steps, on a marked strip of $M_{\rm cells}\ge2$ cells.
\end{lemma}
\begin{proof}
Use $K=6c$ disjoint pairs $q_i^\rightarrow,q_i^\leftarrow$, $0\le i<K$, and a fresh stationary exit state. The additional state-bit cost is $O(\log c)$, so a sufficiently large power-of-two $c$ meets the capacity inequality. At the left wall swap $q_{\rm halt}$ with $q_0^\rightarrow$, swap $q_i^\leftarrow$ with $q_{i+1}^\rightarrow$ for $i<K-1$, and swap $q_{K-1}^\leftarrow$ with the exit state. At the right wall swap $q_i^\rightarrow$ with $q_i^\leftarrow$. These are disjoint transpositions at each wall. Use the identity at interior sites. Complete the history permutation on its own label space without fixing the halt label, and extend it by identity on the disjoint parking labels. Compose the wall transposition \emph{after} that permutation and \emph{before} movement. The final history return (Rule~6) is stationary at the origin and produces the single canonical halt label. The wall transposition immediately changes it to $q_0^\rightarrow$. Thus the unspecified completion is never applied to a reachable halt label as an input. The movement direction is determined by the resulting label. No second incoming transition into a fixed halt label is prescribed. On the initialized orbit the head crosses the strip $2K$ times without changing any data. Counting from the first entry, its output is stable for at least $2K(M_{\rm cells}-1)$ steps. With $M_{\rm cells}=p/c-4$ and $p$ sufficiently large, this exceeds $T=4p+2n+8$. No valid pre-halt computation reaches the right wall if $p/c-4$ exceeds its time plus its input footprint. The finite local gates are defined on their full spaces. No absorbing halt is used.
\end{proof}

\begin{lemma}[Rank-one marked one-head transition]\label{lem:marked-step}
On the strip of Lemma~\ref{lem:markers}, a fixed local update (a composition of gates from Lemma~\ref{lem:fixed-window}) on the scanned cell and occupied head, preserving markers, occupancy, vacant registers, layout and zero parity scratch, followed by state-determined movement, admits a rank-at-most-one four-sweep realization (cf.~\cite{Watrous1995}). Assume a unique head, zero vacant head registers and no outward moves. The header and margins are preserved.
\end{lemma}
\begin{proof}
Put $P_*=16c$ and $S[V]=\Q_1[\id,\id,V\mid S[V],S[V]]$, which applies a fixed-window gate at successive start positions from left to right. Use Lemma~\ref{lem:fixed-window} so every guard is exactly inactive when its width does not fit. The four sweeps are as follows.
\begin{enumerate}
\item On each unshifted $P_*$-bit pair, with four-bit flanks on both sides, perform the prescribed local update separately on each occupied cell, using the flank-zero flags to detect the two walls. The flanks are read only. Their zero/nonzero status depends on immutable markers. XOR the source cell's parity into a head scratch bit initially zero.
\item On each unshifted pair, swap the entire head register (including its occupied flag, controller, cargo and source parity) between cells if exactly one is occupied and its state $q$ and stored parity $b$ satisfy $(d(q),b)\in\{(+1,0),(-1,1)\}$. This predicate is independent of the head's current side of the pair, so the gate is a symmetric involution even for invalid encodings.
\item On each half-shifted pair, apply the same swap with predicate $(d(q),b)\in\{(+1,1),(-1,0)\}$. The two predicates are disjoint, and the stored source parity stays with the head. A moved head cannot move again in this step.
\item On each unshifted pair, XOR the current cell parity and $\mathbf1_{d(q)\ne0}$ into the scratch bit of each occupied head. On every valid trajectory this clears the scratch, because a nonstationary move flips parity and a stationary move does not.
\end{enumerate}
The marker lemma makes all pair guards disjoint and aligned. In the first layer the windows can overlap only on read-only flanks and their truth values are invariant under data updates. The unique head and zero vacant registers persist under the update and whole-register swaps. On its trajectory the required edge exists and exactly the specified move occurs. Each gate is a full-space unitary, permutation or controlled fair-coin map, even on states outside the one-head subspace. The composition of the four rank-one sweeps has rank at most one and implements the claimed transition by linearity. It acts identically on the margins and the unary header, including when the latter is shortened by the outer recursion.
\end{proof}
\subsection{Gate-level compiler construction}\label{subsec:gate-certificate}
The following symbolic schedule realizes the local transitions proved above. To generate its gates, complete each partial label injection by closing its directed paths into cycles and fixing unused isolated vertices. A transposition of cube vertices along a path of $k$ edges uses the edge swaps $E_1,\ldots,E_k,E_{k-1},\ldots,E_1$. Expand wildcards only on preserved control coordinates into disjoint basis assignments (unconstrained data wires remain targets). Next, synthesize the controlled data gates by Lemma~\ref{lem:fixed-window}. The four sweeps have widths $16c+8,16c,16c,16c$. The first uses the central guard, outer wall tests, history gate, wall permutation and parity XOR in that order. The middle sweeps exchange entire head registers under the symmetric predicate (not sequential tests of changed flags). The last clears scratch. For each sweep expand offsets $0,\ldots,N-2$ with short-window identity. Expand the outer return recursion with the clean flags of Lemma~\ref{lem:uniform-expand}. For its inverse reverse the return offsets, reverse the sweep order and reverse the offsets within each sweep. Each parity XOR and symmetric exchange is its own inverse. Undo the wall permutation before the history block, using the inverse selected by the image label (Row~1 uses the stored incoming label and preserved read bits, Row~3 exchanges slot and buffer). Reverse the other fixed-window factors in their native order. On reachable states these inverses have no dependence on the unspecified completion, since each prescribed block maps onto its image. This fixes a length-uniform symbolic schedule in both directions. Numerical synthesis is approximate as in Lemma~\ref{lem:uniform-expand}.

\subsection{Universality and clean coherent lifts}
\begin{theorem}[Sharp rank-two universality]\label{thm:rank2-opt}
Under the original polynomial padding, the decision classes satisfy
\begin{align*}
\FIN\cup\coFIN&=\QSR_{\mathrm{pad}}^{[0]}\subsetneq\QSR_{\mathrm{pad}}^{[1]}\subsetneq\QSR_{\mathrm{pad}}^{[2]}=\BQP,\\
\FIN\cup\coFIN&=\PSR_{\mathrm{pad}}^{[0]}\subsetneq\PSR_{\mathrm{pad}}^{[1]}\subsetneq\PSR_{\mathrm{pad}}^{[2]}=\BPP,\\
\mathsf{DSR}_{\mathrm{pad}}^{[2]}&=\mathbf P.
\end{align*}
In the prefix-free output convention of~\cite{OsipovQSR2026}, $\FQSR_{\mathrm{pad}}^{[2]}=\FBQP$, $\mathsf{FPSR}_{\mathrm{pad}}^{[2]}=\mathbf{FBPP}$ and $\mathsf{FDSR}_{\mathrm{pad}}^{[2]}=\mathbf{FP}$. The deterministic decision model also has minimum universal rank two, since its rank-one class is contained in the stochastic rank-one class. The same equalities hold with the fixed-output-length restriction on both sides. More generally any polynomial-time uniformly generated polynomial-size circuit over a fixed finite gate set with polynomial-time computable entries (or permutations and fair coins in the stochastic case) is simulated on its designated output register exactly, including the joint output state for unitary circuits. Fixed rank-two terms have uniform polynomial-size expansions, with $O(N^2)$ constant-locality operations and $O(N)$ reusable external activation ancillas.
\end{theorem}

\begin{proof}
The upper bounds are Lemma~\ref{lem:uniform-expand}. Polynomial-time approximation of fixed quantum gate constants suffices for bounded error. Rank zero sees only a fixed prefix and so is eventually constant on the padding. Every finite exception can be handled by a fixed-prefix reversible table, since the padded inputs of bounded length can be distinguished by their unary length and data, with a leading zero available for all nonempty inputs after a fixed reversible routing. More explicitly, any finite prescribed decision table on the finitely many padded basis inputs of length below a fixed bound extends to permutations on the respective length spaces, with a sufficiently large constant padding to leave spare configurations of either leading bit. Length-selective fixed gates are obtained by composing a gate at width $w$ with its inverse extended to width $w+1$, which cancels on longer registers. Parity of the entire padded word is the parity of $x$ complemented (there are three delimiters). Hence rank one is strictly stronger. Equality of equal-length input halves is excluded at rank one by Theorem~\ref{thm:rank1-robp} and belongs to $\mathbf{P}$, establishing the other strict inclusion once completeness is shown.

For completeness, apply Lemma~\ref{lem:scheduled-machine} to a finite-basis uniform circuit. For $\BPP$ use a uniform permutation-and-fair-coin circuit with all random bits generated on separate zero wires and all irreversible Boolean gates computed into fresh bits, retaining history. For $\mathbf{P}$ use no coins. Choose $c$ a power of two large enough for the finite machine tracks, head/cargo/parity, and parking states of Lemma~\ref{lem:sync-parking}. Reserve the last work slot of each cell (offset $8c-1$) as its designated output slot. In particular the head-state tracks never share it. Let $t,\ell,b$ bound the pre-halt physical running time, input footprint in cells and output count. Fix $p=2cp_0$ polynomial with
\[
 p\ge\max\{2n+4c+24,\ c(t+\ell+b+6),\ 8c+n+2\}.
\]
Then $M_{\rm cells}=p/c-4>t+\ell+b$, $T=4p+2n+8>t$, and $12p-60c\ge T$. The machine and $c$ are fixed before $p$.

Initialize with $G=\mathrm{PaintFwd}\circ\Sk[\Fx_{16c}[V_{\rm seed}]]\circ\mathrm{Align}_c$, where the fixed permutation $V_{\rm seed}$ flips the first pair's one-markers, the occupied start-head bits in cell zero and the history-end flag in cell one, leaving raw and other work bits unchanged. Lemmas~\ref{lem:spread8} and~\ref{lem:markers} give the aligned frame with zero scratch and remaining work. By Lemma~\ref{lem:history-template}, after $j$ simulated instructions slots $1,\ldots,j$ hold the incoming labels, the end flag is at $j+1$, position marks are clear and the simulated state is correct. The four sweeps realize each intermediate history phase, carry cargo and clear scratch (Lemma~\ref{lem:marked-step}). The time bound excludes premature right-wall contact. At halt the parking permutation preserves the output through $T$. Denote these four sweeps including parking by $U_{\rm step}$. For fixed input length and padding, let $E_j$ insert the basis configuration of all nondata tracks at physical time $j$ (including zero vacant head registers and scratch) and place the ordered data wires (including raw payload and head cargo) at their scheduled positions. These are isometries on the same data space. No data value is assumed. The controller reads only framing and symbol tracks, so $E_j$ is independent of the data. In the unitary model the local block action, whole-head exchanges and scratch erasure give
\[
 U_{\rm step}E_j=E_{j+1}V_j,
 \qquad U_{\rm step}^{-1}E_{j+1}=E_j V_j^{-1}
\]
for unitary data gates $V_j$ (identity at pure history and parking steps, with data-coordinate transport accounted for by $E_j$). The second identity follows by inversion on the image of the first. Induction gives the ordered data product, also tensored with any reference. The forward identity likewise holds for stochastic $V_j$ on probability vectors. The term
\[
R=\Q_1[\id,\Br[U_{\rm step},\id],\id\mid R,\id]
\]
acts on $H_TB'$ by exactly $T$ applications of the same transition on the strip: at each zero on the return path the remaining suffix contains a shortened unary header and the full marked strip with its left margin, so the step sees the identical guards. The delimiter branch applies identity. This proves the assertion by induction on $T$. The answer is parked at time $T$ by Lemma~\ref{lem:sync-parking}.

Apply $P$ to move the remaining unary header to the rear, then $\Rm_1^{16c}$ to move the fixed left margin to the rear. In this resulting register the designated output wire of cell $j$ is at zero-based index $(8c)(j+1)-1$. Apply $J^{\log_2(8c)}$ from Lemma~\ref{lem:josephus}. The first $m(n)$ wires are exactly the $m(n)$ prescribed output slots, because $m(n)\le M_{\rm cells}$. The extra header, margins and work wires do not affect the selected prefix or its reduced state. All factors have rank at most two. For a decision one can equivalently use a fixed swap after $P$ to route offset $16c+8c-1$ to the first wire. For variable-length string output, a uniform circuit computes the self-delimiting code $\widetilde{f(x)}$ in a fixed polynomial-capacity output buffer, padding after the delimiter with zeros (on invalid branches use any fixed code). The exact joint-output simulation preserves the probability of its correct prefix. Conversely measure the polynomial-length padded register, parse pairs $00,01$ until $11$, and reject invalid or missing delimiters. Distinct codes have disjoint prefix events. Expansion and constant-error amplification give the stated functional capture without assuming a computable output length. The same procedure works for stochastic and deterministic circuits. Thus the output claim follows from the scheduled machine rather than from decision capture alone.
\end{proof}

\begin{theorem}[Clean coherent lifts at optimal rank]\label{thm:rank2-clean}
Let a polynomial-time uniform polynomial-size circuit over fixed unitary gates with polynomial-time approximable entries decide $L$ with error at most $\epsilon$ on each basis input. With the read-only raw input copy, rank-at-most-two terms approximate $|b,\phi^p(x)\rangle\mapsto|b\oplus\mathbf1_L(x),\phi^p(x)\rangle$ and $|\phi^p(x)\rangle\mapsto(-1)^{\mathbf1_L(x)}|\phi^p(x)\rangle$ within $2\sqrt\epsilon$ in operator norm on the encoded subspace (also with external references), with polynomial padding $p$. For every deterministic polynomial-time string function $h$ with fixed polynomially bounded output length $m(n)$ such that $n+m(n)$ is strictly increasing, there is an exact rank-at-most-two unitary taking
\[
 |\phi^p(ux)\rangle\longmapsto |\phi^p((u\oplus h(x))x)\rangle,
 \quad |x|=n,\quad |u|=m(n),
\]
with all other wires restored, for a sufficiently large polynomial $p$ in the combined input length.
\end{theorem}
\begin{proof}
Use the basis-input copying schedule of Lemma~\ref{lem:scheduled-machine}, not its SWAP-loading alternative: every raw payload wire remains unchanged throughout the decision computation and parking. Let $G,R,P$ be the initialization, runner and header rotation above. Then $W=PRG$ has its decision bit at $a=24c-1$. The relocated raw-copy coordinates are fixed by the input length, and distinguish all basis inputs of that length. The terms $\Fx_1[W^{-1}]\circ\mathrm{CNOT}_{a+1\to0}\circ\Fx_1[W]$ and $W^{-1}Z_aW$ act on $|b,\phi^p(x)\rangle$ and $|\phi^p(x)\rangle$, respectively. For raw sector $x$, let $P_x$ project onto the wrong decision value. Before applying $W^{-1}$, the bit-lift error is $(X-I)$ on the target times $P_xW|\phi^p(x)\rangle$ (up to sign), and the phase-lift error is $\pm2P_xW|\phi^p(x)\rangle$. Since $\|P_xW|\phi^p(x)\rangle\|_2\le\sqrt\epsilon$ and the raw sectors are orthogonal, squaring and summing gives the bound on arbitrary superpositions with target and reference. The read-only copy is a coherent CNOT encoding, not an independent copy of an unknown quantum state. The adjoint reverses the whole compiler including parking and initialization. Native inverse and prefix rules preserve rank. At zero error restoration is exact. Otherwise it is approximate in the stated norm.
For the string lift, recover $n,m(n)$ from the combined length $d$ by searching $0\le n\le d$ (run $h$ on $0^n$ to find its output length). On lengths with no match use an identity data schedule. Use a uniform reversible circuit on raw payload and zero work: copy $x$ into work by CNOT, compute $h(x)$ retaining gate records, XOR into raw $u$, and reverse the computation and copy. Address the raw slots by the cargo transport of Lemma~\ref{lem:scheduled-machine}, treating cargo swaps as data gates. Omit output relocation. All consulted raw slots belong to the immutable unary length and delimiters, and all mutable raw slots are data, never controller symbols. Uncompute data work and cargo before halt.

Use one common finite controller alphabet, track layout, cell size and padding for both runners. On the prescribed history blocks keep the same controller transition, symbol update and displacement, including every addressing step, but replace every data gate by identity in the idle runner. Complete the resulting partial injections separately as in Lemma~\ref{lem:history-template}. At each physical step the immutable frame, controller label, head position, symbol tape, history and marker tracks agree in the two runs. This follows by induction from the common initial tracks and the data-independent transition schedule. The four sweeps carry cargo with the head but do not test its value. Parking also depends only on these common tracks. Thus, after the same $T$ steps, there is a single basis label $C_d$ for all nondata tracks, independent of $u,x$ at length $d$. In the initialized layout the active runner maps $(ux,0)$ to $((u\oplus h(x))x,0)$ on raw payload and data work. The idle runner fixes those data coordinates (its cargo is initially zero and remains zero). Both have controller state $C_d$ and the same immutable frame. Therefore $R_hG|\phi^p(ux)\rangle=R_{\rm idle}G|\phi^p((u\oplus h(x))x)\rangle$. Both runners are exact permutation terms, with no data-dependent phase. Their inverses have the same rank bound. The product $G^{-1}R_{\rm idle}^{-1}R_hG$ realizes the lift exactly, restoring all nonpayload wires. Equality on every encoded basis vector gives equality on the entire encoded subspace, tensored with any external reference.
\end{proof}

\subsection{Verification and projection rank thresholds}\label{sec:verification-rank}
For verification, use a polynomially bounded, polynomial-time computable, nondecreasing witness length $q(n)$ and the original padding of the combined register $xw$, with $m=n+q(n)$ in the first header and polynomial padding in $m$. A basis witness is a word in $\{0,1\}^{q(n)}$. A quantum witness is an arbitrary density operator on $q(n)$ qubits (pure states suffice by linearity). For an arbitrary witness state the notation means a tensor product of the framed basis input and the $q(n)$ witness wires. The verifier's circuit generator can recover $n$ from $m$ in polynomial time, since $n+q(n)$ is strictly increasing. On yes inputs some witness must give acceptance at least $2/3$. On no inputs every witness gives at most $1/3$ (replace by $1,0$ for deterministic verification). For a fixed quantifier prefix, each witness block has these same length bounds, and $q(n)$ denotes their sum. The verifier recovers the block boundaries from $n$.
\begin{theorem}[Sharp verification rank and witness barriers]\label{thm:witness-h4}
At rank at most two the deterministic, stochastic and unitary basis-witness models capture $\NP,\MA,\QCMA$, respectively. The unitary quantum-witness model captures $\QMA$. Fixed alternation of basis witness blocks with the above length bounds and a deterministic verifier captures the corresponding levels of $\PH$. With a bounded-error quantum predicate it captures the classes defined by the same fixed quantifier prefix over a $\BQP$ predicate, with the gap required on every predicate input. No identification with an oracle-defined hierarchy is made. Rank one cannot verify equality of two $m$-bit blocks with any fixed per-length appended witness size, even with an arbitrary quantum witness. More generally, in the layout $h_m w_L u\mid v w_R$, with $h_m$ a fixed header and $u,v$ of length $m$, rank one cannot verify equality using basis or product quantum witnesses across the cut. All four existential verification captures therefore have minimum universal rank two.
\end{theorem}
\begin{proof}
Since $q(n)=O((n+1)^k)$ for some fixed $k$, the padded register and the uniform expansion have size polynomial in $n$. Lemma~\ref{lem:uniform-expand} thus gives soundness. The scheduled circuit compiler (Theorem~\ref{thm:rank2-opt}) gives completeness. Its controller depends on the combined length only and transfers unknown witness wires by SWAP, so the output law is preserved for every witness, including entangled witnesses. Alternating basis blocks are ordinary quantified inputs to that predicate, not an oracle hierarchy.

By Lemma~\ref{lem:rank1-mpo}, the acceptance observable $U^\dagger(\Pi_1\otimes I)U$ has operator Schmidt rank bounded independently of length across every cut (at most $D^2$ for transfer dimension $D$). Hermitian realification increases this by at most a constant factor. For stochastic or deterministic terms the acceptance weights are obtained instead by summing the single transfer over output symbols with the leading symbol fixed to one. The same constant-dimensional cut factorization follows. Denote the resulting bound by $d$. Choose a product accepting witness for each diagonal input $(u,u)$. Its left and right local contractions give vectors $a(u),b(u)\in\mathbb R^d$ with $a(u)\cdot b(v)\in[0,1]$, diagonal entries at least $2/3$ and off-diagonal entries at most $1/3$, because the crossed witnesses remain legal. Modulo the common kernel of the $b(v)$, the norm $\max_v|a\cdot b(v)|$ puts all $a(u)$ in the unit ball and separates them by $1/3$. Open balls of radius $1/6$ around the separated vectors are disjoint inside the ball of radius $7/6$ in the quotient norm. Comparing Lebesgue volumes (in dimension at most $d$) gives $2^m\le7^d$, impossible. An appended arbitrary witness, even internally entangled, is a product across the cut after $u$: the left factor has no witness and the right factor contains the entire witness. The same packing applies. The argument is independent of witness length. More generally, for each fixed input length and prefix cut before an appended witness, use the norm given by the supremum of the right contractions over all suffixes and unit witnesses. Distinct Boolean residuals differ by at least $1/3$ in this norm, using the accepting witness of the yes residual. Thus rank-one appended-witness recognition has constant-width read-once branching programs. Equality is in $\mathbf P$, hence in all four verification classes.
\end{proof}

\begin{theorem}[Sharp projection rank]\label{thm:proj-pp}
For this theorem the projection algebra uses the same composition, branching, descent and rank rules as Section~\ref{sec:prelim}, with a fixed finite alphabet of algebraic unitary gates of constant arity (identity below their arity), and the rank-zero projector $\Pi_1$. The alphabet, chosen once per term, includes a standard finite approximately universal set (e.g. Clifford+$T$) and may include the finitely many algebraic local gates and permutations needed by the compiler. Such fixed-window gates admit rank-zero realizations by Lemma~\ref{lem:fixed-window}. Controlled variants used in circuit expansion are derived operations, not an extra recursion constructor. This algebraic restriction is specific to the projection class characterization, not the original computable-entry unitary basis. Write $\mathsf{Post}\text{-}\mathcal P_{\rm pad}^{[d]}$ and $\mathsf{Norm}\text{-}\mathcal P_{\rm pad}^{[d]}$ for the language classes with rank at most $d$ under the respective readouts below. Define postselected recognition by a positive norm squared $d_x=\|F_N\ket{\phi^p(x)}\|_2^2$, $N=|\phi^p(x)|$ and conditional acceptance $\|(\Pi_1\otimes I_{2^{N-1}})F_N\ket{\phi^p(x)}\|_2^2/d_x$ at least $2/3$ on yes and at most $1/3$ on no instances. Define norm recognition by $d_x\ge2^{-q(n)}$ on yes and $d_x\le2^{-q(n)-1}$ on no instances, for an explicit nonnegative integer-valued polynomial $q$. Here $\PostBQP$ denotes uniform polynomial-time quantum computation with a positive postselection event and bounded conditional error, and $\SBQP$ denotes uniform polynomial-time quantum recognition with acceptance thresholds $2^{-q(n)}$ and $2^{-q(n)-1}$. Then
\[
 \mathsf{Post}\text{-}\mathcal P_{\rm pad}^{[2]}=\PostBQP=\PP,\qquad
 \mathsf{Norm}\text{-}\mathcal P_{\rm pad}^{[2]}=\SBQP.
\]
Both rank-one classes are strictly smaller, even if the rank-one lower bound is tested with arbitrary complex fixed gates instead of algebraic gates. In fact inner product modulo two is excluded at rank one under either readout.
\end{theorem}
\begin{proof}
In the uniform expansion defer every controlled projection by recording its success (including inactive controls) in a fresh flag and postselecting all flags. On success the product of the projected maps is exact. With $M$ local gates their entries and conjugates belong to a fixed number field $K$. Multiplication of each gate entry by a fixed integer $B$ makes it integral. Every nonzero amplitude multiplied by $B^M$ has nonzero integral field norm, and its conjugates are bounded by $C^M$ for a fixed $C$ (constant local width). Hence every positive success probability is at least $2^{-O(M)}$. First take three independent copies, postselect all copies and take majority. Conditional yes/no probabilities are then at least $20/27$ and at most $7/27$, respectively. This leaves a positive success event of probability $d_x\ge2^{-cM}$ for a fixed $c$ (enlarge $M$ to count the amplified gates). Approximate the joint circuit so that each of the success and joint-acceptance probabilities changes by at most $\varepsilon d_*$, where $d_*=2^{-cM}$ and $\varepsilon=1/100$. If $a_x\le d_x$ is the original joint acceptance, then the conditional ratio changes by at most $2\varepsilon/(1-\varepsilon)$, by subtracting $a_x/d_x$ from the perturbed ratio. Exponentially accurate synthesis has polynomial overhead. Since $2\varepsilon/(1-\varepsilon)=2/99<20/27-2/3=1/3-7/27$, it preserves the $2/3,1/3$ thresholds. Aaronson's theorem~\cite{Aaronson2005} gives the first upper bound. For norm readout, take three independent copies before approximation: yes probability is at least $2^{-3q}$, no at most $2^{-3q-3}$. Error at most $2^{-3q-4}$ gives yes probability at least $(15/16)2^{-3q}$ and no probability at most $(3/16)2^{-3q}$, preserving the defining SBQP thresholds with polynomial $3q+1$~\cite{Kuperberg2015SBQP}. For completeness use the standard finite algebraic circuits for PostBQP and SBQP. The scheduled compiler preserves the joint distribution of the answer and success flag (or norm-event flag) exactly. Place the success flag first, project it, and swap the answer into the leading wire for postselected readout. For SBQP project the acceptance flag. All fixed-window matrices can be taken algebraic in the stated alphabet. No constant-error approximation of a rare event is used.

For rank one let $A(u,v)$ and $B(u,v)$ be the unnormalized leading-bit acceptance and total norm squared on the input $uv$ with $|u|=|v|=m$. The doubled transfer formula bounds their real matrix ranks by a length-independent constant $d$. Postselected recognition of inner product forces $2A-B$ to have sign matrix $-((-1)^{u\cdot v})_{u,v}$ and rank at most $2d$. For norm recognition subtract $(3/4)2^{-q(2m)}$ from $B$, yielding the same signs and rank at most $d+1$. Forster's bound~\cite{Forster2002} gives sign rank at least $2^m/\|H_m\|_{2\to2}=2^{m/2}$ for the order-$2^m$ Hadamard matrix $H_m=((-1)^{u\cdot v})_{u,v}$, since $H_mH_m^{\mathsf T}=2^m I$. Sign rank is the minimum real rank realizing the prescribed signs, contradicting both bounds. Inner product belongs to $\mathbf P$ and thus to the two rank-two classes. This obstruction uses only finite transfer dimension and a strict sign gap, not algebraicity.
\end{proof}

\section{Exact memory and descent-clock orders}
\subsection{Exact memory cost in an average-unital one-way interface}\label{subsec:memory-restored}
The rank-one transfer model motivates a distinct finite-memory question. Here the interface is explicit: a homogeneous binary-input automaton has memory $\mathbb C^D$, fixed initial density matrix, channels $\Phi_0,\Phi_1$ that are completely positive and trace-preserving with $(\Phi_0(I)+\Phi_1(I))/2=I$, and a fixed final accepting effect $0\preceq E\preceq I$ (acceptance $\tr(E\rho)$ in state $\rho$). Here $\preceq$ is positive-semidefinite order. Its stochastic counterpart has column-stochastic transition matrices with doubly-stochastic average. Its reversible counterpart uses a permutation on $[D]\times\{0,1\}$, retaining only memory and discarding the outgoing symbol. Dimension is abstract (rounding to a binary register costs less than a factor two). This interface is not asserted to characterize every rank-one QSR term.

\begin{theorem}[Exact average-unital memory and rational finite-horizon growth]\label{thm:exact-memory}\label{thm:rational-growth}
Let $L$ be regular, let $Q$ be the state set of its minimal reachable deterministic finite automaton (DFA), with start state $s$, accepting-state subset $Q_{\rm acc}\subseteq Q$ and transition map $\delta:Q\times\{0,1\}\to Q$, and let $M_{vq}$ count the two labelled transitions from $q$ to $v$. In each interface separately, $D_L(H,\epsilon)$ is the least dimension of a single homogeneous recognizer with error at most $\epsilon$ on every word of length at most $H$ ($H\in\mathbb N$, $0\le\epsilon<1/2$). It may depend on $H$. The bounds below hold in each interface, not necessarily with equal finite-horizon optima.
\begin{enumerate}
\item Exact unbounded recognition in finite dimension is possible precisely for regular languages with strongly connected minimal DFA. For such a DFA the minimum dimension is $\sum_q v_q$, where $v$ is the primitive positive integer vector satisfying $Mv=2v$.
\item Put $c(0)=e_s$ and $c(t+1)=\max(c(t),\lceil Mc(t)/2\rceil)$ componentwise, and $C(t)=\sum_qc_q(t)$. For an integer $\ell\ge0$ such that every distinct pair of states is distinguished by a suffix of length at most $\ell$, and $H\ge\ell$,
\[
 C(H-\ell)\le D_L(H,0)\le C(H),\qquad C(H)-C(H-\ell)=O_L(1).
\]
\item The recurrence eventually satisfies $c(t+p)=c(t)+w$ for a computable integer $p\ge1$ and nonnegative integer $w$ with $Mw=2w$. In particular $D_L(H,0)=\kappa_L H+O_L(1)$ for computable rational $\kappa_L=\sum_qw_q/p$, which vanishes exactly in the strongly connected case. In that case the finite-horizon optimum eventually equals the unbounded optimum.
\end{enumerate}
\end{theorem}
\begin{proof}
For a word $u$ let $\rho_u$ be the reached state. Its residual is $u^{-1}L=\{w:uw\in L\}$. Perfect distinguishability by a residual-distinguishing suffix implies orthogonal supports: the pulled-back accepting effect is identity on one support and zero on the other. For $t\le H-\ell$, let $V_q(t)$ be the span of supports reached in residual $q$ by words of length at most $t$, and let $P_q(t)$ be its projection and $d_q(t)$ its dimension. The spaces are pairwise orthogonal and nested in $t$. Even for a nonregular language the unbounded version forces finitely many residuals. Positivity implies $\Phi_b(P_q(t))$ is supported in $V_{\delta(q,b)}(t+1)$: a finite sum of reaching states dominates a positive multiple of $P_q(t)$. Average unitality bounds the sum of these incoming operators divided by two by identity. Trace preservation gives $2d_v(t+1)\ge (Md(t))_v$. Thus $d(t)\ge c(t)$ by induction for $0\le t\le H-\ell$, using the incoming inequality only when $t+1\le H-\ell$. This proves the lower bound.

For the upper bound allocate $c_q(H)$ clones of each state $q$, with nested initial subsets of sizes $c_q(t)$. At stage $t$, assign the two outgoing labelled ports of each clone in the stage-$t$ subsets to distinct incoming ports (two per clone) of the successor states in the stage-$(t+1)$ subsets. Previously assigned ports are retained. The inequality $2c(t+1)\ge Mc(t)$ guarantees enough free incoming ports because previous assignments are a subset of the current demands and targets. Induction for $0\le t<H$ defines a partial injection on memory--symbol pairs, extendible to a permutation by matching unused ports. Start in the first clone of $s$ and accept exactly clones of accepting states. The resulting reversible interface embeds in the stochastic and quantum interfaces by ignoring the outgoing symbol and, for the latter, by basis measure-and-prepare.

In the unbounded case take the spans of all reaching states. Their direct sum projection $P$ satisfies $\Phi(P)=P$ for the average channel: it is supported in $P$, bounded by $I$, and has trace $\operatorname{rank}P$. Hence $Md=2d$ with $d>0$. A positive stationary vector on the reachable graph forces every strongly connected component to be closed (sum balance over a source component, then remove it). Reachability forces a single component. Perron--Frobenius uniqueness and primitivity give $d=kv$ for a positive integer $k$. Conversely assign ports with stationary clone counts $v$, now using all ports. This attains $\sum v_q$.

For the recurrence, the transient block $T$ has substochastic matrix $P_T=M_{TT}/2$ with spectral radius less than one (each transient state has a bounded-length path to a closed component with positive probability). A positive integer supervector $a\ge e_s|_T$ is obtained by scaling $(I-P_T)^{-1}\mathbf1$ to an integer vector. Thus transient counts are bounded and eventually constant. In any closed component write $P=M_{CC}/2$, $f=M_{CT}c_T/2$ after stabilization, and $F(x)=\max(x,\lceil Px+f\rceil)$. If $Pv=v$ with primitive $v>0$, then $F(x+kv)=F(x)+kv$ for integer $k$, even on integer vectors with negative entries. Set $y_i=x_i/v_i$, $a_t=\min_i y_i$, $b_t=\max_i y_i$, and $Q_{ij}=P_{ij}v_j/v_i$. The row-stochastic $Q$ is irreducible. We have $y(t+1)\ge (I+Q)y(t)/2$ and $b_{t+1}\le b_t+K$ for $K=\max_i(f_i+1)/v_i$. Some power $h$ of the lazy matrix has every entry at least $\beta>0$. Consequently $a_{t+h}\ge a_t+\beta(b_t-a_t)$ and $b_{t+h}-a_{t+h}\le(1-\beta)(b_t-a_t)+hK$. The spread remains bounded. The integer vector $x-\lfloor a_t\rfloor v$ thus ranges over a finite set and its update is deterministic by translation equivariance. It eventually cycles, with an unnormalized nonnegative stationary translation. Take the least common multiple of the finitely many closed-component periods. This proves the asserted eventual translation, and gives an algorithm by recording transient and normalized closed-component counts until a state repeats after transient stabilization. One can detect stabilization of the transient block by two equal successive vectors. It also bounds increments of $C$, proving the additive sandwich and rational slope.

If $Q$ is not strongly connected, once all residuals are reached, a stationary $c(t)$ would be a positive stationary vector (sum the capacity inequality), impossible. Every subsequent stage increases the total by at least one, so $\kappa_L>0$. In the strongly connected case $v$ is an integer fixed supervector dominating $e_s$, so $c$ stabilizes at a positive integer stationary vector bounded by $v$, necessarily $v$. The sandwich then gives eventual exact equality.
\end{proof}
For example, the $r$-state DFA with $0$ resetting to state zero, $1$ advancing cyclically, and sole accepting state $r-1$, is minimal and strongly connected, and its stationary vector is $(2^{r-1},\ldots,1)$. Thus exact memory may require $2^r-1$ dimensions even with quantum channels. Stationary splitting~\cite{ChenLovaszPak1999} and state overhead in partial-injection reversible automata~\cite{Heam2000} predate this result. The exact dimension, finite-horizon sandwich and rational slope are specific to our interface. A fixed-error obstruction follows for the residuals below, not for every non-strongly-connected DFA.

\begin{theorem}[Bounded-error group-residual and density obstructions]\label{thm:group-residual}\label{thm:quantitative-group}\label{thm:asymptotic-density-obstruction}
Let $\pi:\{0,1\}^*\twoheadrightarrow G$ be a monoid homomorphism onto a finite group. Suppose prefixes $u,v$ have residual signs $f_u,f_v:G\to\{-1,1\}$, meaning $2\mathbf1_L(aw)-1=f_a(\pi(w))$ for $a=u,v$ and every suffix $w$. If $f_u(h)\ne f_v(k)$ for some $h\in G$, where $k=\pi(v)^{-1}\pi(u)h$, put $l=\max(|u|,|v|)$, $s=|u|+|v|>0$, $g=|G|$, and $\gamma=1-2\epsilon>0$. Let $j_0$ be a mixing threshold after which the lazy walk on $G$ (hold with probability $1/2$, multiply by either generator with probability $1/4$) has probability at least $1/(2g)$ at every group element when started at the identity. Any homogeneous average-unital recognizer with error at most $\epsilon<1/2$ for all words of length at most $H$ has
\[
 D\ge \frac{\gamma^2\max(0,H-l-j_0+1)}{8g^2s^2}.
\]
Thus bounded-error finite-dimensional recognition on all words requires the residual consistency identity $f_u(h)=f_v(\pi(v)^{-1}\pi(u)h)$ for all $h$. For a fixed regular language violating it, the minimum dimension $D_L(H,\epsilon)$ is $\Theta_{L,\epsilon}(H)$ in all three interfaces. This includes $\{0^a1w:a\ge0,\ |w|_0\equiv1\pmod r\}$ for each fixed $r\ge2$.
Independently of the residual-sign hypothesis, for regular $L$, any prefixes $u,v$ and fixed suffix $z$, define the group-conditioned residual density
\[
 \mu(u;h,z)=\lim_{T\to\infty}\frac{g}{T}\sum_{j=0}^{T-1}2^{-j}\sum_{|w|=j,\,\pi(w)=h}\mathbf1_L(uwz).
\]
These limits are computable rationals in $[0,1]$. Put $k=\pi(v)^{-1}\pi(u)h$ and $\eta=(1-\epsilon)|\mu(u;h,z)-\mu(v;k,z)|-\epsilon$. Constant memory on all words requires $\eta\le0$. If $\eta>0$, some fixed $j_1$ depending only on the displayed language, group, prefixes, suffix and error gives
\[
 D\ge\frac{\eta^2\max(0,H-l-|z|-j_1+1)}{32g^2s^2},
 \qquad D_L(H,\epsilon)=\Theta_{L,\epsilon}(H),
\]
with $l=\max(|u|,|v|)$, $s=|u|+|v|>0$ (a positive gap implies $u\ne v$). In particular the linear law holds at every fixed $\epsilon<1/2$ for regular languages with an aperiodic minimal DFA (every transition-monoid element has an eventually constant power sequence) having at least two distinct closed strongly connected components.
\end{theorem}
\begin{proof}
Set $T_b=\Phi_b^*$, $g_b=\pi(b)$, $A=2E-I$, and let $e$ be the group identity. On Hermitian tuples define $(KX)_a=\tfrac12\sum_b T_b(X_{g_b^{-1}a})$ and $J=(I+K)/2$. Here the tuple norm $\|X\|_{\rm HS}^2=\sum_a\tr(X_a^2)$ is the direct-sum Hilbert--Schmidt norm. Kadison--Schwarz for the unital adjoints and average unitality give $\tfrac12\sum_{a,b}\|T_b(X_{g_b^{-1}a})\|_{\rm HS}^2\le\|X\|_{\rm HS}^2$. Start at $X^{(0)}_e=gA$ and zero elsewhere. Set $X^{(j)}=J^jX^{(0)}$, $e_j=\|X^{(j)}\|_{\rm HS}^2-\|X^{(j+1)}\|_{\rm HS}^2$. The weighted squared-norm variance identity for the three terms of weights $1/2,1/4,1/4$ yields
\[
 e_j\ge\tfrac18\sum_{a,b}\|X^{(j)}_a-T_b(X^{(j)}_{g_b^{-1}a})\|_{\rm HS}^2,
 \qquad\sum_{j\ge0}e_j\le g^2D.
\]
Writing $\rho_{\varnothing}$ for the initial state, telescope the single-letter errors along a prefix $p$, using operator-norm contraction of unital positive adjoints on Hermitian operators and $\|Z\|_2\le\|Z\|_{\rm HS}$, to obtain $|\tr(\rho_p X^{(j)}_a)-\tr(\rho_{\varnothing} X^{(j)}_{\pi(p)a})|\le |p|\sqrt{8e_j}$. Expansion of $J^j$ is the lazy-walk weighted sum of $gT_{w_1}\cdots T_{w_{|w|}}(A)$ at coordinate $\pi(w)$ for suffixes of length at most $j$. Surjectivity and laziness ensure finite $j_0$ and uniform stationary law. For $j_0\le j\le H-l$, recognition therefore gives $f_u(h)\tr(\rho_u X^{(j)}_h)\ge\gamma/2$ and $f_v(k)\tr(\rho_v X^{(j)}_k)\ge\gamma/2$. The signs are opposite and $\pi(u)h=\pi(v)k$, so $\gamma\le s\sqrt{8e_j}$. Sum over these $j$. A stochastic channel embeds by measuring memory in the basis and preparing the specified output distribution. Average unitality is the doubly-stochastic-average condition. Reversible memory is a special case. Theorem~\ref{thm:exact-memory} supplies an $O_L(H+1)$ exact upper bound for regular $L$. In the example take the additive group $\mathbb Z/r\mathbb Z$, $\pi(0)=1$, $\pi(1)=0$, and prefixes $1,01$: their identical residual sign is positive precisely at group element $1$, not invariant under translation by one.
For the density assertion use $A=T_{z_1}\cdots T_{z_{|z|}}(E)$ instead (empty product is identity). It is a positive contraction. The same energy and telescoping bounds apply. The finite rational transition matrix of the product DFA and group, driven by uniform letters, has a Ces\`aro limit obtained from its closed-component stationary laws and absorption probabilities, hence rational. The lazy matrix has the same limit, now as an ordinary power limit. The group marginal tends to $1/g$. Thus the lazy mass of $uwz\in L,\pi(w)=h$, multiplied by $g$, tends to $\mu(u;h,z)$, and the total scaled mass tends to one. The acceptance inequalities $(1-\epsilon)\mathbf1_L\le p_{\rm acc}\le\epsilon+(1-\epsilon)\mathbf1_L$ imply, after exchanging $(u,h)$ and $(v,k)$ if necessary, that for $j_1\le j\le H-l-|z|$ the two expectations differ by at least $\eta/2$. The threshold is independent of the recognizer, since the estimates use only these finite-chain probabilities. Telescoping and summation give the displayed bound and the exact-memory upper bound gives the linear law. Letting $H\to\infty$ excludes constant dimension when $\eta>0$.
For the last assertion, each closed aperiodic strongly connected component has a synchronizing word. Indeed a minimum-image-size transition has an idempotent power $e$ of the same minimum size. For every word transition $a$, $eae$ permutes $\operatorname{Im}(e)$ by minimality and hence fixes it by aperiodicity. Strong connectivity would contradict this if the image had two distinct states. Concatenating synchronizing words of two closed components maps each to a single, distinct state. Minimality gives a distinguishing suffix. Append it to that concatenation to obtain $z$, and take prefixes reaching the two components. All intermediate words stay in their respective components, so with trivial $G$ the two densities are one and zero. This proves the assertion.
\end{proof}

\subsection{Exact inclusion orders for descent clocks}\label{sec:clock-order}
The preceding shrinking-register rank is distinct from fixed-workspace descent clocks. The first QSR article~\cite{OsipovQSR2026} characterizes the polynomial closure of descent time in its typed clock model. We now determine the inclusion order of the resulting ideal time classes directly, without assuming a syntax simulation theorem or identifying fixed-depth slot budgets.
\begin{theorem}[Exact polynomial domination of ideal clocks]\label{thm:ideal-clock-domination}
For strictly increasing steps $G,H$ with $G(0),H(0)\ge1$, suppose $\log(n+2)=O(1+D_G(n))$ and $\log(n+2)=O(1+D_H(n))$ and their generalized inverses on arguments at most $n$ are computable in polylogarithmic time and logarithmic space. In the uniform length-aware random-access model, the length $n$ is supplied in binary, a query returns $x_i$ for $0\le i<n$ (zero for an out-of-range index), and quantum queries act by $|i,b\rangle\mapsto|i,b\oplus x_i\rangle$. Local work-tape operations and input queries count toward time. In the quantum case fix the Clifford+$T$ basis (including exact reversible Boolean gates as derived operations). Let $\mathcal T_G$ denote deterministic, bounded-error randomized, or bounded-error quantum time $(1+D_G(n))^{O(1)}$, respectively. For each model independently,
\[
 \mathcal T_G\subseteq\mathcal T_H\quad\Longleftrightarrow\quad
 D_G(n)=O((1+D_H(n))^k)\quad\text{for some fixed }k.
\]
\end{theorem}
\begin{proof}
Iterating the inverse computes $D_G(n)\le n$ in $O((1+D_G(n))\operatorname{polylog}(n+2))$ time. Compute parity of the first $D_G(n)$ bits in polynomial clock time. Reversible Boolean simulation and exact input queries suffice in the quantum model. If that total language lies in $\mathcal T_H$, fix the remaining bits to zero for each $n$ and restrict the input oracle to the first $D_G(n)$ bits. The quantum parity query lower bound $\Omega(D_G(n))$~\cite{BBCMW2001} applies also to deterministic and randomized algorithms. This proves necessity. Sufficiency is direct inclusion of time bounds. No fixed-depth syntax transfer follows from this argument.
\end{proof}
\begin{theorem}[Dense chains and order embeddings of admissible clocks]\label{thm:dyadic-lattice}
The quantum ideal-clock classes strictly between length-aware quantum polylogarithmic time and $\BQP$ contain an order-embedded copy of $(\mathbb Q\cap(0,1),<)$ and of the poset of logarithmic-space decidable subsets of the positive integers modulo finite difference, ordered by almost inclusion. In particular there are infinite antichains. The same constructions give the analogous deterministic and randomized time orders.
\end{theorem}
\begin{proof}
Let $s_0=0$, with $s_{k+1}-s_k\in\{0,1\}$ computable in logarithmic space in $k+2$. Define $L(z)=\lfloor\log_2(z+1)\rfloor$ and $G(z)=z+2^{L(z)-s_{L(z)}}$. The step is strictly increasing, and binary search computes its inverse within the required resources: $s_k$ is obtained by summing its first $k$ increments, with an $O(\log(k+2))$-bit counter. The logspace decision procedure for the increments has polynomial time in the numerical parameter $k$ (even for unary encoding). With $k=O(\log(n+2))$ and $O(\log n)$-bit arithmetic, the search therefore uses polylogarithmic time and logarithmic space in $n$. The inverse equivalence $\rho_G(y)\le z\iff y\le G(z)$ for $y>0$, iterated with the zero boundary, gives $D_G(n)=\min\{t:G^{[t]}(0)\ge n\}$. Hence the orbit traverses shell $[2^k-1,2^{k+1}-2]$ in exactly $2^{s_k}$ steps, so
\[
 D_G(2^K-1)=\sum_{k<K}2^{s_k}.
\]
Monotonicity bounds intermediate lengths by adjacent endpoints, whose sums differ by at most a factor three. For $s_k=\lfloor k^\alpha\rfloor$, rational $0<\alpha<1$ (computable by integer-power comparisons in logarithmic space), the logarithm of the sum is $K^\alpha+O(\log(K+2))$. Distinct $\alpha$ therefore give strict polynomial-domination orders and each is superpolylogarithmic but subpolynomial, even after any fixed power.

For a decidable set $A$ with the stated space bound, put $T_i=2^{2^i}$ and $L_i=\lfloor T_i/i\rfloor$. Increment $s_k$ at squares and at indices in $[T_i,T_i+L_i)$ with $i\in A$ (count an overlap only once). This is logarithmic-space computable in $k+2$. The baseline yields $s_K\ge\lfloor\sqrt{K-1}\rfloor$. All blocks together contribute $o(K)$, since for the largest $i$ with $T_i\le K$ their total length is $O(T_i/i)=o(K)$. Thus all classes are strictly intermediate. If $A\setminus B$ is finite, $s_K^A\le s_K^B+O(1)$, yielding inclusion. Otherwise at infinitely many endpoints $K=T_i+L_i$ with $i\in A\setminus B$, $s_K^A\ge L_i$, while $s_K^B=O(\sqrt{T_i})$ by the squares and the preceding blocks ($T_{i-1}=\sqrt{T_i}$). No fixed power of $D_{G_B}$ dominates $D_{G_A}$. The preceding theorem gives the asserted order embedding, not a claim about joins or meets in the full time-class poset. Disjoint infinite logspace-decidable sets give an infinite antichain.
\end{proof}
These clock results apply to a syntactic clock class when its polynomial-closure characterization has been established. The typed clock result in the earlier article is background, not a premise of either inclusion theorem. The fixed-depth transfers in more restrictive grammars remain separate questions.

\section{Order prediction and factoring reductions}\label{sec:main-target}\label{sec:arithmetic-target}\label{sec:limit-laws}
Write $\mathsf{Factor}$ for the search problem of returning the prime factorization of $N\ge2$. For $N\ge2$ let $G_N=(\mathbb Z/N\mathbb Z)^\times$, $\varphi(N)=|G_N|$, $\lambda(N)=\exp(G_N)$, and $R=\operatorname{ord}_N(a)$ for a uniform $a\in G_N$. Write $P_N(r)=\Pr(R=r)$ and $\tau(k)=\sum_{d\mid k}1$ for the positive divisor count ($k\ge1$). In this section $n=\lceil\log_2(N+1)\rceil$ and $\bar r$ has width $n$. For a uniform independent mask $u\in\mathbb F_2^n$, set
\[
 \xi_r(u)=(-1)^{u\cdot\bar r},\qquad F_N(u)=\mathbb E_{R\sim P_N}\xi_R(u).
\]
Here $\operatorname{ord}_N(a)$ is the least positive $r$ with $a^r\equiv1\pmod N$, and $\exp(G_N)$ the least common multiple of element orders. The field $\mathbb F_2$ has two elements. The notation $u\cdot v$ denotes its binary inner product. On the mask cube use $\widehat g(r)=2^{-n}\sum_u g(u)(-1)^{u\cdot r}$ and $\langle f,g\rangle=2^{-n}\sum_u f(u)\overline{g(u)}$. 

This section establishes the arithmetic reductions for the prediction task, independently of the operator compiler. All reductions below are on explicit binary integers, with no generic-group or oracle hypothesis. They provide equivalences and restricted lower bounds, not an unrestricted time lower bound.

Write $\lambda=\lambda(N)$. All algorithms have a fixed uniform description and polynomial worst-case clock. Rejection sampling is capped with negligible error. Uniform units can be sampled this way using $\varphi(N)/N=\Omega(1/\log(n+2))$. Candidates have polynomial bit length. We use the standard randomized reduction from a positive multiple $M$ of $\lambda$ to complete factorization~\cite{Miller1976,Ekera2021}. Strip powers of two and detect perfect powers by integer roots. Test primality deterministically~\cite{AKS2004}. For an odd remaining composite with at least two distinct prime factors, write $M=2^s u$ with $u$ odd. A random nonunit yields a proper gcd (resample a zero residue). For a uniform unit, the $2$-adic valuations of its orders modulo distinct prime powers are independent by CRT. Each distribution has maximum atom at most $1/2$, since the local cyclic unit group has even order. With probability at least $1/2$ two valuations differ. The sequence $a^u,a^{2u},\ldots,a^{2^su}$ then reaches identity in a proper nonempty subset of the prime-power components before reaching identity everywhere, so a gcd with the modulus splits it. The same $M$ works for every divisor, since reduction on units is surjective. Recursion with capped repetitions and final multiplication and primality checks yields complete factorization with arbitrarily small error in polynomial time. Shor's algorithm~\cite{Shor1997} supplies amplified quantum order finding.

\subsection{Explicit fixed-threshold order finding}
\begin{theorem}[Fixed order threshold and coarse order information]\label{thm:order-threshold}
Let
\[
 L_* = \{(N,a):N\ge2,\ 0\le a<N,\ \gcd(a,N)=1,\ \operatorname{ord}_N(a)^2\ge N\}.
\]
Invalid encodings are rejected. The language $L_*$ belongs to $\NP\cap\mathbf{coNP}$ and is decidable in quantum polynomial time. Randomized polynomial-time decision of $L_*$ with bounded error is equivalent, under randomized polynomial-time reductions, to computing $\mathsf{Factor}$.
For every fixed $0<\alpha<1$, additive order approximation to error $N^\alpha$ on every valid input is likewise equivalent to randomized polynomial-time factorization under randomized polynomial-time reductions. For every fixed $0<\beta\le1$, the same holds for computing the leading $\lceil n^\beta\rceil$ bits of the order in its fixed $n$-bit, zero-padded representation.
\end{theorem}

\begin{proof}
An exact order $r$ is certified by its prime factorization, the relation $a^r=1\pmod N$, and $a^{r/q}\ne1\pmod N$ for each prime $q\mid r$. Thus both answers on valid inputs have polynomial certificates. Invalid inputs are deterministically detected. The quantum upper bound follows by order finding. Factorization of $N$ and then of $\lambda(N)$ permits order computation by successive prime-factor removal.

For the converse let $N$ be odd and $r=2^v s$ with $s$ odd. Take $h=2n+5$, $B=2^{h-4}$. Since $\operatorname{ord}_{2^h}(5)=2^{h-2}$, the CRT base with residues $a,5,1$ on the pairwise coprime components $N,2^h,D$ has order $2^{h-2}s$ modulo $M=N2^h D$. For an arbitrary threshold $1\le k\le N$, choose $D\equiv1\pmod{2N}$ in the interval
\[
 ((k-1)^2 B/N,\ k^2 B/N].
\]
Its length exceeds $2N$, so a positive $D$ exists and can be obtained by division. The fixed predicate on $(M,b)$ holds exactly when $Bs^2\ge ND$, equivalently $s\ge k$. The new modulus has $O(n)$ bits. Binary search recovers $s$ in $O(n)$ calls. Find $v$ by repeated squaring of $a^s$. For even $N$, strip the power-of-two component, whose order is found by repeated squaring, and combine by lcm. Amplification makes all calls correct with high probability. The standard order-to-factoring reduction finishes the proof.

For additive approximation, use just $M=N2^h$ with the same CRT base, now choosing $h>\max(n+2,(\alpha n+3)/(1-\alpha))$. Dividing an approximation by $2^{h-2}$ incurs error at most $4N^\alpha 2^{-(1-\alpha)h}<1/2$, so rounding recovers $s$. For leading-bit recovery let $m=n+h$ be the bit length of $M$. The order $2^{h-2}s$ has its full unknown odd component within the first $n+2$ bits of the $m$-bit encoding. Choose polynomially bounded $h$ so that $\lceil m^\beta\rceil\ge n+2$ and $h>n+2$. Both reductions use polynomial bit lengths. Reverse directions follow from exact order computation.
\end{proof}

\subsection{Weak order information and entropy}
\begin{lemma}[Uniform coverage by a small universal multiplier]\label{lem:order-coverage}
Let $G$ be a finite abelian group with exponent $\lambda\le 2^n$, and $R$ the order of a uniformly random element. For any integer $B\ge2$, put $W_B=\operatorname{lcm}(1,\ldots,B)$. Then
\[
 \Pr[\lambda\nmid W_BR]\le \min\left\{\frac nB,\frac{n\ln2}{B\ln B}\right\}.
\]
\end{lemma}
\begin{proof}
For a maximal prime power $p^k\mid\lambda$, let $v=\lfloor\log_p B\rfloor$. If $v\ge k$ it is already covered. Otherwise the event $p^{k-v}\nmid R$ is the kernel of exponentiation by $\lambda/p^{v+1}$. The image has at least $p^{v+1}$ elements, because the group has an element of order $\lambda$ (combine maximal prime-power components). Hence the event has probability at most $p^{-(v+1)}<1/B$. A union bound over at most $n$ distinct primes gives the first bound. For the second, each prime contributing a nonempty exceptional event has $p^k>B$, so its contribution to $\ln\lambda$ is $>\ln B$. There can be at most $n\ln2/\ln B$ such primes. Apply the same union bound.
\end{proof}

\begin{lemma}[Primary order law and entropy bounds]\label{thm:order-entropy}
Let $G$ be a finite abelian group of exponent $\lambda=\prod_p p^{k_p}\le 2^n$, and $R$ the order of a uniform element. For each prime $p\mid\lambda$, let $k_i$ be the invariant exponents of its primary component, $k_p=\max_i k_i$, and $Y_p=k_p-\nu_p(R)$. These independent deficits satisfy
\[
 \Pr(Y_p\ge j)=p^{-\sum_i\max(0,k_i-k_p+j)}\quad(0\le j\le k_p),
\]
with zero tail beyond $k_p$. In particular,
\[
 \Pr(R=\lambda)\ge\prod_{p\mid\lambda}(1-1/p)=\Omega(1/\log(n+2)).
\]
For $0<\alpha\le\infty$, $H_\alpha(Y_p)$ is at most the entropy of the geometric law with masses $(1-p^{-1})p^{-j}$, $j\ge0$. Denote that entropy by $h_\alpha(p)$. It is $O_\alpha(p^{-\alpha})$ for $0<\alpha<1$, $O((\ln p)/p)$ for $\alpha=1$, and $O_\alpha(p^{-1})$ for $\alpha>1$ including infinity. Consequently $H_\infty(R)\le\log_2\log_2(n+2)+O(1)$ and $H_2(R)\le2\log_2\log_2(n+2)+O(1)$.
\end{lemma}
\begin{proof}
The primary counts are the standard cyclic-factor kernel counts~\cite[Lemma~3]{LucaShparlinski2003}: in a cyclic factor of exponent $p^{k_i}$ the proportion killed by $p^{k_p-j}$ is $p^{-\max(0,k_i-k_p+j)}$. Multiplication across independent factors gives the displayed formula. With $S_j=\Pr(Y_p\ge j)$, $S_0=1$ and $S_{j+1}\le S_j/p$. The masses $S_j-S_{j+1}$ are decreasing, and their initial sums are $1-S_j\ge1-p^{-j}$. Pad the finite mass vector by zeros. Its leading partial sums dominate those of the infinite geometric law. Schur concavity (or truncation with the remaining tail in one atom and passage to the limit) gives the stated entropy domination. For $\alpha\ne1,\infty$ the geometric entropy is
\[
 h_\alpha(p)=\frac{\alpha\ln(1-p^{-1})-\ln(1-p^{-\alpha})}{(1-\alpha)\ln2}.
\]
For $\alpha=1$ it is $-\log_2(1-p^{-1})+\log_2(p)/(p-1)$, and for $\alpha=\infty$ it is $-\log_2(1-p^{-1})$. Expansion gives the stated bounds. The maximum-order mass bound follows by independence and Mertens' theorem, splitting at $p=n$. The product for larger primes is bounded below by an absolute constant since there are at most $n$ such prime divisors. The last two inequalities follow from this single atom. The empty product for the trivial group is one. These are supporting estimates, not a new primary counting or majorization theorem.
\end{proof}

\subsection{A one-bit Fourier target}
\begin{lemma}[Nonadaptive Fourier list decoding]\label{lem:fourier-list}
For integer $n\ge1$, let $g(u)=\mathbb E_\omega(-1)^{A(u;\omega)}$ on $\mathbb F_2^n$, with independent coins at each query. Given $0<\eta\le1$, a list of $O(n/\eta^2)$ frequencies can be produced by $O(n^2/\eta^2)$ nonadaptive queries and polynomial further time, containing any fixed $r$ with $|\widehat g(r)|\ge\eta$ with probability at least $3/4$. This is a per-frequency guarantee, not simultaneous completeness.
\end{lemma}
\begin{proof}
In the Goldreich--Levin decoder~\cite{GoldreichLevin1989}, draw $k$ independent uniform masks $v_i$, with $M=2^k-1\ge16n/\eta^2$ and $M=O(n/\eta^2)$. The nonempty XOR sums $v_S=\bigoplus_{i\in S}v_i$ are pairwise independent and uniform. Query $A(v_S\oplus e_j)$ with independent coins for every $S\ne\varnothing$ and coordinate $j$ ($e_j$ is its unit vector). For every guess $b\in\{0,1\}^k$ of $(v_i\cdot\bar r)_i$ form
\[
 Z_j(b)=M^{-1}\sum_{S\ne\varnothing}(-1)^{A(v_S\oplus e_j)+\sum_{i\in S}b_i}.
\]
Convert each sign pattern to bits ($+1\mapsto0$, $-1\mapsto1$, ties arbitrary) and list it and its bitwise complement. At the true guess, each summand equals $(-1)^{A(v_S\oplus e_j)}\xi_r(v_S)$, with mean $(-1)^{(\bar r)_j}\widehat g(r)$. Pairwise independence holds without conditioning on the guess. Chebyshev and a union bound give error at most $n/(M\eta^2)$ for the sign pattern or its complement according to the sign of $\widehat g(r)$. The query, list and processing bounds follow from the choice of $M$.
\end{proof}

\begin{theorem}[Weak one-bit prediction is factoring-equivalent]\label{thm:order-fourier}
Suppose a uniform randomized polynomial-time predictor $A(N,u;\omega)$ (with internal random coin tape $\omega$, not given the random base) satisfies
\[
 \Pr_{u,R,\omega}[A(N,u;\omega)=u\cdot\bar R]\ge\tfrac12+\varepsilon,
 \qquad \varepsilon\ge n^{-c},
\]
for every sufficiently large $N$ and a fixed $c>0$. Then $\mathsf{Factor}\in\mathbf{FBPP}$. Conversely, efficient randomized factorization yields such a predictor, with advantage $\Omega(1/\log(n+2))$. The forward reduction uses $O(n^2/\varepsilon^2)$ nonadaptive predictor calls for constant failure probability, and polynomial further time. The queried bits are not a fixed hidden secret supplied to the predictor. The success criterion averages over a fresh random order.
\end{theorem}

\begin{proof}
Write $g(u)=\mathbb E_\omega(-1)^{A(N,u;\omega)}$. Its correlation $\sum_rP_N(r)\widehat g(r)$ is at least $2\varepsilon$. For $B=\max(2,\lceil n/\varepsilon\rceil)$, Lemma~\ref{lem:order-coverage} bounds the mass of $r$ with $\lambda\nmid W_Br$ by $\varepsilon$. Since $|\widehat g|\le1$, some useful $r$ has $\widehat g(r)\ge\varepsilon$. Apply Lemma~\ref{lem:fourier-list} and multiply $W_B$ by all positive list entries (or use their lcm). With constant probability the result is divisible by $\lambda$. Factor, verify and repeat independent batches if needed. All candidates have polynomial bit length and all predictor calls within a fixed number of batches are nonadaptive. Conversely, compute a verified factorization with negligible failure probability, obtain $\lambda$, and predict its parity. Orthogonality gives advantage $P_N(\lambda)/2$ before the negligible error adjustment. Apply Lemma~\ref{thm:order-entropy}.
\end{proof}

\subsection{Distributional and nonuniform consequences of spectral extraction}
\begin{proposition}[Average-modulus spectral extraction]\label{prop:average-spectral}
For each $n$ let $\mathcal D_n$ be any distribution on $n$-bit moduli $N\ge2$. No sampling algorithm for $\mathcal D_n$ is needed by the reduction. If a uniform polynomial-time sign predictor has mean correlation $\mathbb E_{N\sim\mathcal D_n}\langle g_N,F_N\rangle\ge\beta(n)>0$ with known inverse-polynomial lower bound $\beta$, there is a uniform randomized factoring algorithm succeeding with probability $\Omega(\beta)$ over $N\sim\mathcal D_n$ and its random tape, in time polynomial in $n,1/\beta$. Conversely, if a uniform factoring procedure produces verified factorizations with mean probability $s$ over $\mathcal D_n$, a predictor has mean correlation $\Omega(s/\log(n+2))$. The forward implication also holds when the signed correlation premise is replaced by $\mathbb E_N\sum_rP_N(r)|\widehat g_N(r)|\ge\beta$ (hence also for average absolute correlation), or by $\mathbb E_{N,a}|\widehat g_{N,a}(R)|\ge\beta$ for uniform units and a base-visible predictor. In the visible case it holds for samplable base laws dominated by $K$ times the uniform law, with polynomial further time in $K$. The same conclusion holds for fixed-width encodings with leading zeros. In the worst-case-by-modulus version, polynomial-size nonuniform bounded-error predictors with inverse-polynomial correlation on every modulus exist if and only if factoring has polynomial-size deterministic output circuits (length-only nonuniformity).
\end{proposition}
\begin{proof}
In the hidden model sample $R$ independently of the decoder given $N$. In the visible model sample the base and let $R$ be its order. In either case the premise implies that the joint probability of a coefficient of magnitude at least $\beta/2$ at $R$ is at least $\beta/2$ (the signed and absolute correlation criteria are bounded by weighted absolute mass). Lemma~\ref{lem:fourier-list} at threshold $\beta/2$ then includes the sampled order with probability at least $3\beta/8$. Lemma~\ref{lem:order-coverage}, with $B=\max(2,\lceil8Kn/\beta\rceil)$ ($K=1$ in the hidden or uniform-base case), bounds the joint probability $\lambda\nmid W_BR$ by $\beta/8$. Multiply $W_B$ by the lcm of positive list entries, with empty lcm equal to one. With probability at least $\beta/4$ this is a multiple of $\lambda$. The verified exponent-to-factoring reduction succeeds with constant conditional probability. All calls are nonadaptive, and the algorithm does not sample the modulus law. Bounded rejection or capped base sampling can use error below a fixed fraction of $\beta$.

Conversely a verified factorization gives $\lambda$. Predict its parity and use a fair bit on failure. Lemma~\ref{thm:order-entropy} gives correlation at least the factoring success probability times $\Omega(1/\log(n+2))$ on each modulus. Average this inequality. For the nonuniform assertion, use the predictor circuits as oracle gates in the same decoder. Amplify verified factoring on every modulus to failure below $2^{-2n}$ and union bound over at most $2^n$ inputs to fix one length-dependent random tape. The converse uses the factorization circuits directly.
\end{proof}

The hidden-base hypothesis in Theorem~\ref{thm:order-fourier} is a uniform guarantee for every sufficiently large modulus. The average-case restrictions studied next are different quantifiers. An average-case factoring consequence requires the corresponding distributional reduction. Proposition~\ref{prop:average-spectral} gives the distributional reduction, including a visible base. Applied to a point mass at $N$, its visible-base premise with inverse-polynomial absolute advantage and an efficiently samplable base law dominated by a polynomial multiple of the uniform unit law gives a verified factoring procedure with constant success probability by independent repetition. Conversely, efficient factoring computes the visible order by the method of Theorem~\ref{thm:order-threshold}.

\section{Arithmetic fibers and order-deficit probability laws}\label{sec:replay}\label{sec:main-laws}\label{sec:uniform-tails}
\subsection{Balanced ensembles and notation}
Let $m=\lfloor n/2\rfloor$, $X=2^m$, $\mathcal P_m=\{p\in[X/2,X):p\text{ prime}\}$ and $\mathcal S_n=\{pq:p,q\in\mathcal P_m,\ p<q\}$. For widths with $\mathcal S_n\ne\varnothing$, sample $N$ uniformly from $\mathcal S_n$ and a unit uniformly modulo $N$. All asymptotic ensemble bounds concern sufficiently large widths. Use exactly $n$ bits for $N,a,R$ with leading zeros, and throughout the remaining arithmetic sections use the same $n$-bit mask and Fourier conventions in $F_N$ even when the modulus has fewer than $n$ significant bits. Thus $|\mathcal S_n|=2^{n-O(\log n)}$ and $\varphi(N)\asymp2^n$. Put
\[
 G=\gcd(p-1,q-1),\qquad D=\lambda(N)/R,\qquad K=\varphi(N)/R=GD.
\]
Binary polynomial maps are vector-valued maps over $\mathbb F_2$, with outputs read as nonnegative integers where appropriate. Their degree is the maximum total degree of their multilinear coordinate polynomials. Affine means degree at most one. Write $\nu_\ell(z)$ for the valuation at prime $\ell$ of a nonzero integer $z$, $C_k$ for the cyclic group of order $k$, and $v_+=\max(0,v)$. Dyadic means a power of two. A probability is negligible if it is $n^{-\omega(1)}$. A library may select its member arbitrarily. Hidden-base libraries are independent of the sampled unit. Visible-base libraries may be arbitrary families indexed by the encoded base. All ensuing bounds are nonuniform unless explicitly stated otherwise. For a Boolean phase $P$, its hidden-base correlation is $\mathbb E_N|\langle F_N,(-1)^{P(\bar N,\cdot)}\rangle|$. Its visible-base correlation is $\mathbb E_{N,a}|\widehat{(-1)^{P(\bar N,\bar a,\cdot)}}(\bar R)|$. Write $C_d^{\rm hid},C_d^{\rm vis}$ for their respective suprema over joint binary polynomials of total degree at most $d$, and $A_d^{\rm hid},A_d^{\rm vis}$ for optimal degree-at-most-$d$ order-hit probabilities in the corresponding joint input bits. Write $\widetilde A_d^{\rm vis}$ for the larger visible-base order-hit supremum allowing arbitrary families indexed by $a$, each of degree at most $d$ in the modulus bits. In particular $A_d^{\rm vis}\le\widetilde A_d^{\rm vis}$. Event-restricted correlations insert the indicator before averaging over orders. For a signed predictor $g_N(u)$ (mean of $(-1)^{\text{output bit}}$), write $\beta=\mathbb E_N|\langle F_N,g_N\rangle|$ in the hidden model, with the analogous visible-base convention above.

\subsection{Uniform deficit moments and limiting laws}
Fix $j\ge1$ and distinct uniform primes $A_1,\ldots,A_j\in[X/2,X)$, put $N=\prod_i A_i$, and draw a uniform unit $a$ modulo $N$. Write $R=\operatorname{ord}_N(a)$ and $K_{X,j}=\varphi(N)/R$. All constants may depend on fixed $j$.

\begin{theorem}[Uniform totient-deficit moments]\label{thm:multi-totient-coupling}\label{lem:totient-deficit-moment}\label{thm:totient-moments-sharp}
For each fixed $j\ge1$ and $0<t<1$, $\sup_X\mathbb E K_{X,j}^t<\infty$ over intervals admitting the sampling experiment. For $t\ge1$, $\mathbb E K_{X,j}^t\to\infty$. In particular $\Pr(K_{X,j}>H)\le C_{t,j}H^{-t}$ for $H\ge1$ and $0<t<1$.
\end{theorem}

\begin{proof}
First allow independent primes with repetition, using the abstract product of their cyclic groups. At a prime $\ell$, write $e_i=\nu_\ell(A_i-1)$, $M=\max_i e_i$, $S=\sum_i e_i$. The order deficit in the exponent of the product group has conditional tail bounded by $\ell^{-h}$ at level $h\ge1$ and vanishes if $M=0$ (Lemma~\ref{thm:order-entropy}). The totient deficit exponent is $S-M$ plus that exponent deficit. Thus its conditional $t$-moment is at most $\ell^{t(S-M)}(1+C_t\ell^{t-1}\mathbf1_{M>0})$. This local moment is at most
\[
 1+C_t\ell^{t-1}\sum_i\mathbf1_{e_i\ge1}
 +C'_t\sum_{\substack{a\in\mathbb N^j\\|\operatorname{supp}a|\ge2}}
 \ell^{t(\sum_i a_i-\max_i a_i)}\mathbf1_{e_i\ge a_i\ (\forall i)}.
\]
For $M=0$ or singleton support this is immediate. Otherwise the term $a=e$ dominates the required moment for a sufficiently large $C'_t$. Expanding the product of these nonnegative bounds gives a sum of divisibility events $L_i\mid A_i-1$ with nonnegative weights $w(L_1,\ldots,L_j)$.

Choose $0<\eta<(1-t)/4$. The weighted series $\sum_L w(L)\prod_i L_i^{-1+\eta}$ converges. Indeed its local singleton contribution is $O_{t,j}(\ell^{t-2+\eta})$, and in the multi-support contribution put $b=\sum_i a_i\ge2$. Each term is bounded by $\ell^{-(1-t-\eta)b-t}$ because $\max_i a_i\ge1$, and the number of vectors at level $b$ is at most $(b+1)^j$. Summing gives $O_{t,j}(\ell^{t-2+2\eta})$. The exponent is strictly less than $-1$. The product over primes therefore converges absolutely.

For all $L_i\le\sqrt X$, independence and the Brun--Titchmarsh inequality~\cite{MontgomeryVaughan2007} bound the event probability by $C_j\prod_i \varphi(L_i)^{-1}\le C_{j,\eta}\prod_i L_i^{-1+\eta}$. For the remaining nonempty events, every $L_i<X$ and elementary progression counting gives $C_j(\ln X)^j\prod_i L_i^{-1}$, which is at most $C_j(\ln X)^j X^{-\eta/2}\prod_i L_i^{-1+\eta}$. The convergent series proves the uniform moment bound, which survives conditioning on distinctness. For $j\ge2$, $K_{X,j}\ge G_X=\gcd(A_1-1,A_2-1)$. The identity $G_X=\sum_{d\mid G_X}\varphi(d)$ and the prime number theorem in each fixed progression give $\liminf_X\mathbb E K_{X,j}\ge\sum_{\ell\le B,\ \ell\text{ prime}}1/(\ell-1)$ for any fixed $B$. Let $B\to\infty$ and use $K_{X,j}\ge1$ to obtain divergence for all $t\ge1$. For $j=1$, the cyclic index identity $\Pr(\ell\mid K_{X,1})=\ell^{-1}\Pr(\ell\mid A_1-1)$ gives the divergent lower bound $\sum_{\ell\le B}1/\ell$ in the limiting first moment using the divisor-sum identity and fixed progressions. This also gives divergence of higher moments.

\end{proof}

\subsection{A sharp multi-prime deficit law}
For fixed $j\ge2$, define independent limiting variables $E_{i,\ell}$ indexed by primes $\ell$ and $1\le i\le j$, with $\Pr(E_{i,\ell}\ge k)=1/\varphi(\ell^k)$ for $k\ge1$. Given these exponents, sample a uniform element of the product of cyclic $\ell$-groups of orders $\ell^{E_{i,\ell}}$, independently across primes. Write $J_\ell$ for the sum of exponents minus the exponent of that element's order. Set $K_{\infty,j}=\prod_\ell\ell^{J_\ell}$. The probability of a nonzero $J_\ell$ is $O_j(\ell^{-2})$ (at least two positive valuations, or one positive valuation with order deficit). Hence this product is finite almost surely.

\begin{theorem}[Multi-prime totient-deficit tail and explicit logarithmic exponent]\label{thm:multi-totient-tail}\label{thm:totient-deficit-tail}
For $j\ge2$ define $c_1=j+\binom j2$ and $c_a=\binom j{a+1}$ for $2\le a\le j-1$, and put $C=\sum_a c_a=2^j-1$. Then
\[
 \Pr(K_{\infty,j}>x)\sim
 \frac{\kappa_j^{K}}{(C-1)!\prod_{a=1}^{j-1}a^{c_a}}
 \frac{(\ln x)^{C-1}}{x},\qquad
 \kappa_j^{K}=\prod_\ell(1-1/\ell)^C\mathbb E\ell^{J_\ell}\in(0,\infty).
\]
The relative error in the limiting law is $O_j(1/\ln x)$ as $x\to\infty$. For any fixed $A>0$, replacing $K_{\infty,j}$ by $K_{X,j}$ adds an absolute error $O_{A,j}((\ln X)^{-A})$, uniformly in $x$. In particular for fixed $B>0$ the same asymptotic holds along $x=x(X)\to\infty$ with $x\le(\ln X)^B$. At $j=2$ the logarithmic power is two, and at $j=3$ it is six.
\end{theorem}
\begin{proof}
The conditional event $J_\ell\ge k$ is that each primary element is killed by $\ell^{S-k}$, where $S=\sum_i e_i$. It is impossible if $S<k$. The mass of an environment $e=(e_1,\ldots,e_j)$ is at most $\ell^{-S}$ for $S=\sum_i e_i$, since each positive valuation has mass exactly $\ell^{-e_i}$. For $k\ge1$, only $S\ge k$ can contribute to $J_\ell\ge k$. Write $h=S-k\ge0$. The conditional event probability is $\ell^{-L}$ where $L=\sum_i(e_i-h)_+$. We have $L\ge\max(0,k-(j-1)h)$, so $h+L\ge\lceil k/(j-1)\rceil$. Summing over $h\le k$ with at most $(2k+1)^j$ environments per $h$, and then over $h>k$ by the geometric bound $\ell^{-k-h}$, yields
\[
 \Pr(J_\ell\ge k)\le C_j(k+1)^{j+1}\ell^{-k-\lceil k/(j-1)\rceil}.
\]
To compute all terms of order $\ell^{-1}$ in $\mathbb E\ell^{J_\ell}$, classify $h+L=1$. If $h=0$, then $L=k$, hence $k=1$: the $j$ environments have exactly one valuation equal to one and the associated element has order one. If $h=1$, then $L=0$, all valuations are at most one, and exactly $k+1$ of them are one. There are $\binom j{k+1}$ such environments. These are the only cases. The unused zero-valuation factors have product $1+O_j(1/\ell)$ at odd primes, and $\Pr(J_\ell\ge k+1)=O_j(\ell^{-k-2})$ when $k\le j-1$. All other terms at those fixed $k$ have $h+L\ge2$ and total $O_j(\ell^{-k-2})$, by the same finite-sum/geometric-tail argument. Thus, for $1\le k\le j-1$,
\[
 p_{\ell,k}:=\Pr(J_\ell=k)=c_k\ell^{-k-1}+O_j(\ell^{-k-2}).
\]
In particular $p_{\ell,0}=1-O_j(\ell^{-2})$ and the product of these constant terms over odd primes is positive.

For real $z>1$, independence and absolute convergence give the Dirichlet factorization
\[
 \sum_{n\ge1}n^2\Pr(K_{\infty,j}=n)n^{-z}
 =H(z)\prod_{a=1}^{j-1}\zeta(az-a+1)^{c_a}.
\]
Here $H$ multiplies the local series at every $\ell$ by $\prod_a(1-\ell^{-az+a-1})^{c_a}$. Normalize the odd-prime series by their constant terms (retaining the product of those terms). At $2$ use the unnormalized series. Its coefficients $h(n)$ satisfy $\sum |h(n)|n^{-\sigma}<\infty$ for $\sigma=1-1/(4j)$. Indeed the displayed first-order terms cancel and their errors are $O_j(\ell^{-2+(1-\sigma)(j-1)})$. Products of two leading terms are $O_j(\ell^{-2+2(1-\sigma)(j-1)})$. For $k\ge j$, the weighted absolute local terms are bounded by $C_j(k+1)^{j+1}\ell^{(1-\sigma)k-\lceil k/(j-1)\rceil}$. Grouping by $b=\lceil k/(j-1)\rceil\ge2$ gives a sum $O_j(\ell^{-3/2})$. These estimates also hold for the absolute local coefficient norms of the finite polynomial factors. At $2$ the same geometric convergence suffices without normalization. Hence $H(1)=\kappa_j^{K}>0$, with positivity from each local factor and the summable errors.

For completeness we give the error estimate in the summatory argument. Here $\zeta(s)=\sum_{u\ge1}u^{-s}$ for real $s>1$. The series $\zeta(az-a+1)$ has coefficients $b_a(n)=u^{a-1}$ for $n=u^a$ and zero otherwise. For $x\ge1$, its summatory function is $x/a+O_a(x^{1-1/a})$ (also for $a=1$), by the elementary power sum, and $\sum_{n\le x}b_a(n)/n=(\ln x)/a+O_a(1)$. For a convolution of $r\ge2$ such sequences, induction gives
\[
 \sum_{n\le x}(b_{a_1}*\cdots*b_{a_r})(n)
 =\frac{x(\ln x)^{r-1}}{(r-1)!\prod_i a_i}+O_{a_1,\ldots,a_r}(x(1+\ln x)^{r-2}).
\]
For $r=2$, summing the power-sum error against the second sequence costs $O(x)$, since $\sum_{n\le x}b_a(n)n^{-1+\delta}=O_{a,\delta}(x^\delta)$ for $\delta>0$. For each subsequent induction step partial summation of the harmonic sum gives the integral of $(\ln(x/t))^{r-2}/a$ against $dt/t$, with error $O((1+\ln x)^{r-2})$. The previous error summed against $b_a(n)/n$ has the same order. Finally convolve with $h(n)$. Absolute convergence at $\sigma<1$ gives $\sum |h(n)|n^{-1}(1+\ln n)^k<\infty$ for each fixed $k$, and $\sum_{n>x}|h(n)|/n=O(x^{\sigma-1})$. The binomial expansion of $(\ln(x/n))^{C-1}$ shows that the leading coefficient is multiplied by $H(1)$ and the error remains $O_j(x(1+\ln x)^{C-2})$. Partial summation for the strict tail, $2\int_x^\infty S(t)t^{-3}dt-S(x)x^{-2}$ with $S(t)=\sum_{n\le t}n^2\Pr(K_{\infty,j}=n)$, gives the claimed leading term and relative error. Relative transfer follows from the coupling below: the additional relative error is $O_{A,j}(x(\ln X)^{-A}/(\ln x)^{C-1})$. Taking $A>B$ proves the stated uniform range. \par\smallskip\noindent\textit{Finite prime ensembles.} Put $y=\exp(\sqrt{\ln X})$. Ford's shifted-prime approximation~\cite[Thm.~1]{Ford2025Shifted} with $\gamma=1/2$ (Bombieri--Vinogradov) and any fixed $0<\alpha<1/2$,  applied to the prime intervals by subtracting the two prefix measures, couples the vectors of valuations at all $\ell\le y$ with the independent environment above, with total-variation error $O_A((\ln X)^{-A})$ for every fixed $A>0$. Independent prime sampling and conditioning on distinctness add only $O_j(1/\pi(X))$. Conditional on matching exponents, couple the uniform primary elements exactly. For a prime $\ell>y$, a nonzero $J_\ell$ requires either divisibility of two shifted primes by $\ell$ or a nonzero primary exponent deficit. The former union has probability $O_j((\ln X)^2/y)$: for $y<\ell<X$, progression counting and the prime number theorem give probability $O(\ln X/\ell)$ for each independent sampled prime, and $\sum_{m>y}m^{-2}=O(1/y)$. Conditioning on distinctness multiplies this by a bounded factor. For the latter, conditional probability at each $\ell$ dividing $\prod_i(A_i-1)$ is at most $1/\ell$, and the number of such primes is $O_j(\ln X)$, giving $O_j(\ln X/y)$. In the limiting model the corresponding union has probability $O_j(1/y)$. Thus $\|\mathcal L(K_{X,j})-\mathcal L(K_{\infty,j})\|_{\rm TV}=O_A((\ln X)^{-A})$, as required above.
\end{proof}

Residual-index averages~\cite{AkbaryFelix2018} and random-integer LCM averages and limit laws~\cite{HilberdinkToth2016,BostanMarynychRaschel2019} precede this approach. Here the local law includes both shifted-prime valuations and uniform element-order deficits. The contribution is the resulting multi-prime pole multiplicity and explicit tail constant, not Euler products or the sieve approximation.

\subsection{Spectral norms of the order matrices}
Return to the balanced ensembles and fixed-width conventions above.
\begin{lemma}[Spectral norm of the prime and semiprime order-Fourier matrices]\label{lem:order-spectral-norm}
For integer $n\ge1$, let $\mathcal P_n=\{p\in[2^{n-1},2^n):p\text{ prime}\}$, put $\mathcal P_0=\varnothing$, and, for $m=\lfloor n/2\rfloor$, let $\mathcal S_n=\{pq:p,q\in\mathcal P_m,\;p<q\}$ be the set of balanced semiprimes encoded with exactly $n$ bits, allowing leading zeros. Define the real order-Fourier matrices $M_{\mathcal P}\in\mathbb R^{|\mathcal P_n|\times 2^n}$ by $(M_{\mathcal P})_{p,u}:=F_p(u)$ and $M_{\mathcal S}\in\mathbb R^{|\mathcal S_n|\times 2^n}$ by $(M_{\mathcal S})_{N,u}:=F_N(u)$ using the $n$-bit zero-padded order in the inner product. Then
\[
 \|M_{\mathcal P}\|_{\mathrm{op}}\le\sqrt{2}\cdot 2^{n/2},\qquad
 \|M_{\mathcal S}\|_{\mathrm{op}}\le 2\sqrt{\max_{1\le r<2^n}\tau(r^2)}\cdot 2^{n/2}=2^{n/2+O(n/\log n)}.
\]
\end{lemma}
\begin{proof}
Let $H_n\in\mathbb R^{2^n\times 2^n}$ be the orthonormal Walsh--Hadamard matrix $(H_n)_{u,r}=2^{-n/2}(-1)^{u\cdot\bar r}$ ($H_n H_n^T=I_{2^n}$), and let $P_{\mathcal P}\in\mathbb R_{\ge0}^{|\mathcal P_n|\times 2^n}$ have entries $(P_{\mathcal P})_{p,r}=P_p(r)$ (so $P_p(0)=0$). Then $M_{\mathcal P}=2^{n/2}P_{\mathcal P}H_n$, whence $\|M_{\mathcal P}\|_{\mathrm{op}}=2^{n/2}\|P_{\mathcal P}\|_{\mathrm{op}}$, and similarly $\|M_{\mathcal S}\|_{\mathrm{op}}=2^{n/2}\|P_{\mathcal S}\|_{\mathrm{op}}$ for $(P_{\mathcal S})_{N,r}=P_N(r)$.

For $n=1$ the prime row set is empty. For $n=2$ its primes are $2,3$, so each column sum is at most two (in particular $P_2(1)=1$). For $n\ge3$, every $p\in\mathcal P_n$ is odd, and $G_p$ is cyclic of order $p-1\in[2^{n-1},2^n-2]$, so $P_p(r)=\frac{\varphi(r)}{p-1}\mathbf 1_{r\mid(p-1)}\le\frac{r}{2^{n-1}}\mathbf 1_{r\mid(p-1)}$. For every $1\le r\le 2^n-1$, the interval $[2^{n-1},2^n-2]$ contains at most $2^{n-1}/r+1\le 2^n/r$ multiples of $r$ when $r\le 2^{n-1}$, at most $1$ multiple when $2^{n-1}<r\le 2^n-2$, and $0$ multiples when $r=2^n-1$. In every case, 
\[
 \sum_{p\in\mathcal P_n}P_p(r)\le\frac{r}{2^{n-1}}\cdot\#\{k\in[2^{n-1},2^n-2]:r\mid k\}\le 2.
\]
For any unit vectors $x\in\mathbb R^{|\mathcal P_n|}$ and $y\in\mathbb R^{2^n}$, Cauchy--Schwarz (Schur's test) gives
\[
 |x^T P_{\mathcal P}y|
 \le\left(\sum_{p,r}x_p^2 P_p(r)\right)^{1/2}\left(\sum_{p,r}P_p(r)y_r^2\right)^{1/2}
 \le\left(\sum_p x_p^2\cdot 1\right)^{1/2}\left(\sum_r 2y_r^2\right)^{1/2}
 =\sqrt{2},
\]
proving $\|P_{\mathcal P}\|_{\mathrm{op}}\le\sqrt{2}$ and $\|M_{\mathcal P}\|_{\mathrm{op}}\le\sqrt{2}\cdot 2^{n/2}$.

For distinct primes $p,q\in\mathcal P_m$, $G_{pq}\cong G_p\times G_q$ has order law $R=\operatorname{lcm}(R_p,R_q)$, so for every $1\le r<2^n$,
\[
\begin{adjustbox}{max width=\linewidth}$\displaystyle \sum_{N\in\mathcal S_n}P_N(r)
 \le\sum_{\operatorname{lcm}(d_1,d_2)=r}\left(\sum_{p\in\mathcal P_m}P_p(d_1)\right)\left(\sum_{q\in\mathcal P_m}P_q(d_2)\right)
 \le 4\cdot\#\{(d_1,d_2):\operatorname{lcm}(d_1,d_2)=r\}
 =4\tau(r^2),$\end{adjustbox}
\]
where $q_i^{e_i}\parallel r$ means exact prime-power divisibility and $\tau(r^2)=\prod_{q_i^{e_i}\parallel r}(2e_i+1)$. For sufficiently large $n$, splitting prime divisors of $r<2^n$ at $T=\lceil n/(\log_2 n)^2\rceil$ (using $2e_i+1\le 2n+1$ for $q_i\le T$ and $2e_i+1\le 3^{e_i}$ with $\sum_{q_i>T}e_i<n/\log_2 T$ for $q_i>T$) yields $\max_{1\le r<2^n}\tau(r^2)\le(2n+1)^T 3^{n/\log_2 T}=2^{O(n/\log n)}$. Applying the same Schur bound with max row sum $1$ and max column sum at most $4\max_{r<2^n}\tau(r^2)$ gives $\|P_{\mathcal S}\|_{\mathrm{op}}\le 2\sqrt{\max_{r<2^n}\tau(r^2)}$ and the claimed bound on $\|M_{\mathcal S}\|_{\mathrm{op}}$.
\end{proof}

\subsection{Semiprime-specific binary exponent barriers}\label{subsec:binary-exponent}
Use the balanced base-hidden ensemble and notation introduced above. We allow arbitrary nonuniform exponent maps, independent of the sampled unit. Let $K=\varphi(N)/R$ and $t=\nu_2(p-q)$ (valuation of the absolute difference).

\begin{lemma}[Joint deficit and prime-difference moment]\label{lem:joint-deficit-v2}
Uniformly in the balanced semiprime ensemble,
\[
 \mathbb E[K2^t]\le 2^{O(n/\log n)}.
\]
\end{lemma}
\begin{proof}
Write $I_p=(p-1)/R_p$, $I_q=(q-1)/R_q$. Then $K=I_p I_q\gcd(R_p,R_q)$, where the local orders are independent conditional on the primes. The cyclic order law yields $\mathbb E[I_p\mid p]=\sum_{d\mid p-1}\varphi(d)/d\le\tau(p-1)$, and analogously for $q$. Thus the conditional expectation of $K$ is bounded by $2^{O(n/\log n)}\gcd(p-1,q-1)$, uniformly in the primes.

It remains to bound $\mathbb E[\gcd(p-1,q-1)2^t]$. Use $\gcd(p-1,q-1)=\sum_{d\mid p-1,\,d\mid q-1}\varphi(d)$ and $2^t\le\sum_{h=0}^t2^h$. For fixed $d\le X$ and $0\le h\le m$, count ordered distinct prime pairs satisfying $p\equiv q\equiv1\pmod d$ and $p\equiv q\pmod{2^h}$. There are at most $2X/d$ choices for $p$. For each, the number of \emph{other} integers $q$ in the interval in the same residue class modulo $\operatorname{lcm}(d,2^h)$ is at most $2X/\operatorname{lcm}(d,2^h)$ (zero if the modulus exceeds $X$). Divide by the number $\Theta(X^2/(\ln X)^2)$ of ordered distinct prime pairs. The expectation is therefore at most
\[
 O((\ln X)^2)\sum_{h=0}^m\sum_{d\le X}\frac{\varphi(d)\gcd(d,2^h)}{d^2}.
\]
The inner sum is $O((h+1)(1+\ln X))$: write $d=2^s e$ with $e$ odd, use $\varphi(d)\le d$, and sum $2^{\min(s,h)-s}/e$. Hence the displayed expectation is $O((1+\ln X)^5)$. Multiplication by the uniform divisor bound proves the assertion.
\end{proof}

\begin{lemma}[Quadratic fibers modulo a power of two]\label{lem:quadratic-2adic-fiber}
For integer $m\ge1$ and residues $x,s$ modulo $X=2^m$ and real $T\ge0$, the number of ordered distinct pairs of integers $p,q\in[X/2,X)$ with $pq\equiv x\pmod X$, $p+q\equiv s\pmod X$, and $\nu_2(p-q)\le T$ is at most $8\cdot 2^T$.
\end{lemma}
\begin{proof}
The residue of $p$ determines that of $q$, and both residues uniquely determine the integers in the interval. Put $y=2p-s\pmod X$. Then $y^2\equiv s^2-4x\pmod X$ and $y\equiv p-q\pmod X$. Each $y$ has at most two preimages $p$ modulo $X$. If the right side is nonzero modulo $X$, its valuation must be $2t_0<m$, and each root has valuation $t_0$. Dividing the square congruence by $2^{2t_0}$ gives an odd square congruence modulo $2^{m-2t_0}$. There are at most four odd square roots modulo any positive power of two: the quotient of any two odd roots is a root of unity of order dividing two, and $(z-1)(z+1)$ divisible by $2^k$ forces $z\equiv\pm1\pmod{2^{k-1}}$ for $k\ge3$. The smaller moduli are immediate. Lifting yields at most $4\cdot2^{t_0}$ roots modulo $X$. If the right side is zero, all roots are divisible by $2^{\lceil m/2\rceil}$. There are at most $2^{\lfloor m/2\rfloor}$ roots. The valuation restriction makes either count at most $4\cdot2^T$, or there are no admissible pairs. The two-preimage bound finishes the proof.
\end{proof}

\subsection{High-block quotient identity}\label{subsec:reverse-affine}

\begin{lemma}[High-block quotient identity]\label{thm:reverse-rank}
For a balanced semiprime, write $K=\varphi(N)/R$, $Y=2^b$ with integer $m\le b<n$, and $h=\lfloor N/Y\rfloor$. Then
\[
 \lfloor R/Y\rfloor\in\{\lfloor h/K\rfloor,\lfloor h/K\rfloor-1\}.
\]
\end{lemma}
\begin{proof}
For odd factors $K\ge2$ since $\gcd(p-1,q-1)\ge2$. Hence $0<(p+q-1)/(KY)<1$ as $Y\ge X$. The only balanced pair containing $2$ is $(2,3)$, for which $p+q-1=4\le Y$ and $K\ge1$. In every case the subtracted quantity is at most one. Substitute $R=(N-p-q+1)/K$ and use $\lfloor N/(KY)\rfloor=\lfloor h/K\rfloor$.
\end{proof}

\paragraph{Prior work.} Shparlinski~\cite{Shparlinski1998Squarefree} studies binary polynomial bounds for square-free testing. Unlike real interpolation, binary degree permits parity of the least significant bit to have degree one (its real interpolant on $2^n$ consecutive integers has degree $2^n-1$).

\subsection{Arithmetic difference fibers}
The following binary average-agreement estimate differs from the real/integer interpolation bounds of Adelmann--Winterhof~\cite{AdelmannWinterhof2006}.

\begin{lemma}[Arithmetic difference fibers and their common pair-counting estimate]\label{lem:arithmetic-difference-fiber}\label{lem:scaled-difference-fiber}
(i) For integers $d\ne0,e$ and $g\in[1,X]\cap\mathbb N$, the number of ordered quadruples of integers $p,q,p',q'\in[X/2,X)$, all $1\pmod g$, satisfying $p'q'-pq=d$ and $p'+q'-p-q=e$ is at most $(X/g)2^{O(n/\log n)}$, uniformly in $g,d,e$. In particular $g=1$ gives the unrestricted fiber.

(ii) Let $k\ge1$, $b=\max(0,\lceil\log_2(X/k)\rceil)$, and let $E$ be any subset of $\mathcal S_n$ with $g\mid G$ and $k\mid\varphi(N)$. Associate the integer $R_N=\varphi(N)/k$ to $N\in E$. Let $W$ be a binary subspace of dimension $h$ supported on $l\le m$ low input coordinates, and let $v\ge0$. Suppose for each nonzero $w\in W$, among pairs in $E$ with input XOR difference $w$ and equal output bits above the lowest $b$ bits, at most $2^v$ output XOR differences occur. Then
\begin{equation}\label{eq:common-pair-count}
 \frac{|E|}{2^n}\le O(n)2^{-h}+2^{-m/2+(l+b)/4+(v-\log_2 g)/2+O(n/\log n)}.
\end{equation}
\end{lemma}
\begin{proof}
(i) Substitute $p=1+g u$ and similarly for the other factors. The transformed variables lie in an interval of length at most $Y=X/g\ge1$ and have product difference $d_0=(d-e)/g^2$ and sum difference $e_0=e/g$. Nonintegral differences give an empty fiber. For differences $s,t$ of the first and second factors, $s+t=e_0$, the equation is $d_0=s v+t u+st$. If $e_0\ne0$ and $s\ne0$, the solution lattice in $(u,v)$ has primitive direction $(s/r,-t/r)$, where $r=\gcd(|s|,|e_0|)$. Its intersection with the interval box has at most $1+Yr/|s|$ points. Summing over signed $s$ costs $O(Y(1+\tau(|e_0|)\log(Y+1)))$, using $\gcd(s,|e_0|)\le\sum_{r\mid s,\ r\mid e_0}r$. If $s=0$, one coordinate is fixed and there are $O(Y)$ solutions. If $e_0=0$, then $d_0\ne0$ and $d_0=s(v-u-s)$, so at most $2\tau(|d_0|)$ signed divisors $s$ occur, each leaving $O(Y)$ choices. All nonempty differences have magnitude $O(X^2)$. The maximal divisor bound proves (i).

(ii) Partition $E$ by input cosets of $W$ and the high output above bit $b$. Each coset fixes the high modulus block. The identity $kR_N=N-p-q+1$ confines $R_N$ to an interval of length at most $3X/k\le3\cdot 2^b$. Thus there are at most $4\cdot 2^{n-h}$ cells. In a cell of size $z$, mean joint input/output Hamming distance is at most $(l+b)/2$. Markov's inequality ensures at least $z^2/(l+b+2)$ ordered pairs of distance at most $\lfloor(l+b)/2\rfloor+1$. If $P$ counts distinct such pairs, Cauchy--Schwarz gives $P+|E|\ge |E|^2/[4(l+b+2)2^{n-h}]$. Each of at most $2^h$ nonzero input differences permits at most $2^v$ output differences. For any such pair of XOR differences there are at most $2^{(l+b)/2+1}$ signed integer difference pairs. They specify the nonzero product difference $d=N'-N$ and sum difference $e=d-k(R_{N'}-R_N)$. By (i), $P\le 2^{m-\log_2 g+h+v+(l+b)/2+O(n/\log n)}$. Solving the quadratic inequality for $|E|/2^n$, using $n=2m+O(1)$, gives~\eqref{eq:common-pair-count}.
\end{proof}

\section{Spectral and polynomial prediction barriers}\label{sec:main-affine}\label{subsec:weighted-affine-cover}
\subsection{Polar tensors and affine covering}\label{subsec:polar-tensor}
Trilinear slice rank supplies the affine covering tool used below. Work over $\mathbb F_2$. Write $m=\lfloor n/2\rfloor$. $\pi_L$ denotes projection onto the low $m$ output coordinates. Let $f:\mathbb F_2^n\to\mathbb F_2^n$ be a vector polynomial of degree at most two and set
\[
 B_f(x,y)=f(x+y)+f(x)+f(y)+f(0),\qquad \mathcal T_f(x,y,t)=t\cdot B_f(x,y).
\]
This is an alternating bilinear map in $x,y$ and a trilinear form in $x,y,t$. For a trilinear form $T$, write $s(T)$ for its slice rank, the minimum number of terms, each a linear form in one variable times a bilinear form in the other two variables, whose sum is $T$. Write
\[
 a(T)=-\log_2\mathbb E_{x,y,t}(-1)^{T(x,y,t)}.
\]
The expectation is nonnegative and equals the probability that the contraction in any two variables vanishes identically in the third. We use the established trilinear rank theorem $s(T)\le C_{\rm sr} a(T)$ for an absolute constant $C_{\rm sr}$ over $\mathbb F_2$, specifically Lampert~\cite[Theorem~1.2]{Lampert2025}, which applies to every finite field. The earlier geometric-rank comparison of Cohen and Moshkovitz~\cite{CohenMoshkovitz2022} is historical context. Its stated field restriction excludes $\mathbb F_2$. Lampert gives $s(T)\le5a(T)+4\log_2(1+a(T))+29$. The linear bound follows for nonzero tensors since $a(T)\ge\log_2(4/3)$ (at least half the first contractions are nonzero, with rank at least one). The zero tensor is immediate. The applications to the arithmetic graph are the new statements here.

\begin{lemma}[Affine covering from polar-tensor slices]\label{lem:polar-slice-cover}
Let $f:\mathbb F_2^n\to\mathbb F_2^h$ be quadratic, with $h$ arbitrary, and suppose its polar tensor has a slice decomposition with $s_x,s_y,s_t$ terms in the three respective variables. There are input and output subspaces $U\le\mathbb F_2^n$ and $E\le\mathbb F_2^h$ with $\operatorname{codim}U\le s_x+s_y$ and $\dim E\le s_t$ such that, on each coset of $U$, the map $f$ modulo $E$ is affine. In particular there is a library of at most $2^{s_x+s_y+s_t}$ affine maps such that every $x$ has its exact value $f(x)$ in the library evaluated at $x$.
\end{lemma}
\begin{proof}
Intersect the kernels of all input-linear slice factors, including the factors in both input variables, to obtain $U$. Identify the output-linear factors in $t$ with vectors and let $E$ be their span. Then $B_f(u,v)\in E$ for $u,v\in U$, because the input slices vanish and all output slices take values in $E$. For any coset representative $z$, the map $u\mapsto f(z+u)+f(z)$ modulo $E$ is additive on $U$ by the quadratic polarization identity. Over $\mathbb F_2$ it is therefore linear. Extend this affine quotient map to the whole input space by a linear complement and lift it to the output space by a linear section of the quotient. For each coset this gives a representative affine map. Translating by every vector of $E$ covers every actual output on that coset. The number of maps is at most $2^{\operatorname{codim}U+\dim E}$. No efficient computation of a minimum slice decomposition is assumed.
\end{proof}

\subsection{Affine, quadratic and read-once barriers}
\begin{theorem}[Deficit-sensitive structured-offset slice bound]\label{thm:weighted-affine-slice}
Let $f:\mathbb F_2^n\to\mathbb F_2^n$ be affine and let $S\subseteq\mathbb F_2^n$ be a nonempty offset set, where sums of vectors are binary. For $0\le b\le m$, let $H_b$ project onto the coordinates above the lowest $b$ bits and define the projected difference-fiber budget
\[
 \rho_b(S)=\log_2\max_y |(S+S)\cap H_b^{-1}(y)|.
\]
It suffices to assume $\rho_b(S)\le\rho$ for the output width $b$ in the statement. In particular the original hypothesis $|S+S|\le2^\rho$ suffices, and $\rho_m(S)\le\rho$ suffices uniformly in $b\le m$. For $k\ge1$, $1\le g\le X$, and $b=\max(0,\lceil\log_2(X/k)\rceil)$, the count divided by $2^n$ of moduli $N\in\mathcal S_n$ with $g\mid G$ and with $\varphi(N)/k$ an integer represented in $f(\bar N)+S$ is at most
\[
 \boxed{\ \min\{O(n^2g^{-2}),\ 2^{-(2m-b+2\log_2 g-2\rho)/5+O(n/\log n)}\}.\ }
\]
All estimates are uniform. A singleton offset recovers the affine slice bound. An affine offset subspace with translation space $S_0$ has $\rho_b=\dim(S_0\cap\ker H_b)$, possibly much less than its dimension. A list of $2^r$ unrelated offsets still satisfies $\rho_b\le2r$.
\end{theorem}
\begin{proof}
On the counted set take $W$ to be any $l$ low coordinate subspace. For each input difference $w$, writing $f(x)=Mx+v_0$, the possible output differences lie in $Mw+S+S$ and have zero high projection. By hypothesis at most $2^\rho$ occur. Apply~\eqref{eq:common-pair-count} with $h=l,v=\rho$, and choose $l=\lfloor(2m-b+2\log_2 g-2\rho)/5\rfloor$ when positive (it is at most $4m/5$). Otherwise the exponential estimate is trivial. For probabilities, dividing instead by $|\mathcal S_n|$ costs only $O(n^2)$. Independently the progression restriction leaves at most $2X/g$ integer choices per factor, giving the $O(n^2g^{-2})$ cap.
\end{proof}

\begin{theorem}[Weighted structured affine-cover barrier]\label{thm:weighted-affine-cover}
For $t,\rho\ge0$, suppose the predictions at $x=\bar N$ are contained in a union of at most $2^t$ sets of the form $f_i(x)+S_i$, where each $f_i$ is affine and $\rho_m(S_i)\le\rho$ in the notation of Theorem~\ref{thm:weighted-affine-slice}. Write $M_0=m-5t-2\rho$. If $M_0\ge0$, the probability of an order hit is at most
\[
 \boxed{\ 2^{-M_0/7+O(n/\log n)}\quad\text{(hidden base)},\qquad
 2^{-M_0/9+O(n/\log n)}\quad\text{(visible base)}.\ }
\]
The hidden cover is independent of the unit. In the visible model the entire cover may vary arbitrarily with the encoded base, subject to the uniform bounds on $t,\rho$. Selection within the union is arbitrary. The original affine-library theorem is the case $\rho=0$.
On dyadic deficits $K=2^j$, the unnormalized hit mass in either model is at most $2^{-M_0/5+O(n/\log n)}$ (in particular $2^{t-m/5+O(n/\log n)}$ for affine libraries). 
\end{theorem}
\begin{proof}
First consider the hidden model. Since the unit group is $C_{\lambda(N)}\times C_G$, the number of elements of order dividing $r=\lambda(N)/d$ is $r\gcd(r,G)\le rG$ for $d\mid\lambda(N)$. Hence $\Pr(D=d\mid N)\le1/d$. On the slice $G=g,D=d$ we have $k=gd\ge g$, so $b\le m-\log_2 g+1$. Apply Theorem~\ref{thm:weighted-affine-slice} to each structured set, union over the at most $2^t$ sets, and use the progression cap. Normalization by $|\mathcal S_n|=2^{n-O(\log n)}$ and the conditional atom bound give an upper bound
\[
 2^{O(n/\log n)}\sum_{g\le X}\sum_{d\le2^n}\frac1d
 \min\{g^{-2},2^{-M_0/5}g^{-3/5}\}.
\]
The harmonic sum is $O(n)$. Split the $g$ sum at $Z=2^{M_0/7}$. The two contributions are $O(2^{-M_0/5}Z^{2/5}+Z^{-1})=O(2^{-M_0/7})$.

For the visible model, put $H=\lfloor2^{M_0/9}\rfloor\le X$. On each $k\le H$ apply the slice theorem with $g=1$, obtaining after union an upper bound $2^{-M_0/5+O(n/\log n)}k^{-1/5}$ for each fixed encoded base. Each valid base has conditional mass $O(2^{-n})$. Summing over at most $2^n$ encodings costs a constant. Summing $k^{-1/5}$ costs $O(H^{4/5})$. The remaining probability is at most $H^{-1}2^{O(n/\log n)}$ by Lemma~\ref{lem:joint-deficit-v2}. This gives the visible bound. The hidden conditional atom estimate is not used for a base-dependent cover.
For the dyadic restriction apply the slice bound with $g=1$ and $b=\max(0,m-j)$, then union over representatives. The bound on slice $j$ is $2^{-(M_0+\min(j,m))/5+O(n/\log n)}$. Sum over $0\le j\le n$. The geometric sum is bounded. For visible bases fix the base and use the same unit-density comparison as above. No tail truncation is needed.
\end{proof}

\begin{theorem}[Structured Walsh-support barrier]\label{thm:weighted-walsh-cover}\label{cor:dyadic-library}
In the phase model
\[
 g_{N,a}(u)=(-1)^{h(N,a)+Q_a(u)+u\cdot f_a(\bar N)},
\]
let the values of $f_a$ be covered by at most $2^t$ structured affine sets as in Theorem~\ref{thm:weighted-affine-cover}, with offset doubling budget $\rho$, and put $M_0=m-5t-2\rho\ge0$. The phase $h$ is mask-independent. $Q_a$ is an arbitrary mask-only Boolean function. All cover parameters are uniform, and in the hidden model all phases and covers are base-independent. The averaged absolute spectral correlations satisfy
\[
 \boxed{\ \beta_{\rm hid}\le2^{-M_0/8+O(n/\log n)},\qquad
 \beta_{\rm vis}\le2^{-M_0/9+O(n/\log n)}.\ }
\]
If $Q_a$ is quadratic in the mask, the hidden exponent improves to $M_0/7$, while the visible exponent remains $M_0/9$. For a quadratic $Q_a$ of polar rank $r$, the unnormalized correlation contribution of that rank stratum is at most
\[
 2^{-r/2}\min\{1,2^{-(M_0-2r)/q+O(n/\log n)}\},
 \qquad q=7\text{ (hidden)},\ q=9\text{ (visible)},
\]
where the bound with a negative numerator is interpreted as the trivial probability bound one. In particular all joint quadratic predictors have correlation at most $2^{-n/14+O(n/\log n)}$ in the hidden model and $2^{-n/18+O(n/\log n)}$ in the visible model.
For the unnormalized absolute correlation restricted to dyadic $K$, in either base model the bound is $2^{-M_0/8+O(n/\log n)}$ for arbitrary fixed mask phase and $2^{-M_0/5+O(n/\log n)}$ for quadratic mask phase. In particular joint quadratics have dyadic-sector correlation at most $2^{-n/10+O(n/\log n)}$.
\end{theorem}
\begin{proof}
By triangle inequality in the hidden case it suffices to bound the mean magnitude of the individual coefficient at the actual order. This is $|\widehat{(-1)^{Q_a}}(\bar R+f_a(\bar N))|$. Sort the mask Fourier coefficients by decreasing magnitude, with a deterministic tie rule. Parseval bounds the coefficient of index $i$ by $i^{-1/2}$. For each base let $T_j$ be the top $2^j$ frequencies. Each offset set $S_i+T_j$ obeys the projected-fiber estimate
\[
 \max_y |((S_i+T_j)+(S_i+T_j))\cap H_m^{-1}(y)|\le 2^\rho|T_j+T_j|\le 2^{\rho+2j}.
\]
Indeed, for each fixed member of $T_j+T_j$, the remaining summand is in one fiber of $S_i+S_i$. The event that the shifted order frequency lies in $T_j$ is thus a structured cover hit. Its probability is at most $2^{-(M_0-4j)/q+O(n/\log n)}$ for $4j\le M_0$. For $J=\lfloor M_0/4\rfloor$, the first frequency contributes at most $2^{-M_0/q+O(n/\log n)}$. The group $2^j<i\le2^{j+1}$, $0\le j<J$, contributes at most
\[
 2^{-M_0/q+(4/q-1/2)j+4/q+O(n/\log n)}.
\]
For $q=7$ the largest exponent occurs at the endpoint and is at most $-M_0/8+O(1)$. For $q=9$ it occurs at the first group and is at most $-M_0/9+O(1)$. The remaining coefficients have magnitude at most $2^{-J/2}$. The $O(n)$ groups and rounding are absorbed in the remainder. This also handles $J=0$.

For a quadratic mask phase of alternating polar rank $r$, the nonzero Walsh support is an affine coset $T$ of a dimension-$r$ subspace and every nonzero coefficient has magnitude $2^{-r/2}$. In particular $|T+T|=2^r$. Apply Theorem~\ref{thm:weighted-affine-cover} to $S_i+T$, with offset budget $\rho+r$, whenever $2r\le M_0$. The weighted exponent is $M_0/q+(1/2-2/q)r\ge M_0/q$. For $2r>M_0$, the coefficient bound alone is at most $2^{-M_0/4}\le2^{-M_0/q}$. If the visible mask ranks vary with $a$, apply the bound separately to the at most $n+1$ rank strata, taking an empty library at excluded bases. This costs only a polynomial factor. The special joint quadratic case has $t=\rho=0$. No restriction on computing the covers efficiently is used.
The same proof on the dyadic subprobability target uses $q=5$ by Theorem~\ref{thm:weighted-affine-cover}. The group bound gives $M_0/8$ for arbitrary phases and the quadratic support gives $M_0/5$ since $1/2-2/5>0$.
\end{proof}

\begin{corollary}[Affine and quadratic spectral exponents and asymmetric polar cover]\label{cor:improved-affine-exponents}\label{thm:global-polar-slice}\label{cor:affine-visible-closure}\label{cor:quadratic-closure}\label{thm:affine-closure}
The hidden and visible affine hit suprema, and the respective averaged absolute joint quadratic spectral correlations, are bounded by $2^{-n/14+O(n/\log n)}$ and $2^{-n/18+O(n/\log n)}$. For every fixed positive deficit $k$, the number of affine totient-slice hits $kf(\bar N)=\varphi(N)$ is at most $2^{n-n/10+O(n/\log n)}$, uniformly in $k$. In contrast, for odd prime moduli $p$, the uniform quadratic phase $u\cdot(\bar p\oplus\bar1)$ has correlation $\varphi(p-1)/(p-1)=\Omega(1/\log n)$: the encoded exponent is $p-1$ and the mass is the fraction of generators of the cyclic group of order $p-1$.

More generally, suppose a quadratic exponent map has a polar tensor decomposition with $a=s_x+s_y$ input slices and $c=s_t$ output slices as in Lemma~\ref{lem:polar-slice-cover}. Set $M_1=m-5a-2c$. For $M_1\ge0$ the order-hit upper bounds are $2^{-M_1/7+O(n/\log n)}$ (hidden) and $2^{-M_1/9+O(n/\log n)}$ (visible with uniform slice budgets). The totient agreement bound, and the dyadic order-hit bound, are both $2^{-M_1/5+O(n/\log n)}$. In particular inverse-polynomial agreement on the totient graph or inverse-polynomial order-hit probability requires
\[
 \boxed{\ 5a+2c\ge m-O(n/\log n).\ }
\]
When all quadratic curvature is confined to an output subspace of dimension $c$ (so $a=0$), the necessary dimension is at least $m/2-O(n/\log n)$, rather than the $m/5-O(n/\log n)$ threshold supplied by the unstructured cover. These conditions remain necessary on the dyadic-gcd totient subensemble.
\end{corollary}
\begin{proof}
The first claims follow from the structured-cover and Walsh-support theorems with zero cover budgets, and from the slice theorem at $g=1$ for arbitrary $k$. In the proof of Lemma~\ref{lem:polar-slice-cover}, the input subspace $U$ has codimension at most $a$, and the output subspace $E$ has dimension at most $c$. The representative affine map on each input coset covers the actual output after translation by $E$. There are at most $2^a$ representative maps, and $|E+E|=|E|\le2^c$. Thus the structured cover has parameters $t=a,\rho=c$, without enumerating $2^c$ distinct slopes. Use Theorem~\ref{thm:weighted-affine-cover} for order hits, Theorem~\ref{thm:weighted-affine-slice} at $g=k=1$ and union over the representatives for totient agreement, and Theorem~\ref{cor:dyadic-library} for the dyadic sector. Restricting a success event cannot increase its mass. The necessary inequalities follow by comparison with inverse-polynomial probability. If $M_1<0$ they already hold. In the special case of output-confined curvature, the polar tensor takes values in a $c$-dimensional output subspace and admits $c$ output slices with no input slices. No general high-curvature quadratic totient barrier follows.
\end{proof}

\begin{corollary}[Low-only output curvature and nonlinear gate outputs]\label{cor:low-only-curvature}
Write $L_m$ for the subspace supported on the lowest $m$ output coordinates, and $H$ for the projection onto the remaining coordinates. Suppose a map, of arbitrary degree, takes values in a union of $2^t$ affine translates $f_i(x)+S_i$ of linear subspaces $S_i$. Put $c_L=\max_i\dim(S_i\cap L_m)$ and $M_L=m-5t-2c_L$. When $M_L\ge0$, its totient and dyadic order agreement masses are at most $2^{-M_L/5+O(n/\log n)}$. Its unrestricted order hit probabilities are at most $2^{-M_L/7+O(n/\log n)}$ (hidden) and $2^{-M_L/9+O(n/\log n)}$ (visible). The same bounds hold for set-valued predictions, with arbitrary selection.

For a single affine representative $f(x)=Ax+v$ on the modulus cube, let $J_H$ be the quotient map from the high-output space onto its quotient by $H(S)$. On the totient slice one also has the independent upper bound $n^{O(1)}2^{-r_H}$, where
\[
 r_H=\operatorname{rank}(J_H H(A+I)).
\]
In particular inverse-polynomial agreement requires $r_H=O(\log n)$ and $\dim(S\cap L_m)\ge m/2-O(n/\log n)$. This last condition counts independent nonlinear output directions \emph{after} their high-output components are fixed. A subspace with injective high projection has no such directions, even if its dimension is linear in $n$.

For a quadratic map with a polar slice decomposition having $a$ input slices and output-factor span $S$, one may replace the budget $5a+2\dim S$ in Corollary~\ref{cor:improved-affine-exponents} by $5a+2\dim(S\cap L_m)$. More generally, consider any vector-output Boolean circuit over affine operations and arbitrary single-output nonlinear gates. If the vector of its nonlinear gate outputs is $z(x)$, the output is $Ax+v+Cz(x)$ for a fixed binary matrix $C$. Inverse-polynomial totient or order prediction requires
\[
 \boxed{\ \operatorname{rank}C-\operatorname{rank}(HC)\ge m/2-O(n/\log n).\ }
\]
In particular it requires at least $n/4-O(n/\log n)$ nonlinear gate outputs, regardless of their fan-in, depth or algebraic degree. This applies to ordinary XOR--AND circuits and their nonuniform fixed-base families. In the latter case the bound means that the maximum gate budget across bases cannot be smaller.
\end{corollary}
\begin{proof}
For a linear offset space $S$ the nonempty fibers of its difference set $S+S=S$ under $H$ all have cardinality $2^{\dim(S\cap L_m)}$. Apply the projected-fiber versions of Theorems~\ref{thm:weighted-affine-slice} and~\ref{thm:weighted-affine-cover} and Theorem~\ref{cor:dyadic-library}. The structured affine representatives for the quadratic case are supplied by Lemma~\ref{lem:polar-slice-cover}, using its common output-factor span. For the extra high-output constraint at $k=1$, $H(\overline{\varphi(N)})$ equals $H(\bar N)$ plus one of $O(n^2)$ fixed XOR offsets: the ordinary high integer changes by at most two, and the XOR masks for a decrement by one are trailing-one masks. Hence each offset imposes an affine equation on $J_H H(A+I)x$. Its solution set in the uniform cube has mass at most $2^{-r_H}$. The semiprime input density is $O(n^2)$, and the union over the high offsets costs only a polynomial. Finally, absorb all affine circuit gates into affine combinations of input bits and the outputs of the nonlinear gates, in topological order. This gives the displayed normal form, with $S=\operatorname{im} C$. Rank-nullity gives $\dim(S\cap L_m)=\operatorname{rank}C-\operatorname{rank}(HC)$. No degree assumption on $z$ is made. All statements concern this output representation, not an unrestricted time lower bound.
\end{proof}

\begin{theorem}[Exponential barrier for read-once binary formulas]\label{thm:read-once-order}
In the hidden-base balanced-semiprime experiment, let the predictor be a read-once Boolean formula in the raw $n$ modulus bits and $n$ mask bits, using arbitrary Boolean gates of fan-in at most two. Each raw bit occurs at most once. Constants are allowed. There is a uniform exponential bound
\[
 \boxed{\ \beta\le 2^{-n/945+O(n/\log n)}.\ }
\]
The formula can be nonuniform and can have arbitrary depth and arbitrary arrangements of its arithmetic and mask leaves. The raw-bit condition is essential. Arbitrary free preprocessing of the modulus is not permitted in this theorem.
\end{theorem}
\begin{proof}
Simplify constants and gates that depend on only one child. A remaining two-input gate is either XOR up to negation, or is nonaffine with four Walsh coefficients of magnitude $1/2$ in its sign representation. Let $t$ be the number of mask leaves and $M=n-t$. If $t=0$ the correlation is zero because the order is nonzero. Call a node marked if its gate is nonaffine and both child subtrees contain mask leaves. Let $b$ be the number of marked nodes. For a frequency $r$ on the used mask leaves, call a marked node active if $r$ has a nonzero part in both of its child subtrees. Write $A(r)$ for their number. For each fixed modulus, disjointness of the child mask variables and the two-input Walsh expansions give
\[
 |\widehat g_N(r)|\le2^{-A(r)}.
\]
Indeed, at an active marked node only the product of the two child signs contributes, with coefficient of magnitude $1/2$. When exactly one child has a nonzero frequency, the other contributes a mean of magnitude at most one, so the total coefficient factor is at most one. A node with zero frequency throughout its subtree has no active marked descendant. XOR multiplies the two signs, and a node with only one mask-bearing child either passes (up to sign) or annihilates its nonconstant frequencies. This proves the estimate inductively. Frequencies using any missing mask coordinate have coefficient zero.

For a subtree $T$ with at least one mask leaf let $F_T=\mathbb E_r 2^{-A_T(r)}$ for uniformly random mask frequency on its leaves. If it has $t_T$ mask leaves, then $F_T\ge(t_T+1)2^{-t_T}$ since the zero frequency and every singleton activate no marked node. At a marked node with children $L,R$, disjointness gives
\[
 F_T=F_LF_R-\tfrac12(F_L-2^{-t_L})(F_R-2^{-t_R})
 \le(7/8)F_LF_R.
\]
At unmarked binary mask-branching nodes the expectations multiply, and nodes with only one mask-bearing child leave the expectation unchanged. Thus $F_T\le(7/8)^b$ at the root. The order marginal atom bound from Lemma~\ref{lem:order-spectral-norm} yields the first of three bounds
\begin{equation}\label{eq:read-once-rates}
 \beta\le 2^{-M-\alpha b+O(n/\log n)},\qquad \alpha=\log_2(8/7).
\end{equation}

For the second bound, a nonaffine node with exactly one mask-bearing child has a pass bit determined by its arithmetic-only child: at a fixed modulus it either passes the mask-bearing child's sign up to sign, or becomes constant in the masks. Call such a node a control and its descendant set of mask leaves its control set. The arithmetic-only child subtrees of distinct controls are disjoint. A singleton-controlled leaf is a mask leaf for which some control set consists of that leaf alone. Let $U$ be the number of leaves without singleton control.

The Fourier support at a fixed modulus is contained in the union of the following at most $4^b$ candidate frequency maps $f_\theta(\bar N)$. At each marked node choose which of its two child signs to include (four choices). Propagate inclusion from the root, through both children at XOR nodes, and through the mask-bearing child at a control only when its pass bit is one. Each mask leaf frequency is then the product of the pass bits on its path, multiplied by a fixed zero or one depending on $\theta$. Absent leaves are zero. This support assertion follows by the same disjoint-variable Walsh expansions, including the constant term at each marked node. It is an inclusion, not an assertion that all candidates have nonzero coefficients.

For a leaf $i$ without singleton control, either it has no control ancestor or its nearest control ancestor has a mask set $S_i$ of size at least two. In the former case its frequency bit is fixed for each $\theta$. In the latter, for every other $j\in S_i$, if neither bit is fixed to zero by $\theta$, the implication $f_\theta(\bar N)_j=1\Rightarrow f_\theta(\bar N)_i=1$ holds: every control ancestor of $i$ is also an ancestor of $j$. If either bit is fixed to zero there are at most two possibilities for the pair instead. In either case the pair permits at most three of its four binary assignments.

Construct an undirected graph with an edge from each leaf $i$ of the latter type to every other leaf of $S_i$. Let $e$ be the size of any maximal matching of this graph, and let $k$ be the number of these latter-type leaves. An unmatched such leaf has at least one matched neighbor by maximality. The sets $S_i$ of distinct unmatched such leaves are pairwise disjoint: control sets are laminar, and if two intersect, the larger contains the other unmatched leaf, contradicting maximality. Each such $S_i$ contains a matched vertex. No edge joins two disjoint $S_i$: the nearest control set of either endpoint lying in $S_i$ is contained in $S_i$. Thus distinct unmatched leaves charge distinct matched edges, giving $k\le3e$. The remaining $U-k$ no-control leaves are fixed and cannot be endpoints of these edges. For every $\theta$ the image of $f_\theta$ therefore has cardinality at most $2^t2^{-(U-k)}(3/4)^{k/3}\le2^{t-\delta U}$, where $\delta=\tfrac13\log_2(4/3)$. Union over $\theta$ and the order marginal bound give
\[
 \beta\le 2^{-M-\delta U+2b+O(n/\log n)}.
\]

For the third bound, select one arithmetic input bit from a singleton-control child for each of the $t-U$ singleton-controlled mask leaves. These bits exist after simplification and are distinct by read-onceness. Each selected bit can influence the inclusion of only its own mask leaf, because the corresponding control set is a singleton and the arithmetic child is disjoint from all other control children. Fix the other $n-(t-U)=M+U$ modulus bits. For each $\theta$ the resulting frequency map is affine in the selected bits: each selected output coordinate is a Boolean function of at most its own one bit, and the remaining coordinates are constant. Extend each restriction by that affine formula to the full modulus cube. The Fourier support at the actual modulus is thus covered by a library of at most $2^{2b+M+U}$ affine maps. The hidden-base affine-library theorem, Theorem~\ref{thm:weighted-affine-cover}, implies
\[
 \beta\le 2^{-(m-5(2b+M+U))/7+O(n/\log n)}
\]
whenever the numerator is nonnegative.

Put $r_0=n/945$. Unless the first or second bound suffices, $b\le r_0/\alpha$ and $U\le(r_0-M+2b)/\delta$. Thus $2b+M+U\le C_*r_0$, where $C_*=2/\alpha+(1+2/\alpha)/\delta<93$ (using the displayed logarithms). Since $m=\lfloor n/2\rfloor$, $(m-5C_*r_0)/7\ge r_0-O(1)$, proving the third bound. The third estimate needs arithmetic, not just order min-entropy. For Fourier concentration of read-once de Morgan formulas see Impagliazzo--Kabanets~\cite{ImpagliazzoKabanets2016}. The present gate basis also includes XOR (see~\cite{BoyarPeraltaPochuev2000} for multiplicative complexity in this basis), for which such a concentration restriction on mask degree alone would not suffice. Historical priority of this specific arithmetic application remains unverified.
\end{proof}

\subsection{Local nonlinear rank barriers}
\noindent\textbf{Global consequence of Corollary~\ref{cor:improved-affine-exponents}.}
For $s=s(\mathcal T_f)$, the fixed-deficit bound is $\min\{1,2^{s-m/5+O(n/\log n)}\}$ by the slice-cover lemma and the structured slice theorem. For $s\le m/5$, the hidden-base order-hit bound is $2^{-(m-5s)/7+O(n/\log n)}$. In particular inverse-polynomial order prediction implies $s\ge m/5-O(n/\log n)$ and $a(\mathcal T_f)\ge(m/5-O(n/\log n))/C_{\rm sr}$.

\begin{theorem}[Extended local nonlinear rank barrier]\label{thm:extended-local-slice}\label{thm:local-polar-slice}
Let $I$ consist of $l$ of the low $m=\lfloor n/2\rfloor$ modulus bits, with $1\le l\le m$. Let $W_0$ be any subspace of the coordinate subspace supported on $I$, of dimension $d_0$ (in particular $d_0=l$ for the full coordinate subspace), and let $\pi_L$ project onto the low $m$ output bits. For a quadratic map $f:\mathbb F_2^n\to\mathbb F_2^n$, consider the local tensor
\[
 T_I(w,x,t)=t\cdot\pi_L B_f(w,x),\qquad (w,x,t)\in W_0\times\mathbb F_2^n\times\mathbb F_2^m.
\]
For any slice decomposition with $s_w,s_x,s_t$ respective slice counts and $s=s_w+s_x+s_t$, put $\delta_k=2^{-n}\#\{N\in\mathcal S_n:k f(\bar N)=\varphi(N)\}$. For $s_w\le d_0$, each fixed-deficit normalized agreement count satisfies
\[
 \delta_k\le O(n)2^{-d_0+s_w}
 +2^{-m/2+(l+b)/4+(s_x+s_t)/2+O(n/\log n)},
 \quad b=\max(0,\lceil\log_2(X/k)\rceil).
\]
Consequently for each fixed $\epsilon>0$, if $l\le(1/3-\epsilon)m$, inverse-polynomial hidden-base order prediction requires
\[
 s(T_I)\ge d_0-O(\log n).
\]
For every slice decomposition of size at most $d_0$ it further requires $s_w\ge d_0-O(\log n)$. The same conclusions apply to inverse-polynomial agreement on any fixed deficit slice (in particular the totient graph). The analytic rank satisfies $a(T_I)\ge(d_0-O(\log n))/C_{\rm sr}$. If the total slice rank is at most $d_0-\epsilon' n$ for a fixed $\epsilon'>0$ in this block range, the order-hit probability is exponentially small.
\end{theorem}
\begin{proof}
Let $W$ be the common kernel in $W_0$ of the $s_w$ direction factors, so $\dim W\ge d_0-s_w$. For fixed $w\in W$, the low-output derivative lies in an affine space of dimension at most $s_x+s_t$: each input slice contributes at most one fixed vector and the output slices lie in their factor span. On pairs with equal high output, projection to the lowest $b\le m$ bits cannot increase the number of differences. Apply~\eqref{eq:common-pair-count} with $g=1$, $h=\dim W$ and $v=s_x+s_t$. This gives the asserted fixed-slice bound.

For any decomposition of total size at most $d_0\le l$, the second exponent is at most $-m/4+3l/4+O(n/\log n)\le-3\epsilon m/4+O(n/\log n)$, uniformly in $k$. If the order-hit probability is at least $n^{-c}$, Theorem~\ref{thm:multi-totient-coupling} permits truncating $K$ at a polynomial in $n$ (depending on $c$), with omitted probability less than $n^{-c}/2$. Summing the fixed-slice bound over polynomially many $k$ and normalizing shows $d_0-s_w=O_c(\log n)$. The minimum slice rank is always at most $d_0$ by slicing in the direction variable. The totient conclusion follows directly at $k=1$. For a fixed linear deficit $s(T_I)\le d_0-\epsilon'n$, both terms are exponentially small on each fixed slice. Sum over $k\le2^{\theta n}$ for sufficiently small fixed $\theta>0$ and apply the uniform half-moment tail. If $s_w>d_0$, the first term is already a trivial bound. The analytic rank assertion uses the trilinear rank comparison. No uniformity in the choice of the subspace or decomposition is required.
\end{proof}

\paragraph{Exact remaining target.} For totient agreement one may assume that the high output is affine, with only a polynomial loss in success probability. Indeed $\lfloor\varphi(N)/X\rfloor=\lfloor N/X\rfloor-j$ for $j\in\{0,1,2\}$. The XOR difference of a nonnegative integer and its decrement by one is one of at most $h$ trailing-one masks, where $h=n-m$. For a decrement by two it is the XOR of two such masks. Pigeonhole one of at most $1+h+h^2$ offsets on the success set, and replace the high output by the high input plus this fixed XOR offset, retaining the original low-output polynomial. The new map is still quadratic and agrees on that subset. By Theorem~\ref{thm:extended-local-slice}, inverse-polynomial totient agreement for such a map would require near-maximal slice rank on every low coordinate block of size $\lfloor m/4\rfloor$. The unresolved case is thus a genuinely high-rank low-output quadratic map, not a low-rank perturbation of an affine map. High analytic rank alone controls agreement with fixed affine maps, not with the arithmetic totient graph. No implication from high analytic rank to arithmetic anti-correlation is asserted. The rank theorem used here is established literature. No general quadratic totient or cubic spectral hardness follows.

\section{Communication and computational resource bounds}
\subsection{Separated-input communication}
For nonempty prime or balanced-semiprime ensembles $\mathcal N=\mathcal P_n$ or $\mathcal S_n$ (with $\mathcal P_n$ the $n$-bit primes), set $\mathcal C(G)=\mathbb E_{N\in\mathcal N}|\langle F_N,g_N\rangle|$ for a real matrix $G=(g_N(u))$. Write $a_{\mathcal P}=\sqrt{2/|\mathcal P_n|}$ and $a_{\mathcal S}=2\sqrt{\max_{1\le r<2^n}\tau(r^2)/|\mathcal S_n|}$, where $\tau$ counts positive divisors. The corresponding $a_{\mathcal N}=2^{-n/2+O(n/\log n)}$ bounds the normalized spectral norm by Lemma~\ref{lem:order-spectral-norm}.
\begin{theorem}[Separated-input norm and communication barriers]\label{thm:order-rank1-comm}
For a nonempty $\mathcal N=\mathcal P_n$ or $\mathcal S_n$ of Lemma~\ref{lem:order-spectral-norm}, let $G=(g_N(u))$ be real. Use the quantities $\mathcal C(G),a_{\mathcal N}$ defined above. $a_{\mathcal P}=O(\sqrt n\,2^{-n/2})$. Define $\gamma_2(G)=\inf_{G=XY^\dagger}\max_N\|X_{N,\cdot}\|_2\max_u\|Y_{u,\cdot}\|_2$, over complex matrices of common finite column dimension.
\begin{enumerate}
\item For every $G$, $\mathcal C(G)\le a_{\mathcal N}\gamma_2(G)$. If $|g_N(u)|\le1$, also $\mathcal C(G)\le a_{\mathcal N}\sqrt{\operatorname{rank}G}$. In particular:
\begin{itemize}
\item A separated sum $g_N(u)=\sum_j w_j a_j(N)b_j(u)$ with $|a_j|,|b_j|\le1$ has $\gamma_2(G)\le\sum_j|w_j|=W$. A kernel $\langle\phi(N),\psi(u)\rangle$ with both vector norms at most $B$ has $\gamma_2(G)\le B^2$. Either budget must be exponential for inverse-polynomial correlation.
\item A deterministic $a$-bit encoding of $N$ with no other access to $N$ gives rank at most $2^a$ (shared randomness by convexity). Inverse-polynomial correlation requires $a\ge n-O(\log n)$ on primes and $a\ge n-O(n/\log n)$ on semiprimes.
\item A bounded real homogeneous weighted automaton of dimension $d$ reading a nonempty prefix $h(N)$ followed by $u$ has signed matrix rank at most $d+1$, even for variable prefix lengths. The same holds for width-$d$ nonhomogeneous ROBPs with common mask-reading layers and a common final readout (in particular, a common prefix length in a fixed layered program). For fixed rank-one padded QSR/PSR terms with transfer dimension $D$, Lemma~\ref{lem:rank1-mpo} gives rank at most $D^2+1$, hence correlation $O(D\sqrt n\,2^{-n/2})$ on primes and $2^{-n/2+O(n/\log n)}$ on semiprimes. Theorem~\ref{thm:order-fourier} and Shor's algorithm also supply a quantum polynomial-time predictor of correlation $\Omega(1/\log n)$ on every modulus.
\end{itemize}
\item When Alice receives $N$ and Bob $u$, and a fixed party outputs a bit with signed mean $g_N(u)$, the bound is $\mathcal C(G)\le a_{\mathcal N}2^{c/2}$ for any randomized binary protocol tree of depth $c$, including shared randomness and arbitrary rounds. A one-way $q$-qubit protocol without prior entanglement, with output at the receiving party, has the same bound with $q$ in place of $c$. An interactive $q$-qubit protocol with a fixed input-independent message schedule, arbitrary finite-dimensional prior entanglement and shared randomness satisfies $\gamma_2(G)\le2^q$, hence $\mathcal C(G)\le a_{\mathcal N}2^q$. Thus on primes correlation $\beta>0$ requires $c/2+\log_2(1/\beta)\ge n/2-O(\log n)$ or $q+\log_2(1/\beta)\ge n/2-O(\log n)$, respectively. Superdense coding transmits all $n$ bits in $\lceil n/2\rceil$ qubits.
\end{enumerate}
\end{theorem}
\begin{proof}
Let $M$ be the order-Fourier matrix for $\mathcal N$ and $S$ the diagonal sign matrix with entries $\operatorname{sgn}\langle F_N,g_N\rangle$ (take $+1$ at zero). Then $\mathcal C(G)=\operatorname{Tr}((SG)^T M)/(|\mathcal N|2^n)$. For $G=XY^\dagger$, Frobenius Cauchy--Schwarz gives
\[
 |\operatorname{Tr}((SX)^\dagger MY)|\le\|M\|_{\rm op}\|X\|_F\|Y\|_F.
\]
Bounding the Frobenius norms by the maximum row norms times the square roots of the row counts and taking the infimum gives $\mathcal C(G)\le\|M\|_{\rm op}\gamma_2(G)/\sqrt{|\mathcal N|2^n}$. For rank $r$, the sum of the singular values of $SG$ is at most $\sqrt r\|G\|_F\le\sqrt{r|\mathcal N|2^n}$ if $|g_N(u)|\le1$, giving the parallel rank bound. Lemma~\ref{lem:order-spectral-norm} and the prime number theorem bound the common coefficient by $a_{\mathcal N}$.

(1) For separated sums use row vectors $(\sqrt{|w_j|}\operatorname{sgn}(w_j)a_j(N))_j$ and $(\sqrt{|w_j|}b_j(u))_j$. Kernel vectors give the other factorization directly. An $a$-bit encoding has at most $2^a$ distinct rows. The automaton acceptance matrix factors as $p_N(u)=\ell_{h(N)}N_u v$, of rank at most $d$. In a layered ROBP the prefix yields a row at the cut, while the common mask-reading layers and readout yield a column depending only on $u$, giving the same rank bound. The signed matrix $1-2p_N(u)$ adds at most one. For native padded terms the nonempty header absorbs the first-output contraction. Lemma~\ref{lem:rank1-mpo} gives the fixed-term bound.

(2) Fix the random tape of a $c$-bit protocol. Its at most $2^c$ transcript rectangles each contribute a rank-one matrix: the indicator on the non-output party's side times the signed output restricted to the other side. The rank bound gives $a_{\mathcal N}2^{c/2}$, and averaging preserves the bound by convexity of $\mathcal C$. Without prior entanglement, for a message from Alice to Bob, $g_N(u)=\tr(\rho_N A_u)$ (the reverse direction is symmetric), with $\|\rho_N\|_F\le1$ and $\|A_u\|_F\le2^{q/2}$ for the output observable, giving $\gamma_2(G)\le2^{q/2}$.

For the interactive quantum bound (cf.~\cite{LinialShraibman2009}), fix shared randomness and purify local operations, retaining all workspace through the final measurement. Let $q_A,q_B$ be the numbers of qubits sent by the two parties, $q=q_A+q_B$, and $\ket\Phi=\sum_i\sqrt{\lambda_i}\ket{e_i,f_i}$ the initial Schmidt decomposition with $\Lambda=\operatorname{diag}(\lambda_i)$, $\tr\Lambda=1$. Resolving every message in its computational basis gives the final state $\sum_{m\in\{0,1\}^q}(A_m(N)\otimes B_m(u))\ket\Phi$. Here each local path operator is a product of blocks $V_{xy}=(\bra x\otimes I)V(\ket y\otimes I)$ of its round unitary, with incoming index $y$, outgoing index $x$ and initial local ancilla isometries. Include the final local isometry (and last received message) with empty outgoing index. For isometric blocks, $\sum_x V_{xy}^\dagger V_{xy}=I$ for fixed $y$, and $\sum_y V_{xy}V_{xy}^\dagger\preceq I$ for fixed $x$ (equality for a unitary). Summing path indices from the last round for the first identity and from the first round for the second, including the initial isometry, gives
\[
\sum_m A_m^\dagger A_m=2^{q_B}I,\qquad \sum_m A_mA_m^\dagger\preceq 2^{q_A}I,
\]
and the analogous identities for $B$ with $q_A,q_B$ interchanged. The factors $2^{q_B}$ and $2^{q_A}$ count incoming and outgoing strings, respectively.

Suppose Bob outputs using a Hermitian observable $M_o$ of operator norm at most one (the other case is symmetric). Expanding the Schmidt sum yields the inner product $g_N(u)=\langle X(N),Y(u)\rangle$, where
\begin{align*}
X_{m,m';i,j}&=\sqrt{\lambda_i}\,\overline{\bra{e_i}A_m^\dagger A_{m'}\ket{e_j}},\\
Y_{m,m';i,j}&=\sqrt{\lambda_j}\,\bra{f_i}B_m^\dagger M_o B_{m'}\ket{f_j}.
\end{align*}
Indeed the two weights multiply to $\sqrt{\lambda_i\lambda_j}$, as in the expectation of $I\otimes M_o$. For either side, let $C_m=A_m$ or $B_m$, with outgoing and incoming bit counts $a,b$. The Schmidt-basis sum restricts to its initial Schmidt support. Extending the sum over the unweighted index to a full basis only increases the squared norm. For any contraction $M_o$ on the final space,
\begin{align*}
\sum_{m,m'}\tr(\Lambda C_m^\dagger M_o^\dagger C_{m'}C_{m'}^\dagger M_o C_m)
&\le 2^a\sum_m\tr(\Lambda C_m^\dagger C_m)=2^{a+b}.
\end{align*}
For $X$ take $M_o=I$. For $Y$ interchange the path indices. Both row norms are at most $2^{q/2}$, giving $\gamma_2(G)\le2^q$. For shared randomness concatenate the factorizations weighted by square roots of the seed probabilities (or take limits).

\end{proof}

\paragraph{Scope.} The fixed threshold and weak prediction targets are factoring-equivalent (Section~\ref{sec:main-target}). The separated-input norm is not a universal PSR invariant: on primes $g_p(u)=\xi_{p-1}(u)$ is computable in polynomial time and has correlation $P_p(p-1)=\Omega(1/\log n)$, hence exponentially large $\gamma_2$. The communication, norm and threshold bounds require their stated restrictions and are not unrestricted time bounds.

\subsection{Counted-pass resource trade-offs}\label{subsec:counted-passes}
\begin{theorem}[Counted rank-two pass bounds]\label{thm:rank2-pass-comm}
Let $A,V,B$ be fixed rank-at-most-one terms with operator-transfer dimensions $D_A,D_V,D_B$ of Lemma~\ref{lem:rank1-mpo}. On a basis input $h_n(\bar N)u$, with a modulus-dependent prefix and contiguous final $n$ mask bits, consider $BV^kA$, where $k=k(n)$ is fixed by length. The same bounds hold for $B\mathrm{It}[V]A$ with an additional leading $H_k$ preserved by $A$ on every nonzero output component of each encoded input, where
\[
 \mathrm{It}[V]=\Q_1[\id,\Br[V,\id],\id\mid\mathrm{It}[V],\id].
\]
Use input-independent basis padding and fixed total register length within each ensemble. The native count header belongs to the prefix. Put $D_k=D_AD_V^kD_B$. The matrix $G$ of signed leading-bit expectations has rank at most $D_k$ in $\PSR$ and $D_k^2$ in $\QSR$, and
\[
 \mathcal C(G)\le\min(1,a_{\mathcal N}\sqrt{D_k})\quad(\PSR),\qquad
 \mathcal C(G)\le\min(1,a_{\mathcal N}D_k)\quad(\QSR).
\]
If $\mathcal C(G)\ge\beta>0$ and $D_V>1$, necessarily
\begin{align*}
 k&\ge\frac{2\log(\beta/a_{\mathcal N})-\log(D_AD_B)}{\log D_V} &&(\PSR),\\
 k&\ge\frac{\log(\beta/a_{\mathcal N})-\log(D_AD_B)}{\log D_V} &&(\QSR).
\end{align*}
For fixed $A,B,V$, inverse-polynomial correlation requires $k\log D_V\ge n-O(n/\log n)$ in $\PSR$ and $k\log D_V\ge n/2-O(n/\log n)$ in $\QSR$. For fixed-by-length counts, if $D_V=1$, such correlation is impossible at sufficiently large lengths. The same linear pass lower bound (or impossibility for $D_V=1$) holds for bounded-error inner product on two contiguous $m$-bit blocks with fixed-length separated encoding. For integer counts $0\le k(N)\le K$ independent of the mask, with the same hypotheses within each count class (including a common mask cut and register length), the rank bounds become
\[
 R_P=D_AD_B\sum_{j=0}^K D_V^j,\qquad R_Q=(D_AD_B)^2\sum_{j=0}^K D_V^{2j},
\]
and $\mathcal C(G)\le\min(1,a_{\mathcal N}\sqrt{R_P})$ or $\min(1,a_{\mathcal N}\sqrt{R_Q})$, respectively. For $D_V>1$ the preceding asymptotic pass--dimension bounds hold with $K$ in place of $k$. For $D_V=1$, inverse-polynomial correlation requires $K+1\ge 2^{n-O(n/\log n)}$, ruling out polynomially bounded counts. These bounds do not cover mask-dependent counts or unrestricted rank two.
\end{theorem}

\begin{proof}
At fixed length, allow site-dependent transfer tensors. Composition sums intermediate basis bits sitewise, multiplying dimensions as in Lemma~\ref{lem:rank1-mpo}. $\Fx_j[V]$ has dimension at most $D_V$ by inserting identity-bit tensors on the preceding sites. On a valid $H_k$ the native iterator applies $V$ on successive nested suffixes, from after the $k$-th zero to after the first zero, since its delimiter branch is identity. Thus the product agreeing with either specified computation on encoded inputs has dimension at most $D_k$, not necessarily the same full-register action as $V^k$.
Write this product as $W_{y,x}=\ell\prod_{i=1}^L M^{(i)}_{y_ix_i}v$ for register length $L$. For $\PSR$, contract the first tensor as $S^{(1)}_a=\sum_b(1-2b)M^{(1)}_{ba}$ and subsequent tensors as $S^{(i)}_a=\sum_b M^{(i)}_{ba}$, where $b\in\{0,1\}$. Then the signed expectation is $\ell\prod_i S^{(i)}_{x_i}v$. For $\QSR$ first double the tensors and boundary vectors with their complex conjugates, then contract identically to sum squared amplitudes. Cutting before the mask factors $G$ through dimension $D_k$ or $D_k^2$, respectively. No extra constant term is needed. Apply Theorem~\ref{thm:order-rank1-comm} and take logarithms for the explicit inequalities. For a fixed-by-length count, $D_V=1$ keeps dimensions bounded. For inner product the $2^m$-square sign matrix has orthogonal rows and norm $2^{m/2}$. The same rank/Frobenius inequality requires rank $\Omega(2^m)$ for constant signed agreement bias, proving the linear bound or impossibility. For row-dependent counts, partition rows by $k(N)=j$. Each block has the fixed-count rank bound, and summing ranks gives $R_P,R_Q$. For $D_V>1$ each geometric sum is at most twice its last term. For $D_V=1$ each sum is $K+1$. The native iterator has rank at most two. Externally counted products are resource descriptions, not single fixed terms.
\end{proof}

\subsection{Conditional order entropy, mixed cuts, and streaming lower bounds}\label{subsec:mixed-cut}
The separated-input communication argument of Theorem~\ref{thm:order-rank1-comm} does not directly apply when the raw modulus and mask bits are interleaved. We now establish an arithmetic-specific communication bound for mixed partitions. The proof uses the low-residue fibers of Section~\ref{subsec:binary-exponent} (Lemma~\ref{lem:quadratic-2adic-fiber}) and the uniform totient-deficit moments of Theorem~\ref{thm:multi-totient-coupling}. These are essential: a generic marginal min-entropy bound on orders would not imply the conditional estimate below.

\begin{theorem}[Smooth conditional entropy of projected low order bits]\label{thm:conditional-low-entropy}\label{thm:low-half-exponent}\label{cor:low-order-list}
Take $h\ge1$ independent balanced-semiprime experiments of width $n$. Write $x_i=N_i\bmod X$, $y_i=R_i\bmod X$, $K_i=\varphi(N_i)/R_i$, and $v_i=\nu_2(p_i-q_i)$, where $X=2^m$, $m=\lfloor n/2\rfloor$. Let $\pi_i:\mathbb F_2^m\to\mathbb F_2^{j_i}$ be any surjective linear map, let $Y=(\pi_i(\bar y_i))_{i=1}^h$ and $J=\sum_i j_i$. The public side information $C$ consists of all $x_i$, optionally all sampled bases, and arbitrary additional arithmetic advice $Z$ taking at most $2^s$ values (not depending on the masks). In the hidden-base experiment the advice is a function of the moduli, and in the visible-base experiment it may depend on the moduli and bases. Independent random seeds can be fixed and averaged.

For integer $H\ge1,T\ge0$ let $E$ be the event that all $K_i\le H$ and $v_i\le T$. Put $P_E(c,y)=\Pr(C=c,Y=y,E)$ and define the guessing mass $\mathcal G_E=\sum_c\max_y P_E(c,y)$. For absolute constants $A,B>0$, uniformly in the projections, advice, and widths for all sufficiently large $n$,
\begin{align}
 \Pr(E^c)&\le A h(H^{-1/2}+n^2 2^{-T}),\label{eq:low-entropy-tail}\\
 \mathcal G_E&\le 2^{s-J}(B n^2 H2^T)^h.\label{eq:low-entropy-guess}
\end{align}
Consequently for $0<\varepsilon<1$, in the convention where conditional smooth min-entropy is the supremum of $-\log_2\mathcal G$ over subprobability arrays $0\le Q\le P_{C,Y}$ of mass at least $1-\varepsilon$, with $\mathcal G=\sum_c\max_y Q(c,y)$,
\[
 \boxed{\ H_{\min}^{\varepsilon}(Y\mid C)\ge J-s-O(h\log_2(nh/\varepsilon)).\ }
\]
For $h=1,j_1=m,s=0$ this gives $m-O(\log n)$ at inverse-polynomial smoothing error, even with a public base. Neither unsmoothed uniformity nor independence from the full modulus follows.

In this experiment, let a predictor receive the public context $C$ and output a list of at most $L$ possible values of $Y$. If the list contains $Y$ with probability $\eta>0$, then
\[
 \boxed{\ s+\log_2 L\ge J-O(h\log_2(nh/\eta)).\ }
\]
For one modulus, knowing all its low bits, and optionally the base, still requires $m-O(\log n)$ additional bits of advice to recover the low order bits with inverse-polynomial success and a polynomial-size list. In particular, a bounded-depth adaptive bit-query tree on the high modulus bits (with the low bits and base, if supplied, already available) must have depth $m-O(\log n)$ for this task. Computation at the leaves is unrestricted.

Let $f:\mathcal S_n\to\{0,\ldots,2^n-1\}$ be an arbitrary exponent map. Suppose for each fixed low-half modulus residue $x$ the set of possible low-half output residues
\[
 B_x=\{f(N)\bmod X:N\in\mathcal S_n,\ N\equiv x\pmod X\}
\]
has cardinality at most $2^b$, for $0\le b\le m$. Then
\[
 \mathbb E_N P_N(f(N))=\Pr(R=f(N))
 \le 2^{-(m-b)/2+O(n/\log n)}.
\]
The constants are independent of $f$ and $b$. The same holds for independent mixtures of maps with this bound. In particular low output depending only on low input gives correlation $2^{-n/4+O(n/\log n)}$ in the parity predictor. Maps preserving congruences modulo powers of two and maps with $b$ bits of high-half lookahead are included. The prime contrast is given in Corollary~\ref{cor:improved-affine-exponents}.
\end{theorem}
\begin{proof}
The half-moment bound of Theorem~\ref{thm:multi-totient-coupling} gives $\Pr(K_i>H)=O(H^{-1/2})$. For each prime $p$ in the interval, the number of other integers $q$ in the interval satisfying $2^{T+1}\mid p-q$ is at most $O(X/2^{T+1})$ (and zero if the modulus exceeds the interval length). The elementary progression count divided by the number of balanced distinct prime pairs gives $\Pr(v_i>T)=O(n^2 2^{-T})$. The union bound proves~\eqref{eq:low-entropy-tail}.

First consider one experiment and ignore the advice. Fix $x=N\bmod X$ and $z=\pi(\bar y)$, where $y=R\bmod X$. There are exactly $2^{m-j}$ candidate residues $y$. For each of the at most $H$ possible positive deficits $K$ we have
\[
 pq\equiv x\pmod X,\qquad p+q\equiv x-Ky+1\pmod X.
\]
Lemma~\ref{lem:quadratic-2adic-fiber} bounds the number of ordered prime pairs with these residues and $\nu_2(p-q)\le T$ by $8\cdot 2^T$. Every such pair and deficit specifies at most one actual order. Its conditional probability is at most one. The number of moduli is $\Theta(X^2/n^2)$, so
\[
 \Pr(x,z,E)\le B n^2 H 2^T\,2^{-m-j}.
\]
Summing the maximum over $z$ for each $x$ gives $B n^2 H2^T 2^{-j}$. With a public base, each joint modulus--unit atom has mass at most $C2^{-n}/|\mathcal S_n|$ since $\varphi(N)\asymp2^n$. Sum the same maxima over $x$ and the $2^n$ base words. Independence of the base and modulus is unnecessary.

Before adding $Z$, independence makes the guessing masses multiply (maxima of products factor). Adding $Z$ costs at most $2^s$, since each refined atom is bounded by the original atom. This proves~\eqref{eq:low-entropy-guess}, even if the advice is computed jointly from all arithmetic inputs. Choose $H=\lceil(2Ah/\varepsilon)^2\rceil$ and $T=\max(0,\lceil\log_2(2Ahn^2/\varepsilon)\rceil)$ to obtain the stated smooth bound. All claims use a fixed number of prime factors (two per experiment). The number of independent experiments need not be fixed.

Fix the independent seed. On $E$ each list succeeds with mass at most $L\mathcal G_E$. Off $E$ use the exceptional mass. Choose the smoothing error $\eta/2$ and rearrange. An adaptive query tree of depth at most $s$ has at most $2^s$ leaves for each public low residue and base. Use its leaf index as the advice, with the same alphabet for every public context. The estimate is uniform over independent seeds, so a randomized bounded-budget algorithm satisfies it as well.

For the low-half image bound, use the same single-instance incidence count with the joint cutoff $K2^{\nu_2(p-q)}\le H$. At each $K\le H$ and each of at most $X2^b$ allowed residue pairs $(x,y)$ the quadratic fiber is at most $8H/K$. Summation and prime-count normalization give $O(n^2(1+\ln H))H2^{b-m}$. The joint-moment bound of Lemma~\ref{lem:joint-deficit-v2} costs at most $H^{-1}2^{O(n/\log n)}$ on the complement. Choose $H=2^{(m-b)/2}$. Independent mixtures follow by averaging and the parity assertion by Fourier orthogonality. 
\end{proof}

\begin{theorem}[Mixed-cut spectral communication and independent-instance direct product]\label{thm:mixed-cut-comm}
Use the experiment above and choose arbitrary subsets of $j_i$ low mask coordinates in the $i$th instance, with $J=\sum_i j_i$. More generally, choose a $j_i$-dimensional direction subspace of the low mask block and a fixed complementary subspace. Express the uniform low mask in these coordinates. The target is the product of the $h$ order parity signs on the full masks, averaged over the orders in the hidden-base model. Bob receives these $J$ private mask coordinates and the public context $C$ of Theorem~\ref{thm:conditional-low-entropy}. Alice receives all arithmetic inputs. One party, designated in advance, outputs a bit (its local output is not charged as communication). All remaining mask coordinates may be public. The parties may compute arbitrary functions locally, with independent public randomness. Let $\beta$ be the average absolute full-mask correlation, with the absolute value taken for each arithmetic input (before averaging over the moduli and, when visible, the bases). For a standard bit protocol using at most $c$ bits of interactive communication, or a fixed-schedule protocol using at most $q$ qubits with input-independent prior entanglement of arbitrary finite dimension, one has for $H\ge1,T\ge0$
\begin{align}
 \beta&\le Ah(H^{-1/2}+n^2 2^{-T})
 +2^{(s+c-J)/2}(B n^2H2^T)^{h/2},\label{eq:mixed-cut-quant}\\
 \beta&\le Ah(H^{-1/2}+n^2 2^{-T})
 +2^{(s+2q-J)/2}(B n^2H2^T)^{h/2}\notag
\end{align}
respectively. Consequently, for positive correlation,
\[
 \boxed{\ c+s\ge J-O(h\log_2(nh/\beta)),\qquad
 2q+s\ge J-O(h\log_2(nh/\beta)).\ }
\]
For one instance, for every fixed $0<\theta<1/4$, a joint deficit cutoff gives
\begin{equation}\label{eq:mixed-cut-single}
 \beta\le\min\{1,C_\theta(n^2 2^{-(J-s-c)})^\theta\},
\end{equation}
with $c$ replaced by $2q$ for entanglement-assisted quantum communication. In addition,
\begin{equation}\label{eq:mixed-cut-single-large}
 \beta\le\min\{1,2^{-(J-s-c)/3+O(n/\log n)}\},
\end{equation}
again replacing $c$ by $2q$ in the quantum case. The remainder is uniform in the communication and advice budgets. For polynomially many independent instances and inverse-polynomial correlation, the loss per instance is only $O(\log n)$, not $O(n/\log n)$. The theorem does not assert the same direct product when the modulus is reused. In the single-instance public-context model with Bob as output party, all low mask bits private and no additional advice, sending the high modulus block suffices for unrestricted local computation of the relevant visible order or the hidden-base Carmichael parity. Thus the necessary communication scale is attained in this public-context model (using superdense coding if prior entanglement is free). No efficient local arithmetic algorithm is assumed.
\end{theorem}
\begin{proof}
Fix the independent random seed and the public values of all unselected mask coordinates. Their parity contribution for any realized order has magnitude one. For a general low-mask direction subspace the private mask is expressed in a basis of that subspace. Its order frequency is the surjective transpose projection $\pi_i$ of the low order bits, as in Theorem~\ref{thm:conditional-low-entropy}. Taking the triangle inequality over the orders and unselected mask bits bounds the full-mask correlation by the average absolute Fourier coefficient at the selected order coordinates $Y$. This inequality remains valid with the indicator of the good event $E$ inserted. The bad event costs at most $\Pr(E^c)$.

For a fixed public context $C=c_0$ and fixed unselected mask bits, form the sign matrix $g$ with arithmetic rows and columns indexed by the selected mask $u'\in\mathbb F_2^J$. Its entries are signed means in $[-1,1]$. In the deterministic bit protocol every transcript rectangle contributes a rank-one matrix (also if the last output is a local function of the receiving party), hence its rank is at most $2^c$. Let $V$ be its row span in the real Hilbert space with uniform counting measure on masks. For each row $g_a$, by Cauchy--Schwarz and $\|g_a\|_2\le1$,
\[
 |\widehat g_a(y)|\le\|\operatorname{proj}_V\chi_y\|_2,
 \qquad \sum_y\|\operatorname{proj}_V\chi_y\|_2^2=\dim V.
\]
Define $p_*(c_0)=\max_y\Pr(Y=y,E\mid C=c_0)$ for nonempty contexts. Averaging over arithmetic rows and realized orders with $E$ inserted and applying Cauchy--Schwarz gives at most $\sqrt{2^c p_*(c_0)}$. Taking expectation over contexts and using concavity of the square root gives $2^{c/2}\sqrt{\mathcal G_E}$.

For quantum communication use the factorization $g_a(u')=\langle A_a,B_{u'}\rangle$ with maximum row-norm product at most $2^q$ (Theorem~\ref{thm:order-rank1-comm}, whose communication factorization applies to any input sets). Vector-valued Parseval gives $\sum_y\|\widehat B(y)\|_2^2\le\max_{u'}\|B_{u'}\|_2^2$. The good-event mean absolute coefficient is therefore at most $2^q\sqrt{p_*(c_0)}$, by Cauchy--Schwarz. No uniform arithmetic-row law is needed. Average over contexts, independent unselected masks and seeds. Insert~\eqref{eq:low-entropy-tail}--\eqref{eq:low-entropy-guess}.

Choose $H=\lceil(4Ah/\beta)^2\rceil$ and $T=\max(0,\lceil\log_2(4Ahn^2/\beta)\rceil)$, giving a bad-event cost at most $\beta/2$. Rearranging yields $c+s\ge J-h\log_2(Cn^4h^3\beta^{-3})-2\log_2(2/\beta)$, with $2q$ in the quantum case. This proves the direct product. For $h=1$ write $v=\nu_2(p-q)$. Uniformly for $0<a<1$ fixed, $\mathbb E 2^{av}=O_a(1)$: for $2^t\le\sqrt X$, Brun--Titchmarsh for each fixed odd $p$ bounds $\Pr(v\ge t)$ by $O(2^{-t})$. Above $\sqrt X$, counting other integers in the progression gives $O(n2^{-t})$. Summing the weighted tails gives the claim, since $nX^{-(1-a)/2}$ is bounded. Theorem~\ref{thm:multi-totient-coupling} and Cauchy--Schwarz give $\mathbb E(K2^v)^{2\theta}=O_\theta(1)$, since $4\theta<1$. Independence is not needed. On $E_H=\{K2^v\le H\}$ the incidence proof of Theorem~\ref{thm:conditional-low-entropy} bounds each fixed-$K$ fiber by $8H/K$. Summing over $K\le H$ gives
\[
 \Pr(E_H^c)\le C_\theta H^{-2\theta},\qquad
 \mathcal G_{E_H}\le C n^2H(1+\ln H)2^{s-J}.
\]
The same atom count includes public bases and advice. Put $u=n^2 2^{c+s-J}$. For $u\ge1$ the bound is trivial (take $C_\theta\ge1$). Otherwise choose $H=\lceil u^{-1/2}\rceil$. The bad mass is $O_\theta(u^\theta)$, and the rank/Parseval bound on the good mass is $O(u^{1/4}\sqrt{1+\ln(1/u)})=O_\theta(u^\theta)$. This proves~\eqref{eq:mixed-cut-single}. Alternatively, Lemma~\ref{lem:joint-deficit-v2} gives $\mathbb E[K2^v]\le M_n=2^{O(n/\log n)}$, with $M_n\ge1$. The same good-event bound and Markov's inequality give $\beta\le M_n/H+C\sqrt{uH(1+\ln H)}$. For $u<1$ take $H=\lceil(M_n^2/u)^{1/3}\rceil$. Then both terms are $O(M_n^{1/3}u^{1/3}\sqrt{1+\ln H})$. Since $J\le m$ and $s,c\ge0$, $\ln H=O(n)$. This proves~\eqref{eq:mixed-cut-single-large}, which is trivial for $u\ge1$ after absorbing $O(\log n)$ into the remainder. Replace $c$ by $2q$ throughout for quantum communication.
\end{proof}

\begin{corollary}[Arbitrary raw-input partitions and interleaved physical work]\label{cor:mixed-layout-work}
Take $n=2m$. For odd widths the extra leading modulus and order bits are zero, so the extra mask coordinate is irrelevant to the target. Partition the raw modulus and mask bits into two parties in any manner. For one party let $\ell$ count low mask bits and $k$ count high modulus bits it holds. Even when the entire base is public, achieving positive correlation $\beta$ requires
\[
 c\ge |\ell-k|-O(\log_2(n/\beta)),\qquad
 2q\ge |\ell-k|-O(\log_2(n/\beta))
\]
for stochastic and entanglement-assisted quantum protocols, respectively. For a fixed linear wire order, let $\Delta_i$ be the difference of these counts in the prefix at cut $i$. Any fixed-schedule two-wire stochastic or unitary circuit with a specified one-bit output and no input-dependent initial ancillary data has total wire-distance work at least
\[
 \frac{1}{b}\sum_i\bigl(|\Delta_i|-C\log_2(n/\beta)\bigr)_+,
 \qquad b=2\text{ (stochastic)},\quad b=4\text{ (unitary)}.
\]
The same lower bound applies to nearest-neighbor two-wire gate counts. Input-independent prior entanglement is allowed on the unitary side. In particular, when the raw input pairs $(N_i,u_i)$ are arranged from low to high significance (or in reverse order), with input-independently initialized work wires, inverse-polynomial spectral correlation needs $\Omega(n^2)$ nearest-neighbor gates in both models. The lower bound does not assume a separated modulus--mask layout, nor a bounded construction rank. Furthermore, with probability $1-O(1/\log n)$ over a uniform random order of the raw bits or matched pairs, every such circuit achieving a prescribed inverse-polynomial correlation on that order needs $\Omega(n^{3/2}/\log n)$ wire-distance work. In contrast, on adjacent significance-paired wires with a moving work bit, prime-modulus prediction admits $O(n)$ local gates with correlation $\Omega(1/\log n)$.
\end{corollary}
\begin{proof}
Choose the party having nonnegative excess of low mask coordinates over high modulus coordinates. The other party has the opposite excess since both totals equal $m$. Make all low modulus bits and all mask bits except this party's selected low mask bits public, and give Alice (the opposite party) the entire modulus. Give Bob only the public values and the $\ell$ selected mask bits. His original high modulus input bits are included in public arithmetic advice of length $s=k$. His original local data are thus available. The mixed-cut protocol bound of Theorem~\ref{thm:mixed-cut-comm} applies with $J=\ell$. This only strengthens the original protocol, so it yields the stated necessary inequalities. The public base is already covered by the theorem.

At physical cut $i$, all noncrossing operations can be performed locally. Simulate each two-wire crossing by transmitting one wire to the other party, performing the operation there, and transmitting it back, at cost at most two bits or two qubits. Local output is allowed. Thus if $C_i$ gates cross cut $i$, then $b C_i\ge|\Delta_i|-C\log_2(n/\beta)$. Summing uses the fact that a two-wire gate crosses exactly its wire distance in adjacent cuts. In a significance-paired layout, choose the cuts after each complete pair, excluding the endpoints. The successive excesses have absolute values $1,2,\ldots,m,\ldots,2,1$. Their sum is $m^2$. Additional gaps do not weaken these selected-cut estimates. Inverse-polynomial correlation loses only $O(n\log n)$ in their sum. This is a quadratic lower bound for physical work, not a lower bound for abstract nonlocal gates.

For the random-layout assertion, delete neutral positions (neither a low mask bit nor a high modulus bit) from a random raw-bit order. The retained signs form a uniformly random permutation of $m$ plus ones and $m$ minus ones, just as for random paired order. Write $D_t$ for their bridge at time $t$. Put $L=2m=2\lfloor n/2\rfloor$. For $L/4\le t\le 3L/4$, uniformly in $d$, the binomial maximum-atom bound for an unconditioned symmetric walk gives
\[
 \Pr(D_t=d)\le \frac{C/\sqrt t\, C/\sqrt{L-t}}{c/\sqrt L}=O(n^{-1/2}),
\]
where the denominator bounds the return probability from below at the even time $L$. With $b_0=\lfloor\sqrt n/\log n\rfloor$, the expected number of these central cuts having $|D_t|\le b_0$ is $O(n/\log n)$. Markov's inequality shows that, except with probability $O(1/\log n)$, at least $n/5$ of the central cuts have $|D_t|>b_0$. Each corresponds to a distinct physical cut. For any fixed inverse-polynomial correlation threshold the communication loss is $O(\log n)=o(b_0)$. Summing over these cuts proves the random-layout bound, simultaneously for all circuits on each such layout. The bound is conditional on attaining the prescribed correlation.

For a prime $p$ use $r=p-1$, whose binary encoding on odd prime inputs is obtained by clearing the lowest bit. Compute the parity $u\cdot\overline{p-1}$ by a moving one-bit accumulator on the paired wires. Each pair uses only a constant number of local gates, including the constant-size reversible three-wire update and swaps if a unitary realization is required. The construction uses no arithmetic preprocessing of the prime. The conditional mass of $p-1$ is $\varphi(p-1)/(p-1)=\Omega(1/\log n)$ by Lemma~\ref{thm:order-entropy}. This gives the claimed prime-ensemble prediction bound.
\end{proof}

\begin{theorem}[Ordered streaming and randomized-order branching-program barriers]\label{thm:paired-streaming}
Take even $n$ and a read-only stream of the raw modulus and mask bits, each once in some fixed order, or a stream of their $n$ matched pairs in a fixed pair order. A nonuniform predictor may make $p$ full scans in that same order or its reverse, with at most $S$ bits of retained state (respectively $S$ qubits), and arbitrary local computation. The scan directions are fixed independently of the inputs (possibly by a public seed). Every writable register that can retain input-dependent information between input positions or scans counts toward $S$, including ancillary registers. No additional such storage is permitted. Public randomness is allowed. The communication simulation may use input-independent prior entanglement, but this does not supply uncharged writable streaming memory. Let $D_{\max}$ be the maximum absolute prefix excess of low mask bits over high modulus bits, counting whole pairs in the pair model. In the hidden-base model, for each fixed $0<\theta<1/4$,
\begin{align}
 \beta_{\mathrm{stoch}}&\le\min\{1,C_\theta(n^2 2^{-(D_{\max}-2pS)})^\theta\},\label{eq:stream-layout}\\
 \beta_{\mathrm{unitary}}&\le\min\{1,C_\theta(n^2 2^{-(D_{\max}-4pS)})^\theta\}.\notag
\end{align}
Both correlations also satisfy $\beta\le\min\{1,2^{-\Delta/3+O(n/\log n)}\}$, where $\Delta=D_{\max}-2pS$ for the stochastic model and $\Delta=D_{\max}-4pS$ for the unitary model. A single forward scan can replace $2pS$ by $S$ and $4pS$ by $2S$. In a significance-paired order inverse-polynomial correlation requires $pS=\Omega(n)$. Consequently a one-pass layered ordered branching program requires width $2^{\Omega(n)}$, and a full-scan streaming machine with at least $\Theta(pn)$ input-read steps satisfies the time--space tradeoff $TS=\Omega(n^2)$ (here $T$ denotes its step count, not the cutoff of Theorem~\ref{thm:conditional-low-entropy}).

Now choose the raw-bit order, or the matched-pair order, uniformly at random independently of the inputs and allow the predictor to know and depend arbitrarily on that order. With fixed per-order budgets $p,S$ and $\bar\beta$ denoting mean correlation over orders, for any integer $b\ge0$,
\[
 \bar\beta\le C_1\sqrt n\exp[-c_1 n/(b+1)^2]
       + C_\theta(n^2 2^{-(b-2pS)})^\theta,
\]
with $4pS$ replacing $2pS$ on the unitary side and absolute positive constants $C_1,c_1$ (with $C_\theta$ depending only on $\theta$). Hence polylogarithmic pass--space product gives $\bar\beta\le 2^{-\Omega(n^{1/3})}$. For every fixed $d>0$, $\bar\beta\ge n^{-d}$ requires
\[
 \boxed{\ pS=\Omega_d(\sqrt{n/\log n}).\ }
\]
In particular polynomial-size one-pass randomized ordered branching programs with a uniformly random input order cannot achieve inverse-polynomial mean correlation. For primes the single-pass matched-pair predictor uses constant mutable state for every pair order with publicly supplied positions. These results do not assert hardness for every adversarial order. Orders alternating the two counted types can have bounded prefix excess.
\end{theorem}
\begin{proof}
Across any prefix cut simulate the scans by exchanging only the retained state. There are at most $2p$ transfers, including returns between passes, or exactly one for a single forward scan. The simulation permits arbitrary local computation, and~\eqref{eq:mixed-cut-single}--\eqref{eq:mixed-cut-single-large} with the excess on the appropriate side give both bounds. The sorted paired order has $D_{\max}=m$. For layered branching programs width $W$, the state can be encoded in $\lceil\log_2 W\rceil$ bits (padding skipped positions if necessary adds at most the number of original nodes plus a terminal state to the width). The full-scan time assertion follows because each scan reads $\Theta(n)$ input items.

For a uniformly random raw-bit order, delete positions that are neither low mask bits nor high modulus bits. Their deletion does not change the maximum absolute excess. The remaining $2m$ signs are a uniform permutation of $m$ plus ones and $m$ minus ones. The same holds without deletion for the matched-pair order. Their partial sums are a simple symmetric random walk conditioned to return to zero at time $2m$. For the unconditioned walk, confinement to $[-b,b]$ implies that each disjoint block of length $L=\lceil16(b+1)^2\rceil$ has net increment of absolute value at most $2b$. For the sum $Z_L$ of independent symmetric signs, $\mathbb E Z_L^2=L$ and $\mathbb E Z_L^4=3L^2-2L$. The Paley--Zygmund inequality gives $\Pr(Z_L^2\ge L/2)\ge1/12$, and $L/2>4b^2$. Independence of complete blocks bounds the unconditioned confinement probability by $(11/12)^{\lfloor 2m/L\rfloor}$. Conditioning on return to zero costs a factor $O(\sqrt m)$ by the central binomial coefficient. Thus $\Pr(D_{\max}\le b)\le C_1\sqrt n\exp[-c_1 n/(b+1)^2]$, adjusting constants for incomplete blocks.

Bound the correlation by one on the confinement event and use~\eqref{eq:stream-layout} elsewhere. Taking $b=\lfloor n^{1/3}\rfloor$ proves the polylogarithmic-budget assertion. For the inverse-polynomial assertion choose $b=\lfloor a_d\sqrt{n/\log n}\rfloor$ with sufficiently small fixed $a_d>0$ so the confinement term is $o(n^{-d})$. If $4pS\le b/2$, even the weaker unitary estimate has second term $o(n^{-d})$. This is a contradiction, giving the claimed lower bound in either model. A single-pass prime predictor just XORs the products of each received pair into its accumulator, except for the public lowest position, as in Corollary~\ref{cor:mixed-layout-work}.\end{proof}

\paragraph{Scope and prior work.} Communication reductions to VLSI and ordered branching-program lower bounds are established, including the integer-multiplication results of Bryant~\cite{Bryant1991VLSI}, Ponzio~\cite{Ponzio1998ROBP}, and Ablayev--Karpinski~\cite{AblayevKarpinski1998ROBP}. We do not claim those general methods as new. The present arithmetic step is the smooth conditional entropy estimate for projected low order bits and its use for weak order-Fourier prediction under mixed partitions. Neither all-orders branching-program hardness nor an unrestricted time--space or circuit-size lower bound follows. In particular, the random-order assertion is about an order drawn independently of the arithmetic input and fixed before processing, not a data-adaptive choice of the next query.

The prime ensemble admits a quadratic predictor of correlation $\Omega(1/\log n)$ (Corollary~\ref{cor:improved-affine-exponents}), contrasting with the exponential bound on semiprimes. Both estimates concern the stated representation families.

\section{Higher-degree prediction and the dyadic frontier}\label{sec:main-cubic}
Viola--Wigderson~\cite{ViolaWigderson2008} prove scalar odd-modulus correlation and direct-product bounds. Here remainder-preserving cubes bound simultaneous binary quotient agreement with globally coupled coordinates and explicit degree and divisor dependence. The local polynomial-zero estimate and division lemma are proved below. The cubic transfer uses the analytic-rank and slice-rank tools of Section~\ref{subsec:polar-tensor}. The exponent-map collision problem remains arithmetic. High tensor rank alone does not imply anti-correlation with a modulus-dependent target.

\subsection{Odd-division obstruction}\label{subsec:fixed-degree-division}
The following construction embeds higher-dimensional affine cubes in the remainder fibers. It rules out every fixed polynomial degree on the non-dyadic part of the order law, without imposing a rank condition on the exponent map.

\begin{lemma}[Disjoint leading monomials give a sharp simultaneous zero bound]\label{lem:disjoint-leading-monomials}
Let $G$ disjoint blocks of Boolean variables have size $r$, and allow any additional Boolean variables. Suppose $G$ binary multilinear polynomials $E_i$ have the form $E_i=\prod_{j\in B_i}x_j+P_i(x)$ with $\deg P_i<r$. For uniform input on the full cube,
\[
 \Pr(E_1=\cdots=E_G=0)\le(1-2^{-r})^G.
\]
Equality is possible for $P_i=0$. The bound allows every $P_i$ to couple all blocks and auxiliary variables.
\end{lemma}
\begin{proof}
On the common zero set replace each square-free monomial containing $B_i$ by its remaining factor times $P_i(x)$, reducing repeated variables via $x_j^2=x_j$. Every resulting monomial has strictly smaller degree. By induction all polynomial functions restricted to the zero set are spanned by square-free monomials containing none of the $B_i$. If there are $v$ variables, there are exactly $2^{v-rG}(2^r-1)^G$ such monomials. Every function on the zero set is the restriction of a polynomial on the full Boolean cube (use the point indicators $\prod_{x_j=1}X_j\prod_{x_j=0}(1+X_j)$). Its function-space dimension is the cardinality of the zero set, hence at most this spanning count. Dividing by $2^v$ proves the claim. The zero lower-degree terms give equality by independence. This is the elementary Boolean footprint argument in the special disjoint-monomial case. See the general finite-grid common-zero bounds in~\cite{GeilMartinezPenas2017}.
\end{proof}

\begin{lemma}[Uniform fixed-degree disagreement for odd division]\label{lem:odd-division-degree}
Fix an integer $d\ge1$, put $r=d+1$, and let $k\ge3$ be odd. For some constant $c_d>0$ depending only on $d$, for a uniform $w$-bit input $x$ and any vector of binary polynomials $F$ of degree at most $d$,
\[
 \Pr\{F(\bar x)=\overline{\lfloor x/k\rfloor}\}
 \le (1-c_d)^{\lfloor w/L\rfloor},\qquad L=O_d(1+\log_2 k).
\]
The proof gives $c_d=2^{-(d+1)}/16$ and $L\le C(d+1)(1+\log_2 k+\log_2(d+1))$ for an absolute constant $C$, uniformly even when $d,k$ vary. No uniformity or locality of $F$ is assumed.
\end{lemma}
\begin{proof}
\emph{A multiplier bit with a high derivative.} Choose $s\ge2$ with $s=O(1+\log k)$ such that the inverse $c$ of $k$ modulo $M=2^{s+1}$ satisfies $M/4\le c\le3M/4$. Such an $s$ exists: if no adjacent bits in positions $s,s-1$ differ for $2\le s\le\lceil\log_2(k+2)\rceil$, the bits above bit zero in the inverse are all equal, so the inverse modulo the largest power of two is $1$ or $-1$. This would give $k\equiv\pm1$ modulo a power of two exceeding $k+1$, impossible. Extend $c$ to the inverse modulo $2^{s+r+1}$, using its canonical nonnegative representative. Its residue modulo $M$ still has the stated property.
For any offset $b$, the bit of index $s$ of $c x_0+b$ takes each value on at least $1/8$ of the integers $0\le x_0<2^s$. Indeed in the cyclic group modulo $M$, write $S=c[0,M/2)+b$ and let $J$ be either half interval. Then $|S\mathbin\triangle(S+c)|=2$ and $|J\mathbin\triangle(J+c)|=2\min(c\bmod M,M-c\bmod M)\ge M/2$. The triangle inequality yields $|S\mathbin\triangle J|\ge M/4-1$. Since $|S|=|J|=M/2$, the fraction of $S$ outside either $J$ is at least $1/4-1/M\ge1/8$.

For $y$ ranging over $[0,2^r)$, consider the bit of index $s+r$ of $c(x_0+2^s y)+b$. Its XOR sum over all $y$ equals
\[
 \sum_{y=0}^{2^r-1}\left\lfloor\frac{cy+a}{2^r}\right\rfloor\bmod2
 =\left(\frac{c-1}{2}+a\right)\bmod2,
 \qquad a=\left\lfloor\frac{cx_0+b}{2^s}\right\rfloor.
\]
The equality follows because the residues of $cy+a$ modulo $2^r$ are a permutation of $0,\ldots,2^r-1$. Thus for each fixed $b$, at least $1/8$ of the low baselines $x_0$ give a bit function of degree exactly $r$ on the $r$ free consecutive bits of $y$. A fixed bit at index $s+r$ changes this bit function by a constant only and does not change its top coefficient.

\emph{Remainder-preserving cube partition.} Let $w_0=\lceil\log_2(4rk)\rceil$, and use blocks of length $L=s+r+1+(r+1)w_0$. A block has a low $s$-bit baseline $x_0$, then the $r$ free bits $y_i$ at positions $s+i$ ($0\le i<r$), then one fixed bit at position $s+r$, then $r$ disjoint correction windows of width $w_0$ starting at positions $h_i=s+r+1+iw_0$, and finally a buffer of width $w_0$. For each $i$, choose a matching between window values when $y_i=0$ and when $y_i=1$ so that matched values $a_i^0,a_i^1$ satisfy
\[
 (a_i^1-a_i^0)2^{h_i}\equiv-2^{s+i}\pmod k.
\]
This is possible by matching each residue class on the zero side to the specified translated residue class on the one side. Each residue class in a width-$w_0$ window has either $\lfloor2^{w_0}/k\rfloor$ or $\lceil2^{w_0}/k\rceil$ elements. Thus at least a fraction $1-k/2^{w_0}$ of the pairs of a bit and window value are matched. On the event that every coordinate is matched (probability at least $1-rk/2^{w_0}\ge3/4$), the labels consisting of the $r$ matched pairs, baseline, fixed bit and buffer define an affine $r$-cube in binary input space. Its $r$ independent directions toggle disjoint coordinate sets, each containing its designated low free bit. Every vertex has the same residue modulo $k$. Label unmatched block inputs individually as singletons. Conditional on a cube label the free bits are independent uniform bits.

Let $u$ be the incoming remainder. The outgoing remainder $v=(u2^L+x)\bmod k$ is fixed by each label, and the local quotient $z=(u2^L+x-v)/k$ satisfies
\[
 z\equiv c(x-v)\pmod{2^{s+r+1}}.
\]
For a matched label, the high windows do not enter the selected quotient bit $s+r$ except through $v$, already fixed. Conditional on the matched pair labels, the fixed bit, and any given baseline, the independent uniform buffer makes the distribution of $v$ pointwise at least $(1-k/2^{w_0})/k$. This uses the invertibility of its positional power of two modulo $k$. The baseline is uniform and independent of those labels. By the previous multiplier calculation (with offset $b=-cv$), for each fixed $v$ at least a fraction $1/8$ of baselines gives the selected bit degree $r$. Consequently for each incoming remainder the probability of a matched cube with a degree-$r$ selected quotient bit is at least $(3/4)(1-k/2^{w_0})/8\ge1/16$. Call such a cube good. Goodness depends only on the label and the incoming remainder, not on its free bits.

\emph{Amplification even with globally coupled polynomial predictions.} Partition the entire input into $J=\lfloor w/L\rfloor$ full blocks and a possible leading partial block. Condition on the latter and all block labels. The free variables are uniform and independent on the product of the labeled cubes. Each remainder in base-$2^L$ long division is now determined by the preceding labels. A degree-$d$ polynomial in the original input bits restricts to one of degree at most $d$ in these free variables, since the cube embeddings are affine.
For each good block the selected quotient bit has its unique degree-$r$ monomial equal to the product of the $r$ variables of that block. Subtracting the predictor bit leaves the same degree-$r$ monomial and only lower-degree terms, even if the predictor depends on variables in all blocks. Lemma~\ref{lem:disjoint-leading-monomials} therefore bounds simultaneous agreement on the $G$ good blocks by $(1-2^{-r})^G$. This avoids a Gowers-norm loss and is sharp for arbitrary lower-degree corrections on a product of good cubes.

Before conditioning, each next block has probability at least $1/16$ to be good conditional on all preceding labels, since its incoming remainder is already fixed and its input uniform. Iterating conditional expectation with $t=1-2^{-r}$ gives $\mathbb E t^G\le(1-2^{-r}/16)^J$. Agreement with the full quotient implies the selected agreements. This proves the lemma with the explicit constant $c_d=2^{-(d+1)}/16$.
\end{proof}

\begin{theorem}[Non-dyadic obstruction for growing binary polynomial degree]\label{thm:odd-deficit-growing-degree}\label{thm:odd-deficit-affine}\label{thm:odd-deficit-fixed-degree}
Let $d=d(n)\ge1$ be integer-valued, put $r=d+1$ and $Z=\sqrt{n/(r2^r)}$. Assume $Z/\log n\to\infty$. There are absolute constants $c_*,c'>0$ such that any library of at most $2^{c_* Z}$ binary exponent maps of degree at most $d$ has
\[
 \Pr\bigl(\exists f\text{ in the library}: f(\bar N)=\bar R,\ K\text{ not dyadic}\bigr)\le 2^{-c'Z}
\]
for all sufficiently large $n$. The same bound holds for libraries depending arbitrarily on the encoded base, provided every map at each fixed base has the stated degree in the modulus bits. In particular, for any fixed $\epsilon>0$, the condition holds whenever $d\le\log_2 n-(3+\epsilon)\log_2\log_2 n$ for sufficiently large $n$, and for $d\le(1-\epsilon)\log_2 n$ the upper bound is $2^{-\Omega(n^{\epsilon/2}/\sqrt{\log n})}$. For fixed $d$, the exponent is $\Omega_d(\sqrt n)$. This includes singleton maps and, at $d=1$, every library of $2^{o(\sqrt n)}$ affine maps.
\end{theorem}
\begin{proof}
In Lemma~\ref{lem:odd-division-degree}, $s\le\lceil\log_2(k+2)\rceil$, $w_0=\lceil\log_2(4rk)\rceil$, $L=s+r+1+(r+1)w_0\le Cr(1+\log_2 k+\log_2 r)$ for odd $k\ge3$, and the zero bound gives $c_d=2^{-r}/16$. Truncate $K$ at $H=\lfloor2^{\eta Z}\rfloor$ for a small absolute $\eta>0$. On each non-dyadic slice $K=2^jk\le H$, Lemma~\ref{thm:reverse-rank} gives $R_H=\lfloor N_H/K\rfloor$ or its nonnegative decrement, covered by at most $n$ additional XOR offsets. Take the high-block cut at $m=\lfloor n/2\rfloor$. Fix the low block and the bottom $j$ high-block bits. Since $j\le\eta Z=O(\sqrt n)$, at least $n-m-j\ge n/3$ high input bits remain uniform on the full cube. The identity $\lfloor h/(2^jk)\rfloor=\lfloor\lfloor h/2^j\rfloor/k\rfloor$ removes the fixed low bits of $h$. Undo a possible decrement by a fixed XOR offset, including the zero offset, and apply the lemma to the high-output coordinates of the restricted polynomial map. As $Z/\log n\to\infty$, $1+\log_2 r\le\eta Z$ eventually, so $L\le2Cr\eta Z$. The per-map, per-slice bound before offsets and input-density normalization is
\[
 \exp(-c_d\lfloor n/(3L)\rfloor)\le\exp(1-c_0Z/\eta),
\]
using $n/(r2^r)=Z^2$. The union over slices and maps costs $2^{(\eta+c_*)Z+o(Z)}$ including polynomial normalization. For visible bases apply the count at each fixed base and the density comparison of Corollary~\ref{cor:improved-affine-exponents}. The discarded tail is $O(H^{-1/2})$ by Theorem~\ref{thm:multi-totient-coupling}, independent of library size. Choosing $\eta$ and then $c_*$ sufficiently small proves the bound. Substitution into $Z$ gives the degree ranges. This does not cover arbitrary polylogarithmic degree or all of $\ACz[2]$.
\end{proof}

\subsection{Polynomial-loss tensor compression}
\begin{theorem}[Polynomial-loss reduction by mixed mask-tensor compression]\label{thm:polynomial-cubic-transfer}
Let $(x,R)$ have any probability law on $\mathbb F_2^b\times\mathbb F_2^n$ whose $x$-marginal has density at most $D\ge1$ relative to uniform measure. Let
\[
 P(x,u)=h(x)+Q(u)+q_x(u)+u\cdot f_d(x),
\]
where $h,Q$ are arbitrary Boolean functions of their indicated arguments, $q_x$ is quadratic in $u$ with coefficients affine in $x$, and $f_d$ is a vector polynomial of degree at most $d\ge1$. Put
\[
 \beta=\mathbb E_{x,R}|\widehat{(-1)^{P(x,\cdot)}}(R)|,
 \qquad A_d=\sup_{\deg F\le d}\Pr(F(x)=R).
\]
Let $C_{\rm sr}\ge1$ be an absolute constant in the trilinear slice-rank theorem over $\mathbb F_2$ used in Section~\ref{subsec:polar-tensor}. Then
\[
 \boxed{\ \beta^{2+4C_{\rm sr}}\le D^{C_{\rm sr}}A_d,\qquad \beta^{23}\le C_0D^6 A_d.\ }
\]
Here $C_0$ is an absolute constant. In particular this applies to every joint cubic polynomial ($d=2$), with arbitrary fixed mask-only phase allowed in addition. The statement is nonuniform and gives no efficient procedure to find the tensor decomposition or the resulting exponent map.
\end{theorem}
\begin{proof}
Absorb the $x$-independent quadratic into $Q$ and mask constants into $h$, leaving polar matrix $A(x)$ linear in $x$. Let $v_{x,R}(u)=\pm(-1)^{P(x,u)+u\cdot R}$ with sign chosen for nonnegative mean. These unit vectors satisfy $\mathbb E\langle v_{x,R},1\rangle=\beta$. For independent draws the common $Q$ cancels in the pair inner product, whose magnitude is at most $2^{-\operatorname{rank}A(x+x')/2}$ by the quadratic Walsh formula. Since $\beta^2\le\|\mathbb E v_{x,R}\|_2^2\le\mathbb E_{x,x'}2^{-\operatorname{rank}A(x+x')/2}$ (all norms and inner products here use normalized counting measure in $u$), Cauchy--Schwarz gives
\[
 \beta^4\le\mathbb E_{x,x'}2^{-\operatorname{rank}A(x+x')}
 \le D\,\mathbb E_{w\text{ uniform}}2^{-\operatorname{rank}A(w)}.
\]
Indeed if $p(x)$ is the marginal mass, then $\sum_x p(x)p(x+w)\le D2^{-b}\sum_xp(x)=D2^{-b}$. The last expectation is the bias of $T(w,u,v)=u^TA(w)v$, by averaging over $v,u$. For $\beta>0$ put $B=\log_2D+4\log_2(1/\beta)$. Lampert~\cite[Theorem~1.2]{Lampert2025} gives slice rank $s\le C_{\rm sr}B$. Let $U$ be the common kernel of the first-variable linear factors and $V$ that of the factors on either mask variable. Their codimensions $a,c$ satisfy $a+c\le s$ and $T(U,V,V)=0$.

Fix cosets $x_0+U,u_0+V$. In $V$-coordinates $v$, the difference $q_x(u_0+v)+q_{x_0}(u_0+v)$ is affine in $v$ (zero polar form). Its linear coefficients, obtained by differences of evaluations at $u_0$ and $u_0+v_i$ for basis vectors $v_i$, are affine in $x$. Adding $u\cdot f_d(x)$ gives linear coefficient $L(x)$ of degree at most $d$, defined by these formulas on the full cube. Set $\pi(R)=(v_i\cdot R)_i$ and $g(v)=(-1)^{Q(u_0+v)+q_{x_0}(u_0+v)}$. Up to a constant sign the coset contribution is $\widehat g(\pi(R)+L(x))$. With $p(z)=\Pr(x\in x_0+U,\pi(R)+L(x)=z)$ and $p_0=\Pr(x\in x_0+U)$, surjectivity of $\pi$ gives a linear right inverse $J$ and $2^c$ predictions $J(z+L(x))+e$ ($e\in\ker\pi$). They cover the event, so $\max p\le2^c A_d$. Parseval gives $\sum_z p(z)|\widehat g(z)|\le\sqrt{p_0 2^c A_d}$. Average over mask cosets, sum over input cosets and use Cauchy--Schwarz to get $\beta^2\le2^{a+c}A_d\le2^s A_d$. This yields the first inequality. The quantitative decomposition $s\le5B+4\log_2(1+B)+29$ also yields $\beta^{22}\le2^{29}D^5(1+B)^4 A_d$. Since $t(\log_2(1/t))^4$ is bounded on $(0,1]$, multiplication by $\beta$ gives $\beta^{23}\le C D^5(1+\log_2D)^4 A_d\le C_0D^6 A_d$. The case $\beta=0$ is immediate.
\end{proof}

\begin{corollary}[Negligibility transfer and sharper non-dyadic cubic decay]\label{cor:poly-cubic-nondyadic}\label{cor:cubic-odd-decay}
For the balanced semiprime ensemble, define $C_3^{\rm hid},C_3^{\rm vis}$ as the suprema of the averaged absolute spectral correlation over joint cubic polynomials in the respective input and mask bits. Then, in each model,
\[
 A_2^b\le C_3^b\le n^{O(1)} (A_2^b)^{1/23},\qquad b\in\{\mathrm{hid},\mathrm{vis}\},
\]
where $A_2^b$ is the optimum joint quadratic exponent collision in the corresponding encoded input. In particular ordinary negligible collision is equivalent to ordinary negligible cubic correlation. For the subprobability target restricted to non-dyadic $K$, the upper bound is $2^{-\Omega(\sqrt n)}$ in both models.
\end{corollary}
\begin{proof}
The density of the balanced semiprime input law relative to uniform $n$-bit words is $O(n^2)$ by the prime number theorem. The joint modulus--unit law has density $O(n^2)$ relative to uniform $2n$-bit words since $\varphi(N)\asymp 2^n$. The averaged absolute spectral correlation is bounded by the expectation of individual absolute coefficients (equality in the visible model). Conversely the parity phase $u\cdot F(x)$ yields exactly the nonnegative collision probability, so $A_2\le C_3$. Apply Theorem~\ref{thm:polynomial-cubic-transfer} for the upper bound. Here and below the rank-comparison constant is independent of $n$ and of the input law.

More generally for any event $E$ of probability $\mu>0$, let $a_E$ denote the optimum unnormalized degree-two collision mass on $E$, and $b_E$ the unnormalized mean individual absolute Fourier coefficient. Apply the theorem to the conditional law with density at most $D/\mu$. Using the explicit second inequality of the theorem gives
\[
 b_E^{23}\le C_0D^6 a_E\,\mu^{16}\le C_0D^6a_E.
\]
The event $\mu=0$ is trivial. Theorem~\ref{thm:odd-deficit-growing-degree} bounds $a_E$ by $2^{-\Omega(\sqrt n)}$ off dyadic deficits. Taking the fixed power $1/23$ proves the strengthened rate, also for the hidden-base average by the triangle inequality.
\end{proof}

\subsection{The dyadic-gcd frontier}

\paragraph{Size of the restricted ensemble.} For distinct uniform primes $A_1,A_2\in[X/2,X)$ put $G=\gcd(A_1-1,A_2-1)$. Ford's shifted-prime approximation~\cite[Thm.~1]{Ford2025Shifted} couples their valuations at primes $\ell\le y=\exp(\sqrt{\ln X})$ to independent variables $E_{i,\ell}$ with $\Pr(E_{i,\ell}\ge k)=1/\varphi(\ell^k)$, $k\ge1$, with error $O_A((\ln X)^{-A})$ for each fixed $A>0$. Indeed the unconditional level of distribution gives this error at cutoff $y$. Subtracting prefix prime measures at $X$ and $X/2$ preserves it by the prime number theorem, and conditioning on distinctness costs $O(1/\pi(X))$, where $\pi(X)$ counts primes up to $X$. In the finite model the probability of a common prime divisor above $y$ is $O((\ln X)^2/y)$ by progression counting and independence before conditioning. In the independent model it is $O(1/y)$ by summing $(\ell-1)^{-2}$. Hence
\[
 \Pr(G=2^k)=3\cdot4^{-k}\mathfrak C+O_A((\ln X)^{-A}),\quad k\ge1,
 \qquad \Pr(G\text{ dyadic})=\mathfrak C+O_A((\ln X)^{-A}),
\]
where $\mathfrak C=\prod_{\ell>2\ \mathrm{prime}}(1-(\ell-1)^{-2})>0$. The factor $3\cdot4^{-k}$ is the difference of the tails $4^{1-k}$ and $4^{-k}$. The product converges by summability. The entire distribution has the stated total-variation error by coupling. This density is an application of Ford's model.

\begin{theorem}[Degree-general negligible-scale dyadic frontier]\label{thm:degree-general-frontier}\label{thm:dyadic-gcd-frontier}\label{cor:totient-reduction-growing}
For $d=d(n)\ge1$ as in Theorem~\ref{thm:odd-deficit-growing-degree}, let
\[
 T_d^*(n)=\sup_{\deg F\le d}\Pr_N(F(\bar N)=\overline{\varphi(N)},\ G\text{ dyadic}).
\]
With $L(t)=1+\min(n,\log_2(1/t))$, $Z=\sqrt{n/((d+1)2^{d+1})}$, and $t=T_d^*(n)$, the optimal exponent collision probabilities satisfy
\[
 \frac{c t}{L(t)\log n}\le A_d^{\rm hid}\le \widetilde A_d^{\rm vis}
 \le C tL(t)+2^{-c'Z}.
\]
At $t=0$ the terms involving $t$ are interpreted as zero. The visible exponent supremum $\widetilde A_d^{\rm vis}$ allows arbitrary families of maps indexed by the encoded base, each of degree at most $d$ in $N$. Moreover negligibility of $T_d^*(n)$ is equivalent to negligibility of the optimal spectral correlation in either base model for phases of the form $h(x)+Q(u)+q_x(u)+u\cdot f_d(x)$ of Theorem~\ref{thm:polynomial-cubic-transfer} (with $x=\bar N$ or $(\bar N,\bar a)$ and $f_d$ of joint degree at most $d$). This phase family is not the full class of joint polynomials of degree $d+1$ when $d>2$.

In particular write $T_*=T_2^*(n)$. For absolute constants $c_0,C_0,c_1>0$ the joint cubic suprema satisfy
\[
 \frac{c_0T_*}{L(T_*)\log n}\le C_3^{\rm hid}\le C_3^{\rm vis}
 \le n^{O(1)}\big(C_0T_*L(T_*)+2^{-c_1\sqrt n}\big)^{1/23}.
\]
For $T_*=0$ the product $T_*L(T_*)$ is zero. The upper collision bound also holds with $t=T_d(n):=\sup_{\deg F\le d}\Pr_N(F(\bar N)=\overline{\varphi(N)})$, if the dyadic-gcd restriction is omitted in the totient target. 
\end{theorem}
\begin{proof}
For the upper collision bound, on $K=2^j$ the left-shifted map agrees with the totient and $G\mid K$ is dyadic, since $\varphi(N)=G\lambda(N)$ and $R\mid\lambda(N)$. Each fixed shift contributes $O(t)$, also for fixed-base maps by the uniform-unit density comparison. Truncate using the uniform half moment at $K\le t^{-2}$, or sum over all at most $n$ shifts, and add the non-dyadic bound of Theorem~\ref{thm:odd-deficit-growing-degree}. For the lower bound take a map attaining $t$, truncate the dyadic $G$ at a constant times $t^{-2}$ using the same moment, and select one of $O(L(t))$ shifts with totient agreement mass at least $ct/L(t)$. Right shift the map by that fixed amount to obtain $\lambda(N)$ on this event. In $C_{\lambda(N)}\times C_G$, a generator of the first cyclic factor guarantees order $\lambda(N)$. Its probability is $\varphi(\lambda(N))/\lambda(N)=\Omega(1/\log n)$. Both shifts preserve degree. Since $Z/\log n\to\infty$, the omitted non-dyadic mass is negligible. Apply Theorem~\ref{thm:polynomial-cubic-transfer} to the specified phases and the polynomial density bounds of the two ensembles. The lower bound follows by taking the parity phase of the hidden degree-$d$ map just constructed, which is also allowed in the visible phase family. This proves both equivalences, with no assertion about phases having nonlinear dependence on $x$ in their quadratic mask coefficients or modulus-dependent higher mask degree.
For $d=2$, $Z=\Theta(\sqrt n)$. Use Corollary~\ref{cor:poly-cubic-nondyadic} to obtain the quantitative cubic bound. The same upper collision argument with the unrestricted $T_d(n)$ instead of $T_d^*(n)$ proves the final assertion. Zero agreement eliminates dyadic hits directly. 
\end{proof}

The dyadic-gcd subensemble has positive limiting density (see the density calculation above). The open problem $T_2^*(n)=n^{-\omega(1)}$ would establish cubic spectral hardness, not unrestricted PSR or polynomial-size circuit hardness.

\section{Conclusion and open problems}\label{sec:main-limitations}
The optimal construction-rank characterization establishes a common recursion interface for deterministic, randomized and quantum polynomial-time computation, with clean coherent lifts. Rank-one regularity and the transfer representation delimit the weaker interface. Exact average-unital memory dimensions, rational finite-horizon growth and ideal clock inclusion orders give complementary structural descriptions.

Transfer dimensions constrain separated inputs at rank one and counted rank-two passes (Theorems~\ref{thm:order-rank1-comm}, \ref{thm:rank2-pass-comm}). Arithmetic fibers, conditional order entropy and deficit laws yield quantitative spectral, communication and streaming bounds. The nonlinear gate-output bound is linear, the physical-work bound is layout-specific, and the branching-program bound is not all-orders. The other arithmetic bounds likewise require their stated representations. Two open targets are negligible quadratic totient agreement on the positive-density dyadic-gcd subensemble, which would settle the cubic correlation question, and mixed-cut barriers for arbitrary query orders.

\section*{Declaration of generative AI and AI-assisted technologies in the manuscript preparation process}
During the preparation of this work, the author used ChatGPT (OpenAI) for copyediting, grammatical correction, and language polishing of the manuscript. The author is responsible for reviewing and editing the resulting text, verifying the mathematical claims and references, and the full content of the article.


\begin{thebibliography}{99}
\setlength{\itemsep}{2pt}
\bibitem{HPS2023} E. Hainry, R. P\'echoux, and M. Silva, \emph{A programming language characterizing quantum polynomial time}, FoSSaCS 2023. \url{https://doi.org/10.1007/978-3-031-30829-1_8}.
\bibitem{HPS2025} E. Hainry, R. P\'echoux, and M. Silva, \emph{Branch sequentialization in quantum polytime}, FSCD 2025, LIPIcs, 22. \url{https://doi.org/10.4230/LIPIcs.FSCD.2025.22}.
\bibitem{GolovkinsKravtsev2002} M. Golovkins and M. Kravtsev, \emph{Probabilistic reversible automata and quantum automata}, arXiv:cs/0209018 (2002).
\bibitem{GolovkinsEtAl2011} M. Golovkins, M. Kravtsev, and V. Kravcevs, \emph{Quantum finite automata and probabilistic reversible automata: R-trivial idempotent languages}, arXiv:1106.2530 (2011).
\bibitem{OsipovQSR2026} K. Osipov, \emph{Quantum Step Recursion: Complexity Classes, Exact Spectra, and Structural Separations}, arXiv:2611.36680 (2026). \url{https://arxiv.org/abs/2611.36680}.
\bibitem{Aaronson2005} S. Aaronson, \emph{Quantum computing, postselection, and probabilistic polynomial-time}, Proc. R. Soc. A \textbf{461} (2005), 3473--3482. \href{https://doi.org/10.1098/rspa.2005.1546}{doi:10.1098/rspa.2005.1546}.
\bibitem{Kuperberg2015SBQP} G. Kuperberg, \emph{How hard is it to approximate the Jones polynomial?}, Theory Comput. \textbf{11} (2015), 183--219. \url{https://doi.org/10.4086/toc.2015.v011a006}.
\bibitem{Forster2002} J. Forster, \emph{A linear lower bound on the unbounded error probabilistic communication complexity}, J. Comput. System Sci. \textbf{65} (2002), 612--625.
\bibitem{BBCMW2001} R. Beals, H. Buhrman, R. Cleve, M. Mosca, and R. de Wolf, \emph{Quantum lower bounds by polynomials}, J. ACM \textbf{48} (2001), 778--797.
\bibitem{Bennett1973} C. H. Bennett, \emph{Logical reversibility of computation}, IBM J.\ Res.\ Dev.\ \textbf{17} (1973), no.~6, 525--532.
\bibitem{AkbaryFelix2018} A. Akbary and A. T. Felix, \emph{On the average value of a function of the residual index}, in Geometry, Algebra, Number Theory, and Their Information Technology Applications, Springer Proceedings in Mathematics \& Statistics, vol.~251 (2018), 19--37. \url{https://doi.org/10.1007/978-3-319-97379-1_2}.
\bibitem{ChenLovaszPak1999} F. Chen, L. Lov\'asz, and I. Pak, \emph{Lifting Markov chains to speed up mixing}, Proc. 31st STOC (1999). \href{https://doi.org/10.1145/301250.301315}{doi:10.1145/301250.301315}.
\bibitem{BV1997} E. Bernstein and U. Vazirani, \emph{Quantum complexity theory}, SIAM J.\ Comput.\ \textbf{26} (1997), no.~5, 1411--1473.
\bibitem{HAB2002} W. Hesse, E. Allender, and D. A. M. Barrington, \emph{Uniform constant-depth threshold circuits for division and iterated multiplication}, J.\ Comput.\ System Sci.\ \textbf{65} (2002), no.~4, 695--716.
\bibitem{NishimuraOzawa2002} H. Nishimura and M. Ozawa, \emph{Computational complexity of uniform quantum circuit families and quantum Turing machines}, Theor.\ Comput.\ Sci.\ \textbf{276} (2002), 147--181. \href{https://doi.org/10.1016/S0304-3975(01)00111-6}{doi:10.1016/S0304-3975(01)00111-6}.
\bibitem{NishimuraOzawa2009} H. Nishimura and M. Ozawa, \emph{Perfect computational equivalence between quantum Turing machines and finitely generated uniform quantum circuit families}, Quantum Inf.\ Process.\ \textbf{8} (2009), 13--24. \href{https://doi.org/10.1007/s11128-008-0091-8}{doi:10.1007/s11128-008-0091-8}.
\bibitem{OsipovSR2026} K. Osipov, \emph{Step Recursion: A Three-Parameter Refinement of the Grzegorczyk Hierarchy}, arXiv:2608.04871 (2026).
\bibitem{Watrous1995} J. Watrous, \emph{On one-dimensional quantum cellular automata}, Proc.\ 36th FOCS, IEEE (1995), 528--537. \url{https://doi.org/10.1109/SFCS.1995.492583}.
\bibitem{Weyl1916} H. Weyl, \emph{\"Uber die Gleichverteilung von Zahlen mod.\ Eins}, Math.\ Ann.\ \textbf{77} (1916), 313--352. \url{https://doi.org/10.1007/BF01475864}.
\bibitem{BrodskyPippenger2002} A. Brodsky and N. Pippenger, \emph{Characterizations of 1-way quantum finite automata}, SIAM J. Comput. \textbf{31} (2002), 1456--1478. \href{https://doi.org/10.1137/S0097539799353443}{doi:10.1137/S0097539799353443}.
\bibitem{LiQiu2012} L. Li, D. Qiu, X. Zou, L.-J. Li, L. Wu, and P. Mateus, \emph{Characterizations of one-way general quantum finite automata}, Theor. Comput. Sci. \textbf{419} (2012), 73--91. \href{https://doi.org/10.1016/j.tcs.2011.10.021}{doi:10.1016/j.tcs.2011.10.021}.
\bibitem{Yamakami2020} T. Yamakami, \emph{A schematic definition of quantum polynomial time computability}, J.\ Symbolic Logic \textbf{85} (2020), no.~4, 1546--1587. \url{https://doi.org/10.1017/jsl.2020.45} (author version consulted: \url{https://arxiv.org/abs/1802.02336v3}).
\bibitem{Yamakami2024} T. Yamakami, \emph{Elementary quantum recursion schemes that capture quantum polylogarithmic time computability of quantum functions}, Math.\ Struct.\ Comput.\ Sci.\ \textbf{34} (2024), no.~7, 710--745. \url{https://doi.org/10.1017/S0960129524000264} (author version consulted: \url{https://arxiv.org/abs/2311.15884v3}).
\bibitem{Shor1997} P. W. Shor, \emph{Polynomial-time algorithms for prime factorization and discrete logarithms on a quantum computer}, SIAM J. Comput. \textbf{26} (1997), 1484--1509. \href{https://doi.org/10.1137/S0097539795293172}{doi:10.1137/S0097539795293172}.
\bibitem{Miller1976} G. L. Miller, \emph{Riemann's hypothesis and tests for primality}, J. Comput. System Sci. \textbf{13} (1976), 300--317.
\bibitem{Ekera2021} M. Eker\aa, \emph{On completely factoring any integer efficiently in a single run of an order finding algorithm}, Quantum Inf. Process. \textbf{20} (2021), 205. \href{https://doi.org/10.1007/s11128-021-03069-1}{doi:10.1007/s11128-021-03069-1}.
\bibitem{GoldreichLevin1989} O. Goldreich and L. A. Levin, \emph{A hard-core predicate for all one-way functions}, Proc. 21st STOC (1989), 25--32. \href{https://doi.org/10.1145/73007.73010}{doi:10.1145/73007.73010}.
\bibitem{LinialShraibman2009} N. Linial and A. Shraibman, \emph{Lower bounds in communication complexity based on factorization norms}, Random Structures Algorithms \textbf{34} (2009), 368--394. \href{https://doi.org/10.1002/rsa.20232}{doi:10.1002/rsa.20232}.
\bibitem{CohenMoshkovitz2022} A. Cohen and G. Moshkovitz, \emph{Structure vs. randomness for bilinear maps}, Discrete Analysis (2022), Paper No.~12, 21 pp. \href{https://arxiv.org/abs/2102.04657}{arXiv:2102.04657}.
\bibitem{ImpagliazzoKabanets2016}
R. Impagliazzo and V. Kabanets, Fourier concentration from shrinkage, \emph{Computational Complexity} \textbf{26} (2017), 275--321. \href{https://doi.org/10.1007/s00037-016-0134-y}{doi:10.1007/s00037-016-0134-y}. Extended abstract CCC 2014, pp. 321--332. \href{https://eccc.weizmann.ac.il/report/2013/163/}{ECCC TR13-163}.

\bibitem{BoyarPeraltaPochuev2000}
J. Boyar, R. Peralta, and D. Pochuev, On the multiplicative complexity of Boolean functions over the basis $(\wedge,\oplus,1)$, \emph{Theoretical Computer Science} 235 (2000), 43--57. \href{https://doi.org/10.1016/S0304-3975(99)00182-6}{doi:10.1016/S0304-3975(99)00182-6}.

\bibitem{Lampert2025} A. Lampert, \emph{Slice rank and analytic rank for trilinear forms}, Discrete Analysis (2025), Paper No.~25, 6 pp. \href{https://doi.org/10.19086/da.145198}{doi:10.19086/da.145198}.
\bibitem{Ford2025Shifted} K. Ford, \emph{Poisson approximation of prime divisors of shifted primes}, Int. Math. Res. Not. (2025), rnaf079. \href{https://doi.org/10.1093/imrn/rnaf079}{doi:10.1093/imrn/rnaf079}. Corrected author version: \href{https://arxiv.org/abs/2408.03803v4}{arXiv:2408.03803v4}.
\bibitem{LucaShparlinski2003} F. Luca and I. E. Shparlinski, \emph{Average multiplicative orders of elements modulo $n$}, Acta Arith. \textbf{109} (2003), 387--411. \href{https://doi.org/10.4064/aa109-4-7}{doi:10.4064/aa109-4-7}.
\bibitem{AdelmannWinterhof2006} C. Adelmann and A. Winterhof, \emph{Interpolation of functions related to the integer factoring problem}, in \emph{Coding and Cryptography} (WCC 2005), LNCS 3969, Springer (2006), 144--154. \href{https://doi.org/10.1007/11779360_12}{doi:10.1007/11779360\_12}.
\bibitem{Shparlinski1998Squarefree} I. E. Shparlinski, \emph{On polynomial representations of Boolean functions related to some number theoretic problems}, \href{https://eccc.weizmann.ac.il/eccc-reports/1998/TR98-054/index.html}{ECCC TR98-054} (1998).
\bibitem{GeilMartinezPenas2017} O. Geil and U. Mart\'{i}nez-Pe\~nas, \emph{Bounding the number of common zeros of multivariate polynomials and their consecutive derivatives}, arXiv:1707.01354 (2017).
\bibitem{Bryant1991VLSI} R. E. Bryant, \emph{On the complexity of VLSI implementations and graph representations of Boolean functions with application to integer multiplication}, IEEE Transactions on Computers 40 (1991), 205--213.
\bibitem{Ponzio1998ROBP} S. Ponzio, \emph{A lower bound for integer multiplication with read-once branching programs}, SIAM Journal on Computing \textbf{28}, no.~3 (1998), 798--815. \href{https://doi.org/10.1137/S0097539795290349}{doi:10.1137/S0097539795290349}.
\bibitem{AblayevKarpinski1998ROBP} F. Ablayev and M. Karpinski, \emph{A lower bound for integer multiplication on randomized read-once branching programs}, \href{https://eccc.weizmann.ac.il/report/1998/011/}{ECCC Report TR98-011} (1998).
\bibitem{AKS2004} M. Agrawal, N. Kayal, and N. Saxena, \emph{PRIMES is in P}, Ann. of Math. \textbf{160} (2004), 781--793. \href{https://doi.org/10.4007/annals.2004.160.781}{doi:10.4007/annals.2004.160.781}.
\bibitem{MontgomeryVaughan2007} H. L. Montgomery and R. C. Vaughan, \emph{Multiplicative Number Theory I: Classical Theory}, Cambridge University Press (2007).
\bibitem{FurstSaxeSipser1984} M. Furst, J. B. Saxe, and M. Sipser, \emph{Parity, circuits, and the polynomial-time hierarchy}, Math. Systems Theory \textbf{17} (1984), 13--27. \href{https://doi.org/10.1007/BF01744431}{doi:10.1007/BF01744431}.
\bibitem{DawsonNielsen2006} C. M. Dawson and M. A. Nielsen, \emph{The Solovay--Kitaev algorithm}, Quantum Inf. Comput. \textbf{6} (2006), 81--95. \href{https://arxiv.org/abs/quant-ph/0505030}{arXiv:quant-ph/0505030}.
\bibitem{ViolaWigderson2008} E. Viola and A. Wigderson, \emph{Norms, XOR lemmas, and lower bounds for polynomials and protocols}, Theory Comput. \textbf{4} (2008), 137--168. \url{https://doi.org/10.4086/toc.2008.v004a007}.
\bibitem{Heam2000} P.-C. H\'eam, \emph{A lower bound for reversible automata}, RAIRO Theor. Inform. Appl. \textbf{34} (2000), 331--341. \url{https://www.numdam.org/item/ITA_2000__34_5_331_0/}.
\bibitem{HilberdinkToth2016} T. Hilberdink and L. T\'oth, \emph{On the average value of the least common multiple of $k$ positive integers}, J. Number Theory \textbf{169} (2016), 327--341. \url{https://doi.org/10.1016/j.jnt.2016.05.024}.
\bibitem{BostanMarynychRaschel2019} A. Bostan, A. Marynych, and K. Raschel, \emph{On the least common multiple of several random integers}, J. Number Theory \textbf{204} (2019), 113--133. \url{https://doi.org/10.1016/j.jnt.2019.03.017}.
\bibitem{AmbainisFreivalds1998} A. Ambainis and R. Freivalds, \emph{1-way quantum finite automata: strengths, weaknesses and generalizations}, Proc. 39th FOCS (1998), 332--341. \url{https://arxiv.org/abs/quant-ph/9802062}.
\end{thebibliography}
\end{document}